\documentclass[showpacs,amsmath,amssymb,twocolumn,aps,pra,superscriptaddress,notitlepage,floatfix,10pt]{revtex4-2}

\usepackage{stylesetting}
\usepackage{booktabs}
\usepackage{colortbl}
\usepackage{makecell}
\usepackage{pifont}

\makeatletter
\renewcommand{\paragraph}{%
\@startsection{paragraph}{4}{\parindent}%
  {0.5\baselineskip}{-1em}{\normalfont\normalsize\itshape}}
\makeatother

\begin{document}
\let\oldacl\addcontentsline
\renewcommand{\addcontentsline}[3]{}
\newcommand{\thetitle}{Quantum Memory Advantage for Nonadaptive Unitary Tomography}
\title{\thetitle}
% \title{The Quantum Memory Cost of Nonadaptive Unitary Tomography}
% \title{Near-Optimal Unitary Tomography without Adaptivity or Ancillas}
% \title{The Role of Adaptivity and Ancillas in Unitary Tomography}

\date{\today}

\author{Congcong Zheng}
\affiliation{State Key Lab of Millimeter Waves, Southeast University, Nanjing 211189, China}
\affiliation{Purple Mountain Laboratories, Nanjing 211111, China}
\affiliation{Frontiers Science Center for Mobile Information Communication and Security, Southeast University, Nanjing 210096, China}

\author{Kun Wang}
\thanks{Corresponding author: \href{nju.wangkun@gmail.com}{nju.wangkun@gmail.com}}%
\affiliation{College of Computer Science and Technology, National University of Defense Technology, Changsha 410073, China}

\author{Xutao Yu}
\affiliation{State Key Lab of Millimeter Waves, Southeast University, Nanjing 211189, China}
\affiliation{Purple Mountain Laboratories, Nanjing 211111, China}
\affiliation{Frontiers Science Center for Mobile Information Communication and Security, Southeast University, Nanjing 210096, China}

\author{Zaichen Zhang}
\thanks{Corresponding author: \href{zczhang@seu.edu.cn}{zczhang@seu.edu.cn}}%
\affiliation{National Mobile Communications Research Laboratory, Southeast University, Nanjing 210096, China}
\affiliation{Purple Mountain Laboratories, Nanjing 211111, China}
\affiliation{Frontiers Science Center for Mobile Information Communication and Security, Southeast University, Nanjing 210096, China}

\begin{abstract}
Can longer sequences of coherent queries replace quantum memory and adaptive feedback in learning unknown quantum dynamics?
In unitary tomography, optimal query complexity can be achieved through ancilla-free sequential queries with adaptive feedback [\href{https://ieeexplore.ieee.org/abstract/document/10353133/}{Haah et al., FOCS 2023}] or through nonadaptive parallel queries with substantial quantum memory [\href{https://arxiv.org/abs/2609.38145}{He, Li, and Yang, arXiv 2026}].
We show that coherent queries achieve Heisenberg scaling at high precision without ancillas or feedback.
Our ancilla-free algorithm estimates a $d$-dimensional unitary channel within diamond distance $\varepsilon$ using $O(\min\{d^2/\varepsilon^2,d^{5/2}/\varepsilon\})$ queries.
We fix all experiments in advance and refine the estimate in classical post-processing.
For $\varepsilon=O(d^{-1/2})$, our algorithm incurs an $O(\sqrt d)$ query overhead relative to the optimum of $\Theta(d^2/\varepsilon)$.
We prove that this overhead is unavoidable up to logarithmic factors in $d$, even with unrestricted coherent query depth and ancillary dimension polynomial in $d$.
In this regime, attaining the optimum without feedback requires ancillary dimension at least $\exp[\Omega(d)]$.
We attain this optimum by compressing the parallel algorithm into an exact nonadaptive sequential implementation with peak ancillary dimension $\exp[O(d^2\log(2+1/\varepsilon))]$.
Our results show that achieving Heisenberg scaling and attaining optimal query complexity can require vastly different amounts of quantum memory.
\end{abstract}

\maketitle

\prlsection{Introduction.}
A central goal of quantum channel learning is to predict the action of an unknown channel on arbitrary input states to a given accuracy using as few queries as possible~\cite{eisert2020quantuma,nielsen2021gateset,hashim2025practical,mohseni2008quantum,taranto2026guide,zheng2026optimal,zheng2024crossplatform,hu2025overlapping,bao2026optimal}.
Consider estimating an unknown phase $\phi$ with $m$ uses of a phase shifter.
We can measure a fresh probe after each pass or send the same probe through the device $m$ times before measuring it.
The latter strategy uses \emph{coherent queries}, allowing the probe to accumulate a relative phase $m\phi$ modulo $2\pi$~\cite{giovannetti2006metrology,higgins2009demonstrating}.
Thus, a small change in $\phi$ is amplified by a factor of $m$.
Repeated queries, however, need not amplify every parameter of a quantum gate.
For example, a single qubit rotation by $\pi$ can reveal information about its axis, yet two successive rotations return every input state to itself, regardless of the axis.
Interleaving the queries with a known control can restore sensitivity to the axis.
\emph{Adaptive feedback} allows us to choose such controls using measurement outcomes from earlier experiments.
With \emph{quantum memory}, we can store the output of one query while applying the unknown gate to another probe.
This allows us to compare the outputs coherently through a joint measurement and extract information that may be lost if each probe is measured separately~\cite{chen2022pauliadvantages,bravoprieto2026quantum}.
How efficiently can we learn a quantum channel if we allow arbitrarily long sequences of coherent queries but no quantum memory or adaptive feedback?

\begin{figure}[!b]
\centering
\setlength{\abovecaptionskip}{4pt}
\includegraphics[width=0.9\columnwidth]{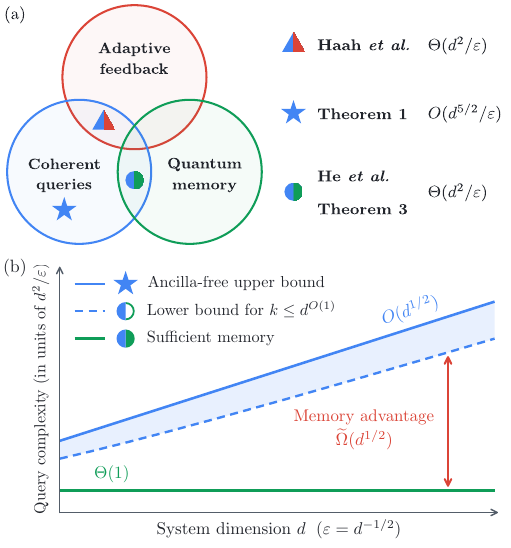}
\caption{\textbf{(a) Resources and complexity.}
At $\varepsilon=O(d^{-1/2})$, coherent queries alone suffice for Heisenberg scaling (Theorem~\ref{thm:main-upper-bound}).
Haah \emph{et al.}~\cite{haah2023queryoptimal} attain the optimum $\Theta(d^2/\varepsilon)$ with feedback.
The parallel protocol of He \emph{et al.}~\cite{he2026queryoptimal} and our sequential implementation (Theorem~\ref{thm:main-memory-upper-bound}) match this complexity.
\textbf{(b) Quantum memory advantage.}
Nonadaptive query costs at $\varepsilon=d^{-1/2}$ in units of $d^2/\varepsilon$.
Shading shows the logarithmic gap between the ancilla-free upper bound (star) and the lower bound for ancillary dimension $k\le d^{O(1)}$ (half-filled circle, Theorem~\ref{thm:main-lower-bound}).
The ratio of the latter to the optimum (filled circle) is $\Omega(\sqrt{d/\log d})$ (red arrow).
The tilde suppresses logarithmic factors.}
\label{fig:memory-advantage}
\end{figure}

In unitary tomography, the optimal query complexity is known, allowing us to quantify the complexity of restricting quantum memory and adaptive feedback.
Haah \emph{et al.} established the optimal query complexity of $\Theta(d^2/\varepsilon)$ for learning a $d$-dimensional unitary channel to diamond distance $\varepsilon$~\cite{haah2023queryoptimal}.
Their algorithm uses sequential coherent queries with adaptive feedback and requires no ancillas.
He, Li, and Yang attained the same optimum without feedback by making parallel queries with substantial quantum memory~\cite{he2026queryoptimal}.
This raises a natural question: Is such a large quantum memory necessary for optimal nonadaptive unitary tomography, or can its use be avoided by making queries sequentially?
To isolate the role of memory, we fix all experimental settings in advance and allow arbitrarily many coherent queries before the final measurement in each experiment.

In this Letter, we show that coherent queries alone suffice for Heisenberg scaling at high precision, whereas attaining the optimal query complexity without adaptive feedback requires quantum memory of at least exponential dimension in $d$.
As shown in Fig.~\ref{fig:memory-advantage}(a), our ancilla-free, nonadaptive algorithm uses $O(d^{5/2}/\varepsilon)$ queries for $\varepsilon=O(d^{-1/2})$, matching the query complexity of earlier parallel protocols~\cite{yang2020optimal,he2026optimal,chen2026channel}.
We prove that this algorithm is nearly optimal even among nonadaptive algorithms with polynomial ancillary dimension, as illustrated by the two blue curves in Fig.~\ref{fig:memory-advantage}(b).

The advantage of quantum memory lies in how the query complexity scales with the system dimension $d$.
Our memory lower bound holds for sufficiently small $\varepsilon$ and sufficiently large $d$, even with unrestricted coherent query depth.
We attain the optimal $\Theta(d^2/\varepsilon)$ query complexity by compressing the parallel algorithm of He, Li, and Yang~\cite{he2026queryoptimal} into an exact sequential implementation with bounded peak ancillary dimension.
At high precision, sufficient quantum memory thus provides a $d^{1/2}$ query advantage up to logarithmic factors in $d$, as illustrated by the red arrow in Fig.~\ref{fig:memory-advantage}(b).

\prlsection{Problem Setup.}
We study tomography of an unknown $d$-dimensional unitary channel $\cU_U(\rho)=U\rho U^\dagger$ using forward queries, with error measured by the diamond norm $\|\cdot\|_\diamond$.
The goal is to output a classical estimate $\hat U$ satisfying $\|\cU_U-\cU_{\hat U}\|_\diamond\le\varepsilon$ with probability at least $2/3$.
The diamond norm controls the worst-case distinguishability of two channels, including for inputs entangled with a reference system~\cite{watrous2018theory}.
The ancillary quantum memory is a $k$-dimensional register in addition to the $d$-dimensional query register.

\begin{figure}[!t]
\centering
\includegraphics[width=\columnwidth]{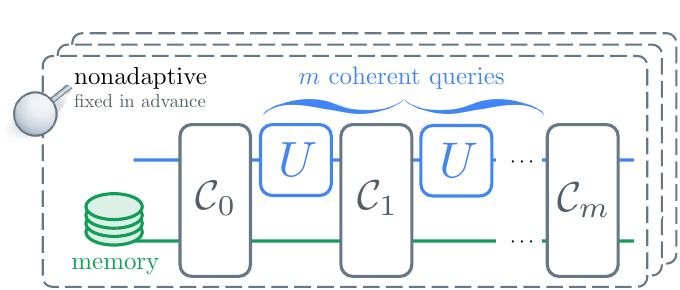}
\caption{\textbf{Nonadaptive coherent queries.}
Each experiment uses $m$ queries to $U$ on the $d$-dimensional query register (blue).
The controls $\cC_0,\ldots,\cC_m$ can couple this register to the $k$-dimensional ancillary memory (green).
All settings are fixed in advance.}
\label{fig:task-setting}
\end{figure}

As shown in Fig.~\ref{fig:task-setting}, the control $\cC_0$ prepares a fresh joint state for each experiment~\cite{chiribella2009theoretical,taranto2026guide}.
After the $j$-th query to $U$, we apply the known control $\cC_j$ to the two registers.
A joint measurement follows the last control $\cC_m$.
Any intermediate measurement outcomes must be discarded or stored within the two registers.
Only classical outcomes are retained between experiments, and classical post-processing is unrestricted.
A nonadaptive protocol fixes the input states, query depths, controls, and final measurements before observing any outcomes.
% The settings may differ across experiments.
% In particular, we can collect data at several depths and later use the results of shallow experiments to interpret those of deeper ones.
% The total query count is the sum of the depths over all experiments.
The case $k=1$ is ancilla-free and still allows arbitrarily long coherent query sequences.
Incoherent access uses one query per experiment, while parallel algorithms admit sequential realizations with sufficient ancillary memory.

\begin{figure*}[!t]
\centering
\includegraphics[width=2\columnwidth]{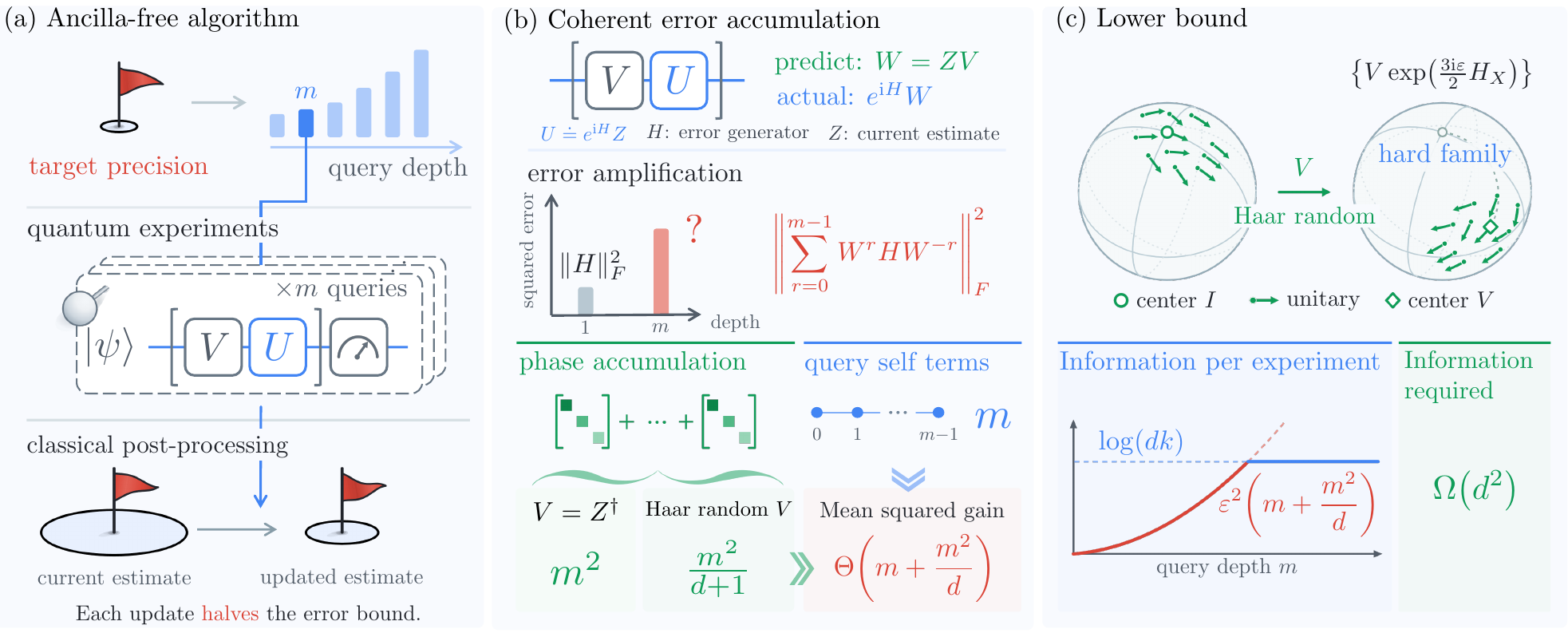}
\caption{
\textbf{(a) Ancilla-free algorithm.}
The target precision fixes the query depths in advance. 
For each experiment, we independently draw a Haar random state $\ket{\psi}$, a Haar random unitary $V$, and a Haar random measurement basis.
Each classical update uses one batch of outcomes to halve the prescribed error bound, shown by the radius of the ring around the estimate.
\textbf{(b) Coherent error accumulation.}
The current estimate $Z$ predicts one step $W=ZV$, while the actual step is $UV\doteq e^{\ii H}W$, 
where $H$ is the residual error generator and $\doteq$ denotes equality up to a global phase.
The red expression gives the squared Frobenius norm of the first-order
error generator after $m$ queries.
Over $m$ queries, the diagonal phase shifts in the eigenbasis of $W$ grow by a factor of $m$. 
In the squared error, each of the $m$ query positions contributes one self term.
For $V=Z^\dagger$, the entire residual error accumulates coherently,
giving squared gain $m^2$. Adaptive refinement uses this gain to attain
the optimal query complexity $\Theta(d^2/\varepsilon)$~\cite{haah2023queryoptimal}.
For Haar random $V$, the mean diagonal contribution to the squared gain
is $m^2/(d+1)$, while the full mean squared gain is $\Theta(m+m^2/d)$.
This yields the ancilla-free query bound $O(\min\{d^2/\varepsilon^2,d^{5/2}/\varepsilon\})$, as shown in Theorem~\ref{thm:main-upper-bound}.
\textbf{(c) Lower bound.}
Each point and its arrow represent a unitary up to global phase. 
The same Haar random $V$ rotates the entire family, moving
its center from $I$ to $V$. Given query access to an unknown member of
this family, the goal is to estimate its channel within diamond distance $\varepsilon$.
The sensitivity bound (red) and the Holevo bound $\log(dk)$ (blue) limit the information per experiment for ancillary dimension $k$. 
Comparing the information per query with the $\Omega(d^2)$ bits required for tomography gives the nonadaptive query lower bound shown in
Theorem~\ref{thm:main-lower-bound}.
}
\label{fig:main-tech}
\end{figure*}

\prlsection{Ancilla-free Tomography Algorithm.}
Our ancilla-free algorithm starts from a coarse estimate within a sufficiently small constant diamond distance of the unknown channel, obtained by an incoherent tomography procedure~\cite{haah2023queryoptimal}.
As shown in Fig.~\ref{fig:main-tech}(a), it refines this estimate in classical post-processing using independent batches of measurement results, ordered by increasing query depth.
Each step halves the prescribed error bound, and we return the final estimate once this bound is at most $\varepsilon$.
All measurement results can be collected before classical post-processing.
In the following, we describe a single refinement step using the current estimate $Z$ and a batch of $N$ experiments, each with $m$ queries.

\prlsubsection{Update algorithm and query complexity.}
For each of the $N$ experiments, independently draw a Haar random state $\ket\psi$, a Haar random unitary $V$ for the control operation, and a Haar random measurement basis.
Prepare $\ket\psi$ and apply $V$ followed by $U$ a total of $m$ times, using the same $V$ throughout.
Measure the final state $(UV)^m\ket\psi$ in the selected basis and record $(V,\ket\psi,\ket\phi)$, where $\ket\phi$ is the observed basis vector.

% In classical post-processing, we estimate the residual error generator $H$, where $U=e^{\ii H}Z$ up to a global phase and $H$ is a small traceless Hermitian matrix.
Choose the global phase of $U$ so that $U=e^{\ii H}Z$, where $H$ is a small traceless Hermitian matrix.
In classical post-processing, we estimate this residual error generator from the measurement results.
For each experiment, set $W=ZV$.
The known state $W^m\ket\psi$ is the predicted output of that experiment.
Using this prediction and the observed basis vector $\ket\phi$, we construct the Hermitian correction
\begin{align}
\Delta = \frac{\ii(d+1)^2}{2}\sum_{r=0}^{m-1}W^{-r} \bigl[W^m\ketbra\psi W^{-m},\ketbra\phi\bigr]W^r,
\end{align}
where $[A,B]=AB-BA$.
The normalization factor for the average correction is
\begin{equation}
\Gamma_{d,m}
=m + 2\sum_{s=1}^{m-1}(m-s)\frac{\min\{s,d\}-1}{d^2-1}.
\label{main:eq:gamma-definition}
\end{equation}
Writing $\Delta_t$ for the contribution from experiment $t$, we estimate $H$ by the normalized average
\begin{align}
\hat H=\frac{1}{N\Gamma_{d,m}}\sum_{t=1}^{N}\Delta_t.
\end{align}
With this normalization, $\mathbb{E}[\hat H]$ agrees with $H$ to first order in $H$.
We then update the estimate as
\begin{equation}
Z\leftarrow e^{\ii\hat H}Z.
\label{main:eq:unitary-update}
\end{equation}
The estimate $Z$ and all powers of $W=ZV$ are used only in classical post-processing.
The following theorem bounds the query complexity of our algorithm.

\begin{theorem}[Informal]\label{thm:main-upper-bound}
For every $d\ge2$ and $0<\varepsilon\le1$, an ancilla-free, nonadaptive algorithm estimates any $d$-dimensional unitary channel using
\begin{equation}
O\!\left(\min\!\left\{\frac{d^2}{\varepsilon^2},\frac{d^{5/2}}{\varepsilon}\right\}\right)
\label{main:eq:query-bound}
\end{equation}
forward queries.
Its output $\hat U$ satisfies $\|\cU_U-\cU_{\hat U}\|_\diamond\le\varepsilon$ with probability at least $2/3$.
\end{theorem}

Notably, in the high-precision regime $\varepsilon=O(d^{-1/2})$, the algorithm achieves Heisenberg scaling in precision, while its query bound has a $d^{1/2}$ overhead relative to the optimal $\Theta(d^2/\varepsilon)$ query complexity~\cite{haah2023queryoptimal,he2026queryoptimal}.
The complete experimental schedule and proof appear in Appendix~\ref{app:learning-algorithm}.
We next explain how coherent queries produce these two features.

\prlsubsection{Intuition behind the query complexity.}
How much does an $m$-query experiment amplify the residual error $H$?
With adaptive feedback, one can choose $V=Z^\dagger$ using the current estimate $Z$~\cite{haah2023queryoptimal}.
Then $W=I$ and $(UV)^m=e^{\ii mH}$, so the error accumulates by a factor of $m$.
Our algorithm chooses $V$ before $Z$ is available.
To see how much amplification survives, we compare $(UV)^m$ with the predicted evolution $W^m$.
Expanding $(UV)^m=(e^{\ii H}W)^m$ to first order in $H$ gives an error generator with squared Frobenius norm
\begin{align}
\norm{\sum_{r=0}^{m-1}W^rHW^{-r}}{F}^2.
\end{align}
Consider this squared norm first in the eigenbasis of $W$.
The diagonal entries of $H$ are unchanged by conjugation, so each diagonal phase shift $H_{aa}$ accumulates to $mH_{aa}$, as shown in green in Fig.~\ref{fig:main-tech}(b).
Off-diagonal entries acquire relative phases between queries, so their contributions can partially cancel.
Since $V$ is Haar random, $W=ZV$ is Haar random for fixed $Z$.
By the Haar second-moment formula~\cite{mele2024introduction}, the diagonal part of $H$ in this basis accounts on average for a fraction $1/(d+1)$ of $\|H\|_F^2$.
The diagonal part alone thus contributes $m^2/(d+1)$ to the mean squared amplification.

To evaluate the full squared error, we now expand the same expression over pairs of query positions.
Each of the $m$ self terms shown in blue in Fig.~\ref{fig:main-tech}(b) equals $\|H\|_F^2$ and already includes its diagonal contribution.
Averaging the full squared norm over $V$ gives $\Gamma_{d,m}\|H\|_F^2$, where the sum in Eq.~\eqref{main:eq:gamma-definition} accounts for the cross terms between distinct query positions.
Since each normalized cross term has mean between $0$ and $1/(d+1)$, we have $m\leq\Gamma_{d,m}\leq m+m(m-1)/(d+1)$.
Together with the diagonal lower bound $\Gamma_{d,m}\geq m^2/(d+1)$ derived above, this yields
\begin{equation}
\Gamma_{d,m}=\Theta\!\left(m+\frac{m^2}{d}\right).
\label{main:eq:response-scale}
\end{equation}
Taking the square root of the mean squared norm and dividing by the one-query error $\|H\|_F$ gives the root-mean-square amplification $\sqrt{\Gamma_{d,m}}$.
Therefore, this amplification is of order $\sqrt m$ for $m=O(d)$ and of order $m/\sqrt d$ for $m=\Omega(d)$.

We can now explain how this amplification leads to Heisenberg scaling and the $\sqrt d$ overhead.
Stronger amplification makes small errors easier to resolve, but excessive amplification can make higher-order terms in the mean correction significant.
At each refinement stage, we therefore choose the depth in advance so that an error at the prescribed bound is amplified to a small constant scale.
This keeps the first-order approximation $\mathbb{E}[\hat H]\approx H$ accurate.
At fixed confidence, averaging $N$ corrections limits fluctuations to an $O(d/\sqrt N)$ fraction of the error bound, so $O(d^2)$ experiments suffice to halve it.

When refinement is needed, the final stage requires amplification of order $1/\varepsilon$.
By Eq.~\eqref{main:eq:response-scale}, this requires a final depth $m=\Theta(\min\{\varepsilon^{-2},\sqrt d/\varepsilon\})$.
Since the query depths grow geometrically, we can assign smaller failure probabilities to earlier, cheaper stages while keeping the total query complexity at $O(d^2)$ times the final depth.
This gives Eq.~\eqref{main:eq:query-bound} at constant success probability.
In the high-precision regime $\varepsilon=O(d^{-1/2})$, the final depth is $\Omega(d)$, where the amplification grows as $m/\sqrt d$.
This linear growth with depth gives Heisenberg scaling in precision.
To achieve the same error amplification, our algorithm requires $O(\sqrt d)$ times as many queries per experiment as the adaptive protocol.

\prlsection{Lower Bound.}
Our ancilla-free algorithm uses the same random control operation for all queries within a single experiment.
Could a different sequence of control operations fixed in advance reduce the total query complexity?
We show that the $\sqrt d$ overhead at high precision is unavoidable up to logarithmic factors, even with unrestricted coherent query depth and ancillary dimension polynomial in $d$.
The following theorem gives a general query lower bound for nonadaptive algorithms with ancillary dimension at most $k$.

\begin{theorem}\label{thm:main-lower-bound}
For all sufficiently large $d$, all $k\ge1$, and all $0<\varepsilon\le1/4$, every nonadaptive algorithm with ancillary dimension at most $k$ requires
\begin{equation}
\Omega\!\left(
\min\!\left\{
\frac{d^2}{\varepsilon^2},\,
\frac{d^{5/2}}{\varepsilon\sqrt{\log(dk)}}
\right\}\right)
\label{main:eq:lower-bound}
\end{equation}
forward queries to estimate every $d$-dimensional unitary channel within diamond distance $\varepsilon$ with probability at least $2/3$.
\end{theorem}

Theorem~\ref{thm:main-lower-bound} and its proof yield two consequences.
First, changing the sequence of nonadaptive control operations can improve on the query complexity of our ancilla-free algorithm by at most a factor of $O(\sqrt{\log d})$, even with unrestricted coherent query depth and ancillary dimension polynomial in $d$.
Second, for nonadaptive incoherent unitary tomography, our proof gives an $\Omega(d^2/\varepsilon^2)$ query lower bound regardless of the ancillary dimension, consistent with Chen and Oufkir~\cite{chen2026nearoptimal}.
It matches the upper bound of Haah \emph{et al.}~\cite{haah2023queryoptimal}, establishing the optimal $\Theta(d^2/\varepsilon^2)$ query complexity.
To prove Theorem~\ref{thm:main-lower-bound}, we compare the information required to estimate the unknown unitary to accuracy $\varepsilon$ with the information obtainable from each coherent experiment.
We then bound the information per query by accounting for the query depth of each experiment.

\prlsubsection{Information required for tomography.}
We first construct a family of unitaries by introducing small perturbations around a hidden center $V$.
Fix a Hilbert--Schmidt orthonormal basis $\{T_\ell\}$ for traceless Hermitian $d\times d$ matrices.
Let $\{X_\ell\}$ be independent standard Gaussian random variables, and $V$ be an independent Haar-distributed unitary.
For a target error $\varepsilon$ in diamond distance, we define the family of unitaries
\begin{align}
U=V\exp\!\left(\frac{3\ii\varepsilon}{2}H_X\right),
\quad
H_X=\frac{1}{\sqrt d}\sum_{\ell=1}^{d^2-1}X_\ell T_\ell.
\label{eq:unitary-family}
\end{align}
Fig.~\ref{fig:main-tech}(c) illustrates this construction:
left multiplication by the same $V$ rotates every member of the family
and moves its center from $I$ to $V$.

We now consider nonadaptive tomography of this family within diamond distance $\varepsilon$.
The algorithm fixes all quantum experimental settings in advance, independently of $V$ and $X$.
After all measurements, we reveal $V$ to the classical decoder, which uses it together with the measurement result to estimate the unknown $U$.
This extra information can only help classical post-processing, so a lower bound with $V$ available to the decoder also applies to the original tomography problem.
However, keeping $V$ hidden during the quantum experiments is important for this lower-bound construction.
If $V$ were instead known before the experiments, even a nonadaptive protocol could apply $V^\dagger$ after every query, giving $(V^\dagger U)^m=\exp(3\ii m\varepsilon H_X/2)$ and allowing the perturbation to accumulate coherently.
Delaying the revelation keeps the quantum controls independent of $V$, while allowing the decoder to use $V$ to interpret the measurement result.
Since $V$ alone provides no information about $X$, the measurement result must reveal enough about $X$ to estimate $U$ to accuracy $\varepsilon$.

We use the concentration properties of high-dimensional Gaussian vectors to bound how often a fixed estimate can be accurate~\cite{ledoux1996isoperimetry}.
Let $Y$ denote the complete classical result, including the experimental settings and outcomes.
We restrict attention to a region where the operator norm of $H_X$ is bounded by a suitable fixed constant, whose probability tends to one as $d$ grows.
This excludes phase-periodicity ambiguities, allowing channel distances to control Euclidean parameter distances.
For fixed $V$ and $\hat U$, values of $X$ whose channels lie within diamond distance $\varepsilon$ of $\cU_{\hat U}$ give channels within diamond distance $2\varepsilon$ of one another.
Within this region, their separation is smaller by a fixed factor than the typical distance between independent draws of $X$.
Concentration in $d^2-1$ Gaussian dimensions therefore bounds the probability of this compatible set by $\exp[-\Omega(d^2)]$.
To succeed with constant probability, the measurement result must allow the decoder to select an estimate whose compatible set contains the true $X$.
Since the region has probability tending to one, a binary relative-entropy bound~\cite{gerchinovitz2020fano} gives
\begin{equation}
\cI(X:Y\mid V)=\Omega(d^2),
\label{main:eq:required-information}
\end{equation}
where $\cI(X:Y\mid V)$ denotes the conditional mutual information between $X$ and $Y$ given $V$~\cite{cover2006elements}.

\prlsubsection{Information available from a coherent experiment.}
We now consider how much information a single nonadaptive experiment can reveal about $X$.
Fix the settings of experiment $t$, which uses $m$ coherent queries and produces outcome $Y_t$.
The conditional mutual information $\cI(X:Y_t\mid V)$ measures how much the decoder learns, on average, about $X$ from $Y_t$ once $V$ is known.
First, all the information from the experiment must be read from a single final state of dimension $dk$.
Holevo's bound limits the information obtainable from this state to $\log(dk)$ for each fixed center $V$~\cite{watrous2018theory}.

A second bound comes from the sensitivity of the outcome probabilities to the Gaussian perturbation.
To bound this sensitivity, we introduce an environment to purify the output state and denote the joint pure state by $\ket{\Psi}$.
The final POVM acts only on the original output registers, so this description preserves all outcome probabilities.
We can bound their sensitivity by considering how $\ket{\Psi}$ changes with each coordinate $X_\ell$.
By the product rule, $\partial_{X_\ell}\ket{\Psi}$ is a sum of $m$ terms, one from each query of $U$.
Expanding the squared 2-norm $\|\partial_{X_\ell}\ket{\Psi}\|_2^2$ gives $m$ squared terms and $m(m-1)$ cross terms between distinct query positions.
After averaging over the hidden center $V$ and summing over the perturbation directions, the individual query positions contribute $O(\varepsilon^2m)$ to the sensitivity bound, while the cross terms contribute at most $O(\varepsilon^2m^2/d)$.
For the Gaussian prior, the information gain is bounded by this average squared sensitivity~\cite{bobkov2014bounds}.
Thus, for any nonadaptive sequence of control operations, the information obtainable from the experiment is at most $O(\varepsilon^2(m+m^2/d))$.
In Eq.~\eqref{main:eq:response-scale}, the same $m+m^2/d$ dependence arose from averaging the squared amplification over a random control.
Here we fix the experimental settings and, for each perturbation, average the sensitivity over the hidden center.
This second bound is independent of the ancillary dimension $k$, which enters only through the Holevo bound.
Combining the above two bounds gives
\begin{equation}
\cI(X:Y_t\mid V)
=O\!\left(\min\!\left\{\log(dk),\varepsilon^2\!\left(m+\frac{m^2}{d}\right)\right\}\right).
\label{main:eq:single-information}
\end{equation}
The sensitivity bound grows with the query depth, but the information read from the final state cannot exceed $\log(dk)$.
The solid curve in Fig.~\ref{fig:main-tech}(c) shows the smaller of
the two upper bounds, up to constant factors.

Since this experiment uses $m$ queries to produce one outcome, dividing Eq.~\eqref{main:eq:single-information} by $m$ bounds the average information per query.
The sensitivity bound grows as $O(\varepsilon^2+\varepsilon^2m/d)$, while the Holevo bound falls as $\log(dk)/m$.
After separating the term $\varepsilon^2$, we bound the minimum of $\log(dk)/m$ and $\varepsilon^2m/d$ by their geometric mean.
Therefore, at any depth, the information per query is at most $O(\varepsilon^2+\varepsilon\sqrt{\log(dk)/d})$.

For fixed experimental settings, the outcomes are conditionally independent given $(X,V)$, so the total information is at most the sum of the single-experiment bounds.
Nonadaptivity allows us to bound each term using the original Gaussian prior without conditioning on earlier measurement outcomes.
Averaging over the settings preserves this bound because they are chosen independently of $(X,V)$.
Dividing the $\Omega(d^2)$ information requirement in Eq.~\eqref{main:eq:required-information} by the upper bound on information per query gives the query lower bound in Theorem~\ref{thm:main-lower-bound}.

\prlsection{Memory Bounds at Optimal Query Complexity.}
In this section, we ask how much quantum memory is necessary and how much suffices to attain the optimal query complexity without adaptive feedback.
At the optimal query complexity $O(d^2/\varepsilon)$, Theorem~\ref{thm:main-lower-bound} requires $\varepsilon+\sqrt{\log(dk)/d}=\Omega(1)$.
Therefore, for sufficiently small $\varepsilon$ and sufficiently large $d$, the ancillary dimension must satisfy $k=\exp[\Omega(d)]$, corresponding to $\Omega(d)$ ancillary qubits.

To see how much quantum memory suffices, we develop a compression method for implementing parallel algorithms sequentially.
We apply it to the query-optimal parallel tomography algorithm of He, Li, and Yang~\cite{he2026queryoptimal}.

Consider any algorithm that uses $m$ parallel queries to an unknown $d$-dimensional unitary $U$.
A direct sequential implementation applies $U$ to one query register at a time and stores the other $m-1$ query registers in memory.
Storing these registers alone requires ancillary dimension $d^{m-1}$.

To see how this memory cost can be reduced, consider the joint state after the first $j$ of the $m$ queries.
For a purified input, each term in the state-vector expansion contains a product of $j$ matrix entries of $U$, one from each query.
Grouping terms with the same product shows that the ancillary state is supported on a known subspace for every $U$.
These subspaces depend only on the known parallel algorithm, so we can encode them in a common memory register using control operations fixed in advance.
The resulting implementation uses $m$ sequential queries.
Counting the distinct products for each of the $d$ query-register basis states and maximizing over $j\leq m$ gives the peak ancillary dimension bound
\begin{align}
k\le d\binom{m+d^2-1}{d^2-1}.
\end{align}
For every $U$, the sequential implementation has the same outcome distribution as the parallel algorithm and therefore preserves its estimation accuracy and success probability.
Substituting $m=O(d^2/\varepsilon)$ for the algorithm of He, Li, and Yang gives the following result.
\begin{theorem}
\label{thm:main-memory-upper-bound}
For $d\ge 2$ and $0<\varepsilon\le 1$, there is a nonadaptive sequential algorithm that learns any $d$-dimensional unitary channel within diamond distance $\varepsilon$ with probability at least $2/3$.
It uses $O(d^2/\varepsilon)$ queries and has peak ancillary dimension
\begin{equation}
k=\exp\!\left[O\!\left(d^2\log(2+1/\varepsilon)\right)\right].
\label{main:eq:memory-upper-bound}
\end{equation}
\end{theorem}
For fixed $\varepsilon$, an ancillary dimension of $\exp[O(d^2)]$ thus suffices.
For sufficiently large $d$ and $0<\varepsilon\leq1/4$, Theorem~\ref{thm:main-lower-bound} shows that restricting the ancillary dimension to a polynomial in $d$ increases the nonadaptive query complexity by a factor of $\Omega(\min\{1/\varepsilon,\sqrt{d/\log d}\})$.
At high precision, $\varepsilon=O(d^{-1/2})$, this gives a query advantage of $\Omega(\sqrt{d/\log d})$.
The dashed blue curve and the solid green curve in Fig.~\ref{fig:memory-advantage}(b) show this separation, even though both memory dimensions allow arbitrarily long coherent query sequences.

For an $n$-qubit unitary with $d=2^n$ and precision $\varepsilon=d^{-a}$ for fixed $a>0$, $\Omega(d)$ ancillary qubits are necessary for optimal query complexity and $O(d^2\log d)$ suffice.
For example, at $\varepsilon=d^{-1/2}$, sufficient quantum memory gives an exponential query advantage of $2^{n/2}$ over nonadaptive algorithms with $O(n)$ ancillary qubits, up to logarithmic factors in $d$.

\prlsection{Conclusion.}
We have established a quantum memory advantage for nonadaptive unitary tomography with unrestricted coherent query depth.
Our ancilla-free algorithm achieves Heisenberg scaling at high precision and is nearly optimal even among nonadaptive algorithms with ancillary dimension polynomial in $d$.
In this regime, sufficient quantum memory reduces the query complexity by a factor of $\sqrt d$, up to logarithmic factors in $d$.
We have also derived lower and upper bounds on the ancillary memory needed to attain optimal query complexity without adaptive feedback.
The upper bound follows from compressing a query-optimal parallel algorithm into an exact sequential implementation.
Our results show that coherent queries alone suffice for Heisenberg scaling, but increasing coherent query depth cannot fully compensate for limited quantum memory.

There are several directions for future work.
First, the minimum ancillary memory needed to attain optimal query complexity remains to be determined.
Second, closing the remaining logarithmic gap between our query upper and lower bounds would determine the optimal query complexity under polynomial ancillary dimension.
Third, recent results on general channel tomography~\cite{bravoprieto2026quantum,chen2026channel} motivate extending our memory bounds beyond unitary channels.

\paragraph*{\textbf{Acknowledgments.}}
C.Z., X.Y., and Z.Z. acknowledge support from 
the National Natural Science Foundation of China (62471126), 
the Jiangsu Frontier Technology Research and Development Plan (BF2025066), and
the Fundamental Research Funds for the Central Universities (2242022k60001). 
K.W. acknowledges support from 
the Quantum Science and Technology-National Science and Technology Major Project (2025ZD0300300) and
the National Natural Science Foundation of China (12504584).

\paragraph*{\textbf{AI Disclosure.}}
The query complexity of learning algorithm was derived with the help of GPT-6 Astra. 
The direction of proving the lower bound is suggested by authors and completed by GPT-6 Astra.
The authors devised the overall proof strategy and worked through the technical derivations to bring out the main ideas and make the proofs easier to follow.
The authors claim responsibility for any errors and omissions.

% \bibliography{references}
%apsrev4-2.bst 2019-01-14 (MD) hand-edited version of apsrev4-1.bst
%Control: key (0)
%Control: author (8) initials jnrlst
%Control: editor formatted (1) identically to author
%Control: production of article title (0) allowed
%Control: page (0) single
%Control: year (1) truncated
%Control: production of eprint (0) enabled
%

\onecolumngrid
\newpage

\renewcommand{\addcontentsline}{\oldacl}
\renewcommand{\tocname}{Supplemental Material
%  for \\ ``\thetitle''
}
\setcounter{tocdepth}{2} % Show sections and subsections only.
\begingroup
\makeatletter
% REVTeX's TOC entries do not honor tocdepth; hide level 3 explicitly.
\let\l@subsubsection\@gobbletwo
\makeatother
\tableofcontents
\endgroup

\appendix
\numberwithin{equation}{section}
\allowdisplaybreaks[2]

\section{Related Work}
\label{sec:related-works}

In this section, we review related work on unitary tomography and the role of ancillary memory in quantum channel learning.

\begin{table}[!htbp]
\centering
\normalsize
\setlength{\tabcolsep}{3.5pt}
\renewcommand{\arraystretch}{1.45}
\newcommand{\resultcell}[1]{\(\vcenter{\vskip2pt\hbox{\shortstack{#1}}\vskip2pt}\)}
\begin{tabular}{lccccc}
\toprule
& \textbf{Access} & \makecell{\textbf{Ancillary memory}\\\textbf{dimension} $k$}
& \textbf{Nonadaptive} & \textbf{Upper bound} & \textbf{Lower bound} \\
\midrule
\cite{haah2023queryoptimal,chen2026nearoptimal} & Incoherent & \ding{55} & \ding{51}
& $O(d^2/\varepsilon^2)$~\cite{haah2023queryoptimal}
& $\Omega(d^2/\varepsilon^2)$~\cite{chen2026nearoptimal} \\
\midrule
\cite{haah2023queryoptimal} & Sequential & \ding{55} & \ding{55}
& $O(d^2/\varepsilon)$ & \\
\cite{yang2020optimal} & Parallel & Unrestricted & \ding{51}
& $O(d^{5/2}/\varepsilon)$ & \\
\cite{he2026optimal,chen2026channel} & Parallel & Unrestricted & \ding{51}
& $O(\min\{d^2/\varepsilon^2,d^{5/2}/\varepsilon\})$ & \\
\cite{scully2026nearoptimal} & Parallel & Unrestricted & \ding{51}
& $O(d^2\log d/\varepsilon)$ & \\
\cite{he2026queryoptimal} & Parallel & Unrestricted & \ding{51}
& $O(d^2/\varepsilon)$
& \multirow{-5}{*}{{$\Omega(d^2/\varepsilon)$~\cite{haah2023queryoptimal}}} \\
\midrule
\rowcolor[HTML]{E5F3E8}[\tabcolsep][\tabcolsep]
\textbf{This work} & Sequential & $1\le k\le d^{O(1)}$ & \ding{51}
& \resultcell{$O(\min\{d^2/\varepsilon^2,d^{5/2}/\varepsilon\})$ \\
              {\footnotesize ancilla-free (Thm.~\ref{thm:upper-bound})}}
& \resultcell{$\Omega(\min\!\{d^2/\varepsilon^2,\,
              d^{5/2}/(\varepsilon\sqrt{\log d})\})$\\
              {\footnotesize (Thm.~\ref{lb:thm:lower-bound})}} \\
\bottomrule
\end{tabular}
\caption{Query complexity of estimating a $d$-dimensional unitary channel within diamond distance $\varepsilon$ with constant success probability.
In the ancillary memory column, \ding{55} denotes ancilla-free.
The shaded lower bound holds for sufficiently large $d$ and $0<\varepsilon\le1/4$.
The lower bound of Haah \emph{et al.}~\cite{haah2023queryoptimal} is stated for $0<\varepsilon<1/8$. 
}
\label{tab:unitary-tomography}
\end{table}

\paragraph*{\textbf{Unitary tomography.}}
Haah, Kothari, O'Donnell, and Tang~\cite{haah2023queryoptimal} estimate a $d$-dimensional unitary channel within diamond distance $\varepsilon$ with constant success probability using $O(d^2/\varepsilon^2)$ queries in nonadaptive, ancilla-free incoherent experiments.
Chen and Oufkir~\cite{chen2026nearoptimal} give a matching $\Omega(d^2/\varepsilon^2)$ lower bound for incoherent unitary tomography, even with adaptive feedback.
With coherent queries and adaptive feedback, Haah \emph{et al.} use successive estimates to choose subsequent control operations and attain the optimal $\Theta(d^2/\varepsilon)$ query complexity without ancillary quantum memory.
For nonadaptive algorithms, the parallel construction of Yang, Renner, and Chiribella achieves $O(d^{5/2}/\varepsilon)$ query complexity~\cite{yang2020optimal,haah2023queryoptimal}.
Later, Chen \emph{et al.}~\cite{chen2026channel} and He \emph{et al.}~\cite{he2026optimal} obtained parallel algorithms with query complexity $O(\min\{d^2/\varepsilon^2,d^{5/2}/\varepsilon\})$.
In contrast, our ancilla-free algorithm attains the same complexity using sequential coherent queries without adaptive feedback.
Recently, Scully and Zhou~\cite{scully2026nearoptimal} obtained near-optimal query complexity with parallel queries, and He, Li, and Yang~\cite{he2026queryoptimal} attained the optimal $\Theta(d^2/\varepsilon)$ query complexity.
These parallel algorithms do not impose a limit on ancillary memory.
In this work, we consider nonadaptive tomography with limited ancillary quantum memory while allowing unrestricted coherent query depth.

The shaded rows in Tables~\ref{tab:unitary-tomography} and~\ref{tab:unitary-memory} summarize our two main results for nonadaptive sequential unitary tomography:
\begin{enumerate}[1.]
\item
Our ancilla-free algorithm uses $O(\min\{d^2/\varepsilon^2,d^{5/2}/\varepsilon\})$ queries.
Our lower bound shows that it is nearly optimal even among algorithms with ancillary dimension polynomial in $d$ and unrestricted coherent query depth.

\item
We bound the ancillary memory needed to attain the optimal $O(d^2/\varepsilon)$ query complexity.
For sufficiently large $d$ and sufficiently small $\varepsilon$, Corollary~\ref{lb:cor:memory} gives a necessary ancillary dimension of $\exp[\Omega(d)]$.
Dimension $\exp[O(d^2\log(2+1/\varepsilon))]$ suffices through an exact sequential implementation of the parallel algorithm of He, Li, and Yang~\cite{he2026queryoptimal}.
Together with our limited-memory query lower bound, this establishes a quantum memory advantage even when coherent query depth is unrestricted.
\end{enumerate}

\begin{table}[t]
\centering
\normalsize
\setlength{\tabcolsep}{10pt}
\renewcommand{\arraystretch}{1.45}
\newcommand{\resultcell}[1]{\(\vcenter{\vskip2pt\hbox{\shortstack{#1}}\vskip2pt}\)}
\begin{tabular}{ccccc}
\toprule
& \multirow{2}{*}{\textbf{Access}} & \multirow{2}{*}{\textbf{Nonadaptive}}
& \multicolumn{2}{c}{\textbf{Ancillary dimension} $k$} \\
\cmidrule(lr){4-5}
& & & \textbf{Necessary} & \textbf{Sufficient} \\
\midrule
\cite{haah2023queryoptimal} & Sequential & \ding{55} & ---
& \ding{55} (ancilla-free) \\
\cite{he2026queryoptimal} & Parallel & \ding{51} & --- & --- \\
\midrule
\rowcolor[HTML]{E5F3E8}[\tabcolsep][\tabcolsep]
\textbf{This work} & Sequential & \ding{51}
& \resultcell{$\exp[\Omega(d)]$\\{\footnotesize (Cor.~\ref{lb:cor:memory})}}
& \resultcell{$\exp[O(d^2\log(2+1/\varepsilon))]$\\{\footnotesize (Thm.~\ref{ub:thm:memory-upper})}} \\
\bottomrule
\end{tabular}
\caption{Ancillary memory bounds for estimating a unitary channel within diamond distance $\varepsilon$ at the optimal query complexity $\Theta(d^2/\varepsilon)$ and constant success probability.
The shaded necessary bound holds for sufficiently large $d$ and sufficiently small $\varepsilon>0$.
A dash indicates that no memory bound is listed under this convention. 
}
\label{tab:unitary-memory}
\end{table}

\paragraph*{\textbf{Memory advantages in other channel learning tasks.}}
Previous studies have established quantum memory advantages in channel learning under different access models and for different estimation tasks.
For tomography of general quantum channels, Bravo-Prieto, Gong, and Mele~\cite{bravoprieto2026quantum} extend the incoherent lower bound of Oufkir~\cite{oufkir2023sampleoptimal} to adaptive experiments.
Their bound, together with coherent tomography algorithms~\cite{mele2025optimal,chen2026channel}, establishes a query advantage over incoherent algorithms, even with ancillary registers initialized for each query and adaptive feedback.
Their comparison uses an incoherent baseline, whereas ours allows unrestricted coherent query depth for both the small- and large-memory algorithms.

For Pauli-channel tomography in diamond distance, the lower bound of Fawzi, Oufkir, and Fran\c{c}a~\cite{fawzi2023lower} implies an $\Omega(d^3/\varepsilon^2)$ query complexity for ancilla-free nonadaptive algorithms, even with arbitrarily long coherent query sequences interleaved with unital control operations.
An ancillary register of dimension $d$ enables Bell sampling with $O(d^2/\varepsilon^2)$ queries, giving a quantum memory advantage of at least a factor of $d$ in query complexity~\cite{fawzi2023lower}.
In our unitary setting, even ancillary dimension polynomial in $d$ is insufficient to attain the optimal query complexity nonadaptively at high precision.
For estimating all eigenvalues of an $n$-qubit Pauli channel at constant additive error, Chen and Gong~\cite{chen2025logarithmic} show that $O(\log n)$ ancillary qubits provide an exponential quantum memory advantage in measurement complexity over ancilla-free algorithms.

\section{Preliminaries}\label{sec:preliminaries}

Throughout the appendices, $d\ge2$ is an integer, and $\U(d)=\{U\in\mathbb C^{d\times d}:U^\dagger U=I_d\}$ denotes the unitary group.
The unknown channel is $\cU_U(X)=UXU^\dagger$, with $U\in\U(d)$.
We write $[d]=\{1,\ldots,d\}$.
Let $\HH$ be the real vector space of traceless Hermitian matrices,
\begin{align}
\HH=\{H\in\mathbb C^{d\times d}:H=H^\dagger,\ \tr[H]=0\}.
\end{align}
For Hermitian $X$, its Hilbert--Schmidt orthogonal projection onto $\HH$ is $\Pi_0(X)=X-\tr[X]I/d$.
For arbitrary complex matrices of the same size, we write
$\ip{X}{Y}=\tr[X^\dagger Y]$ for the Hilbert--Schmidt inner product.
We use the operator norm $\op X=\sqrt{\lambda_{\max}(X^\dagger X)}$ and the trace norm $\norm X1=\tr[\sqrt{X^\dagger X}]$.
For a complex matrix $A$, its absolute value is $|A|=\sqrt{A^\dagger A}$.
The Frobenius norm is $\fr X=\sqrt{\ip X X}$, and all logarithms are natural unless a base is specified.
For real or complex vectors $x$, we use $\|x\|_2=(\sum_j|x_j|^2)^{1/2}$ and $\|x\|_\infty=\max_j|x_j|$.
For Hermitian matrices $A,B$, we write $A\preceq B$ if $B-A$ is positive semidefinite.
For nonnegative quantities $f$ and $g$, we write $f=O(g)$ if $f\le Cg$ for some universal constant $C>0$, and $f=\Omega(g)$ if $cg\le f$ for some universal constant $c>0$.
We write $f=\Theta(g)$ if there exist universal constants $0<c\le C<\infty$ such that $cg\le f\le Cg$.
Each bound holds throughout the stated parameter range.

Vectorization and the unnormalized Choi operator are
\begin{equation}
\kk{W}=(W\otimes I)\sum_{j=1}^d\ket{jj},\qquad
\Upsilon_W=\kk{W}\!\bb{W},\qquad 
\vip{X}{Y}=\tr[X^\dagger Y].
\label{eq:choi-convention}
\end{equation}
Our convention also gives
\begin{equation}
\kk{ABC}=(A\otimes C^{\mathsf T})\kk B.
\label{eq:vectorization}
\end{equation}
In particular, $\tr[\Upsilon_W]=d$ and $\fr{\Upsilon_W}^2=d^2$ for unitary $W$.

\subsection{Channel distance measures and learning access}
\label{sec:access-model}

The symbol $U\doteq V$ means equality up to a global phase.
For Hermitian $H$, define
\begin{equation}
\pr H:=\min_{c\in\mathbb R}\op{H-cI}
=\frac{\lambda_{\max}(H)-\lambda_{\min}(H)}2.
\label{eq:projective-norm}
\end{equation}
For every Hermitian $H$, $\pr H\le\op H$; if $H\in\HH$, then $\op H\le2\pr H$.

\paragraph*{\textbf{Distance measures.}}
In this work, we will use the following distance measures.

\begin{definition}[Distance measures]
\leavevmode
\begin{enumerate}
\item For quantum channels $\cE,\cF$ with input space $\mathbb C^d$ and a common output space, define the diamond distance~\cite{watrous2018theory}
\begin{equation}
\norm{\cE-\cF}{\diamond}
:=\max_{\substack{\rho\succeq0\\\tr[\rho]=1}}
\norm{\bigl[(\cE-\cF)\otimes\cI_d\bigr](\rho)}{1},
\label{eq:diamond-distance}
\end{equation}
where $\rho$ acts on $\mathbb C^d\otimes\mathbb C^d$ and $\cI_d$ is the identity channel on the reference system.
\item For unitaries $U,V\in\U(d)$, define the phase-invariant operator-norm distance~\cite[Definition~1.4]{haah2023queryoptimal}
\begin{equation}
\dph(U,V):=\min_{\theta\in\mathbb R}\op{U-e^{\ii\theta}V}.
\label{eq:phase-distance}
\end{equation}
\item For unitaries $U,V\in\U(d)$, define the intrinsic and projective geodesic distances~\cite[Definition~1.5]{haah2023queryoptimal} by
\begin{align}
\operatorname{dist}(U,V)
:=\inf_{\substack{\gamma(0)=U\\\gamma(1)=V}} \int_0^1\op{\dot\gamma(t)}\,\dd t, 
\qquad
\dgeo(U,V)
:=\inf_{\theta\in\mathbb R} \operatorname{dist}(U,e^{\ii\theta}V).
\label{eq:geodesic-distance}
\end{align}
Here $\gamma(t)$ ranges over smooth paths of unitary matrices, $0\le t\le1$, and $\dot\gamma(t)$ denotes its derivative.
\end{enumerate}
\end{definition}

The following lemma describes the relationships between the distance measures. 

\begin{lemma}[Relations between distance measures]\label{lem:metric-update}
\leavevmode
\begin{enumerate}
\item For unitaries $U,V\in\U(d)$, the projective geodesic distance has the equivalent expression
\begin{equation}
\dgeo(U,V)=
\min_{\substack{H=H^\dagger\\e^{\ii H}\doteq UV^\dagger}}\pr H,
\label{eq:geodesic-logarithm}
\end{equation}
where the minimum is attained.
\cite[Proposition~1.6]{haah2023queryoptimal} gives
\begin{equation}
\frac12\norm{\cU_U-\cU_V}{\diamond}
\le\dgeo(U,V)\le\frac\pi2\dph(U,V).
\label{eq:metric-comparison}
\end{equation}
\item If $\dgeo(U,V)<\pi/2$, one can choose $H\in\HH$ with $U\doteq e^{\ii H}V$ and
\begin{align}
\op H\le2\dgeo(U,V).
\end{align}
\item For any Hermitian $H$ with $U\doteq e^{\ii H}V$, every Hermitian matrix $L$ satisfies
\begin{equation}
\dgeo(U,e^{\ii L}V)\le\pr{H-L}.
\label{eq:update-distance}
\end{equation}
\end{enumerate}
\end{lemma}

\begin{proof}
\emph{{{Proof of Lemma~\ref{lem:metric-update}(a).}}}
For any unitary $W$, \cite[Lemma~3.2(a)]{haah2023queryoptimal}
shows that a Hermitian logarithm of $W$ with eigenvalues in $[-\pi,\pi]$
has operator norm $\operatorname{dist}(I,W)$.
Every Hermitian logarithm $L$ of $W$ also gives an exponential path
$e^{\ii tL}$ of length $\op L$. Consequently,
\begin{align}
\operatorname{dist}(I,W)
=\min_{\substack{L=L^\dagger\\e^{\ii L}=W}}\op L.
\end{align}
The function $\theta\mapsto\operatorname{dist}(U,e^{\ii\theta}V)$
is continuous and $2\pi$-periodic, so its infimum is attained on
$[0,2\pi]$. Using invariance of path length under multiplication
by fixed unitaries and reversal of paths, we obtain
\begin{align}
\dgeo(U,V)
=\min_{\substack{L=L^\dagger\\e^{\ii L}\doteq UV^\dagger}}\op L.
\end{align}
To replace the operator norm by $\pr\cdot$, observe that
$e^{\ii(H-cI)}=e^{-\ii c}e^{\ii H}$.
Thus, we have
\begin{align}
\min_{\substack{L=L^\dagger\\e^{\ii L}\doteq UV^\dagger}}\op L
&=\min_{\substack{H=H^\dagger\\e^{\ii H}\doteq UV^\dagger}}
\min_{c\in\mathbb R}\op{H-cI}
=\min_{\substack{H=H^\dagger\\e^{\ii H}\doteq UV^\dagger}}\pr H.
\end{align}
A minimizing $L$ in the preceding display also attains the final
minimum, since $\pr L\le\op L$ and the two minima are equal.
This proves Eq.~\eqref{eq:geodesic-logarithm}, including attainment.

\emph{{{Proof of Lemma~\ref{lem:metric-update}(b).}}}
Choose any minimizer $L$ in Eq.~\eqref{eq:geodesic-logarithm} and set $H=\Pi_0(L)$.
Then $H\in\HH$ satisfies
$U\doteq e^{\ii H}V$ and $\pr H=\dgeo(U,V)$.
The inequality $\op H\le2\pr H$ then gives the claimed norm bound.

\emph{{{Proof of Lemma~\ref{lem:metric-update}(c).}}}
For Hermitian $H,L$ with $U\doteq e^{\ii H}V$, choose $c\in\mathbb R$ with $\op{H-L-cI}=\pr{H-L}$ and consider the path $\gamma(t)=e^{\ii t(L+cI)}e^{\ii(1-t)H}V$, $0\le t\le1$.
Its endpoints agree with $U$ and $e^{\ii L}V$ up to global phase. 
Differentiation and unitary invariance of the operator norm give
\begin{align}
\dot\gamma(t)
&=\ii e^{\ii t(L+cI)}(L+cI-H)e^{\ii(1-t)H}V,\notag\\
\op{\dot\gamma(t)}
&=\op{L+cI-H}=\pr{H-L}.
\end{align}
Its length is therefore $\pr{H-L}$.
Multiplying the path by a constant phase makes its initial point
exactly $U$ without changing its length. The definition in
Eq.~\eqref{eq:geodesic-distance} then gives Eq.~\eqref{eq:update-distance}.
\end{proof}

\paragraph*{\textbf{Learning access.}}
We next specify the nonadaptive access model for learning the unknown unitary.

\begin{definition}[Nonadaptive unitary learning access]\label{lb:def:protocol}
We consider the following access model for learning an unknown unitary channel $\cU_U(\cdot) = U(\cdot)U^\dagger$, where $U\in \U(d)$, 
\begin{itemize}
\item forward queries to the unknown unitary $U$;
\item the use of quantum memory consisting of a $k$-dimensional ancillary register in addition to the $d$-dimensional query register, where $k\geq1$;
\item control operations given by known completely positive, trace-preserving channels on the query and ancillary registers, followed by an arbitrary joint POVM on these registers;
\item intermediate measurements with outcomes either discarded or stored only in the query and ancillary registers;
\item nonadaptive: the input state, number of queries, control operations, and final measurement of each experiment are chosen before any experiment and are not adjusted based on the previous measurement outcomes.
\end{itemize}
The complete design may be randomized independently of $U$.
For each fixed design, experiments are independently initialized,
are measured separately, and retain no quantum information
between experiments.
For an experiment using $m$ queries, the state before the final measurement can be expressed as
\begin{align}
\rho(U)
= \bigl(\cC_m\circ(\cU_U\otimes\cI_k)\circ\cC_{m-1}\circ\cdots
\circ\cC_1\circ(\cU_U\otimes\cI_k)\circ\cC_0\bigr)(\ketbra\psi),
\label{lb:eq:block}
\end{align}
where $\cI_k$ is the identity channel on the $k$-dimensional ancillary system, $\ket\psi\in\mathbb C^d\otimes\mathbb C^k$, and each $\cC_j$ is a control operation on the joint query and ancillary registers.
A fixed pure input $\ket\psi$ suffices because the first control operation $\cC_0$ can prepare any prescribed joint state of the query and ancillary registers.
Additionally, the case $k=1$ is called ancilla-free.
\end{definition}

Therefore, in this work, we consider the nonadaptive sequential access model with limited quantum memory. 
This model also contains the nonadaptive parallel access model when the ancillary dimension $k$ is sufficiently large.

\subsection{Haar measure}

All Haar measures below are normalized probability measures.
We write $\mu_{\rm H}$ for Haar measure on $\U(d)$ and $\bF$ for the swap on $\mathbb C^d\otimes\mathbb C^d$.
We also write $\dd W$ for normalized Haar measure on $\U(d)$.

\begin{lemma}[Weingarten Calculus~\cite{mele2024introduction}]
\label{lem:Weingarten}
For Haar random unitary $V\in\U(d)$ and arbitrary $d\times d$ matrices $X,Y$,
\begin{align}
\bE_V[VXV^\dagger]
&=\frac{\tr[X]}d I,
\label{eq:haar-first-moment} \\
\bE_V[(VXV^\dagger)\otimes(VYV^\dagger)]
&=\frac{\tr[X]\tr[Y]-\tr[XY]/d}{d^2-1}I + \frac{\tr[XY]-\tr[X]\tr[Y]/d}{d^2-1}\bF.
\label{eq:haar-second-moment}
\end{align}
Here the identity in the second line acts on $\mathbb C^d\otimes\mathbb C^d$.
\end{lemma}

For a Haar random state $\ket\psi\in\mathbb C^d$ and every integer $t\ge1$, we have~\cite{mele2024introduction}
\begin{equation}
\bE_\psi[\ketbra{\psi}^{\otimes t}]
=\frac{\sum_{\sigma\in S_t}P_\sigma}{d(d+1)\cdots(d+t-1)},
\label{eq:Haar-state-moments}
\end{equation}
Here $S_t$ is the permutation group on $t$ elements, and $P_\sigma$ permutes the tensor factors according to $\sigma$.
For Haar random unitary $U\in\U(d)$, we have~\cite{diaconis2001linear}
\begin{equation}
\bE_{U\sim\mathrm{Haar}}|\tr[U^k]|^2=\min\{k,d\},\qquad k\ge1.
\label{eq:trace-power}
\end{equation}

\begin{lemma}
\label{lem:choi-snapshot}
Fix a unitary $W\in\U(d)$, draw a Haar random input $\ket\psi$, and measure $W\ket\psi$ in an independently chosen Haar random basis.
If $\ket\phi$ is the measurement result, then~\cite{li2025nearly}
\begin{equation}
\hat X=d(d+1)^2 \bigl(\ketbra\phi\otimes(\ketbra\psi)^{\mathsf T}\bigr)-(d+2)I,
\qquad \bE[\hat X]=\Upsilon_W.
\label{eq:snapshot}
\end{equation}
\end{lemma}

For a Hilbert--Schmidt orthonormal basis $\{T_a\}_{a=1}^{d^2-1}$ of $\HH$,
let $\ket{\Phi}=\sum_j\ket{jj}$. 
We have
\begin{align}
\sum_a T_a\otimes T_a &= \bF-\frac1d I, \qquad
\sum_a T_a\otimes T_a^{\mathsf T} = \ket{\Phi}\bra{\Phi}-\frac1d I, \qquad
\sum_aT_aXT_a = \tr[X]I-\frac Xd, \qquad
\sum_aT_a^2 = \frac{d^2-1}{d}I.
\label{eq:basis-indentities} 
\end{align}

\section{Ancilla-free unitary tomography algorithm}
\label{app:learning-algorithm}

In this section, we present an ancilla-free unitary tomography algorithm that uses $O(\min\{d^2/\varepsilon^2,d^{5/2}/\varepsilon\})$ queries to learn an unknown unitary channel within diamond distance $\varepsilon$.
We first introduce the algorithm in Appendix~\ref{app:protocol} and then analyze its query complexity in Appendix~\ref{sec:query-complexity}.

\subsection{Algorithm}
\label{app:protocol}

\paragraph*{\textbf{Overview of the algorithm.}}
The algorithm combines a constant-accuracy initialization with successive refinement steps.
First, we estimate the unknown unitary $U$ to constant accuracy using a nonadaptive ancilla-free base tomography~\cite{haah2023queryoptimal}.
The refinement experiments are organized into $J$ independent batches with increasing query depths.
Batch $j$, for $j=0,\ldots,J-1$, contains $N_j$ experiments at a prescribed query depth $m_j$.
Unlike the adaptive bootstrap of Haah \emph{et al.}~\cite{haah2023queryoptimal}, \emph{our quantum settings do not depend on previous measurement outcomes}; the estimates are updated only during classical post-processing.
The number of batches, their sizes and query depths, and all state preparations, control operations, and measurement bases are chosen before any measurement outcomes are obtained.
All experimental data can therefore be collected before the classical refinement begins.

For each refinement experiment, we independently sample a Haar random input state $\ket\psi$, a Haar random unitary $V$ for the control operation, and a Haar random measurement basis.
We prepare $\ket\psi$ and apply $V$ followed by $U$, repeating this pair $m_j$ times.
The same $V$ is used throughout the experiment, giving the final state
\begin{align}
(UV)^{m_j}\ket\psi.
\end{align}
We measure this state in the Haar random basis and retain the classical record $(V,\ket\psi,\ket\phi)$, where $\ket\phi$ denotes the basis vector corresponding to the observed outcome.

Classical processing begins by decoding the initialization data to obtain a constant-accuracy estimate $Z_0$.
We then process the refinement batches in order.
Given $Z_j$, batch $j$ provides an estimate $\hat H_j$ of the residual error, from which we form
\begin{align}
Z_{j+1}=e^{\ii\hat H_j}Z_j.
\end{align}
After processing all $J$ batches, we return $\hat U=Z_J$.

We next describe the update rule, then specify the query depths and batch sizes needed to reach the target accuracy.

\paragraph*{\textbf{The rule of updating the estimator.}}
At round $j$, we use $N=N_j$ and $m=m_j$.
Let $Z$ be the current estimate obtained from the previous classical processing.
Then, there exists a Hermitian matrix $H\in\HH$ such that $U\doteq e^{\ii H}Z$.
For each experiment, the current estimate $Z$ defines the reference unitary
\begin{equation}
W:=ZV, 
\label{eq:reference-control}
\end{equation}
which is a known classical matrix used only in post-processing.
The corresponding reference output is $W^m\ket\psi$, while the actual output is $(e^{\ii H}W)^m\ket\psi$ up to a global phase.
Applying Lemma~\ref{lem:choi-snapshot} gives
\begin{equation}
\bE[\hat X\mid V]=\Upsilon_{(e^{\ii H}W)^m},
\end{equation}
where $\hat{X}$ is defined in Eq.~\eqref{eq:snapshot}.

To describe the influence of a small estimation error, define the linear map
\begin{equation}
\cD_{W,m}(T):=\left.\frac{\dd}{\dd t}\Upsilon_{(e^{\ii tT}W)^m}\right|_{t=0}.
\label{eq:derivative}
\end{equation}
Here $T$ specifies the error direction and $t$ its amplitude.
For fixed $W,m,T$, the Choi operator of the $m$-query experiment satisfies
\begin{align}
\Upsilon_{(e^{\ii tT}W)^m}
=\Upsilon_{W^m}+t\,\cD_{W,m}(T)+O(t^2),\qquad t\to0.
\end{align}
The map $\cD_{W,m}$ thus describes how a small coherent error in the current estimate changes the Choi operator of the experiment to first order.
Let $\cD_{W,m}^*$ denote the adjoint of this linear map with respect to the real Hilbert--Schmidt inner products.
For every Hermitian $d^2\times d^2$ matrix $X$, its value $\cD_{W,m}^*(X)\in\HH$ is characterized by
\begin{align}
\ip{T}{\cD_{W,m}^*(X)}=\ip{\cD_{W,m}(T)}{X}, \quad \text{for all } T\in\HH.
\end{align}
We use this adjoint to convert the observed snapshot residual into a correction of the current estimate.
For $N$ independent experiments at the same depth $m$ and with the same reference $Z$, define
\begin{equation}
\hat H=\frac1N \frac{1}{\Gamma_{d,m}}\sum_{s=1}^N \Delta_s,
\qquad
\Delta=\frac{1}{2d}\cD_{W,m}^*(\hat X-\Upsilon_{W^m}),
\label{eq:update-matrix-definition}
\end{equation}
where $\Delta_s$ is obtained from the $s$-th experiment in the batch and the normalization factor is
\begin{equation}
\Gamma_{d,m}
=m+2\sum_{s=1}^{m-1}(m-s)\frac{\min\{s,d\}-1}{d^2-1}.
\label{eq:Gamma-definition}
\end{equation}
However, evaluating $\Delta$ directly from Eq.~\eqref{eq:update-matrix-definition} involves the $d^2\times d^2$ matrices $\hat X$ and $\Upsilon_{W^m}$.
The following lemma expresses $\Delta$ using $d\times d$ matrices formed from $W=ZV$ and the recorded vectors $\ket\psi,\ket\phi$.
It also gives the identity that justifies the normalization of the average correction.

\begin{lemma}[Explicit update and normalization]
\label{lem:normalization}
Fix a unitary $W$, an integer $m\ge1$, and unit vectors $\ket\psi,\ket\phi$.
The update matrix in Eq.~\eqref{eq:update-matrix-definition} admits the explicit expression
\begin{equation}
\Delta=\frac{\ii(d+1)^2}{2}\sum_{r=0}^{m-1}W^{-r}
\bigl[W^m\ketbra{\psi}W^{-m},\ketbra{\phi}\bigr]W^r\in\HH.
\label{eq:explicit-and-frame}
\end{equation}
For Haar random unitary $W$, we have 
\begin{align}
\bE_W[\cD_{W,m}^*\cD_{W,m}](T)
=2d\Gamma_{d,m}T,\qquad T\in\HH.
\end{align}
\end{lemma}
Lemma~\ref{lem:normalization} is proved in Appendix~\ref{app:proof-normalization}.
Combining the corrections as in Eq.~\eqref{eq:update-matrix-definition} gives $\hat H$ and hence the updated estimate
\begin{align}
\hat U=e^{\ii\hat H}Z.
\end{align}
By the normalization identity, for a residual error $H=tT$ with $T\in\HH$, the first-order term in the mean update $\bE[\Delta]$ is $\Gamma_{d,m}\,tT$.
Dividing by $\Gamma_{d,m}$ therefore makes the mean correction $\bE[\hat H]$ reproduce $H$ to first order.
We then bound $\Gamma_{d,m}$ in terms of the dimension $d$ and query depth $m$, in order to analyze the query complexity. 

\begin{lemma}
\label{lem:Gamma-bounds}
For integers $d\ge2$ and $m\ge1$, the factor defined in Eq.~\eqref{eq:Gamma-definition} satisfies
\begin{equation}
\max\!\left\{m,\frac{m^2}{d+1}\right\}\le\Gamma_{d,m}\le m+m^2/d,\qquad
\Gamma_{d,2m}\le4\Gamma_{d,m}.
\label{eq:Gamma-bounds}
\end{equation}
\end{lemma}

\begin{proof}
Let $x_+=\max\{x,0\}$, we have $\min\{s,d\}-1=d-1-(d-s)_+$ in Eq.~\eqref{eq:Gamma-definition}.
Using $\sum_{s=1}^{d-1}(d-s)=d(d-1)/2$ and $m-(m-s)_+=\min\{m,s\}$ gives
\begin{align}
\Gamma_{d,m}=\frac{m^2}{d+1}+\frac{2}{d^2-1}\sum_{s=1}^{d-1}(d-s)\min\{m,s\}.
\end{align}
Evaluating the sum separately for $s\le m$ and $s>m$ gives
\begin{equation}
\Gamma_{d,m}=
\begin{cases}
m+\dfrac{m(m-1)(m-2)}{3(d^2-1)},&m\le d,\\[2mm]
\dfrac{d^2+d+3m^2}{3(d+1)},&m\ge d.
\end{cases}
\label{eq:Gamma-closed}
\end{equation}
Eq.~\eqref{eq:Gamma-definition} gives $\Gamma_{d,m}\ge m$.
Bounding $\min\{m,s\}$ between $0$ and $m$ in the sum gives
\begin{align}
\frac{m^2}{d+1}\le\Gamma_{d,m}\le\frac{m^2+dm}{d+1}\le m+\frac{m^2}{d}.
\end{align}
Doubling $m$ quadruples the quadratic term and at most doubles each summand, since $\min\{2m,s\}\le2\min\{m,s\}$.
Thus $\Gamma_{d,2m}\le4\Gamma_{d,m}$.
The two lower bounds and $d\ge2$ also give
\begin{equation}
m+m^2/d\le (2+1/d)\Gamma_{d,m}\le \tfrac52\Gamma_{d,m}.
\label{eq:Gamma-comparison}
\end{equation}
Together with $\Gamma_{d,m}\le m+m^2/d$, this yields $\Gamma_{d,m}=\Theta(m+m^2/d)$.
\end{proof}

We next combine these bounds with the error estimates for $\hat H$ to choose the query depth and batch size for each refinement step.

\subsection{Query complexity}
\label{sec:query-complexity}

Taking expectations in Eq.~\eqref{eq:update-matrix-definition} over the experimental randomness and using the conditional unbiasedness of $\hat X$ gives
\begin{equation}
\bE[\hat H]=\cM_{d,m}(H)
:=\frac1{2d\Gamma_{d,m}}\bE_W\cD_{W,m}^*
\bigl(\Upsilon_{(e^{\ii H}W)^m}-\Upsilon_{W^m}\bigr).
\label{eq:mean-correction}
\end{equation}
The accuracy of an update is governed by the nonlinear bias $\cM_{d,m}(H)-H$ and the statistical fluctuation $\hat H-\cM_{d,m}(H)$.
Lemma~\ref{lem:metric-update} relates these errors to the diamond distance of the updated estimate:
\begin{align}
\frac12\|\cU_U-\cU_{\hat{U}}\|_\diamond
&\le\pr{\hat H-H}
\le \underbrace{\pr{\cM_{d,m}(H)-H}}_{\text{nonlinear bias}}
+\underbrace{\op{\hat H-\cM_{d,m}(H)}}_{\text{statistical error}}.
\label{eq:main-error-decomposition}
\end{align}
We next bound the nonlinear bias and statistical error separately.
\begin{lemma}[Nonlinear bias error]\label{lem:nonlinear-bias}
For every $m\ge1$ and $H\in\HH$,
\begin{equation}
\pr{\cM_{d,m}(H)-H}
\le48\Gamma_{d,m}\op H^2\pr H.
\label{eq:nonlinear-bias}
\end{equation}
\end{lemma}

\begin{lemma}[Statistical error]\label{lem:statistical-error}
Fix $H\in\HH$, integers $m,N\ge1$, and $0<\delta<1$. Set $\ell=\log(2/\delta)$.
If $N\ge d^2\ell$, then with probability at least $1-\delta$ the statistical error satisfies
\begin{equation}
\op{\hat H-\cM_{d,m}(H)}
\le Cd\sqrt{\frac{\ell}{N\Gamma_{d,m}}},
\label{eq:simple-concentration}
\end{equation}
for a universal constant $C$.
\end{lemma}

To prove Lemma~\ref{lem:nonlinear-bias}, we obtain the mean correction by differentiating the cosine expansion of the Haar-averaged Choi overlap.
An exact second-moment identity gives $H$ as the linear term of the mean correction, and a mixed fourth-moment bound controls the remainder, see details in Appendix~\ref{sec:bias-proof}.
For the statistical error, we compare the empirical correction with a Gaussian matrix of the same covariance and use a Bernstein bound at high confidence, see details in Appendix~\ref{sec:noise-proof}.
The bias and statistical error bounds together determine the depth and number of experiments at each refinement stage.

\begin{theorem}[Nonadaptive sequential upper bound]\label{thm:upper-bound}
For every integer $d\ge2$, $0<\varepsilon\le1$, and $0<\delta<1/2$, 
there is an ancilla-free, nonadaptive algorithm outputting $\hat{U}$ with $\|\cU_U-\cU_{\hat{U}}\|_\diamond\le\varepsilon$ with probability at least
$1-\delta$, using a total of
\begin{equation}
O\!\left(
\min\left\{\frac{d^2}{\varepsilon^2},\frac{d^{5/2}}\varepsilon\right\}
\log\frac2\delta\right)
\label{eq:query-bound}
\end{equation}
queries of the unknown unitary across all experiments in each complete
execution.
\end{theorem}

\begin{proof}[Proof of Theorem~\ref{thm:upper-bound}]
Fix a sufficiently small universal constant $0<r_0<\pi/2$, set $r_j=2^{-j}r_0$ as the target error bound after $j$ refinement steps, and let $J$ be the least nonnegative integer with $r_J\le\varepsilon/2$.
Run the nonadaptive, ancilla-free base tomography of~\cite{haah2023queryoptimal} with accuracy $\dph(U,Z_0)\le2r_0/\pi$ and failure probability $\delta/2$.
By Lemma~\ref{lem:metric-update}, this gives $\dgeo(U,Z_0)\le r_0$ with probability at least $1-\delta/2$.
This initialization costs $O(d^2\log(2/\delta))$ queries, as $r_0$ is a universal constant.
We then consider the costs of the $J$ refinement batches.

\paragraph*{\textbf{Refinement step}.}
Each refinement step requires both the nonlinear bias and the statistical error to be small compared with the current error radius \(r_j\). 
Increasing the query depth reduces the statistical-error bound but enlarges the nonlinear-bias bound. We therefore choose the largest depth on a dyadic grid that keeps the nonlinear bias sufficiently small, and then choose the batch size to control the statistical error.
Fix $0\le j<J$, condition on the initialization records and all batches preceding round $j$, and suppose that $\dgeo(U,Z_j)\le r_j$.
Lemma~\ref{lem:metric-update} gives a fixed $H_j\in\HH$ with $U\doteq e^{\ii H_j}Z_j$, $\pr{H_j}=\dgeo(U,Z_j)\le r_j$, and $\op{H_j}\le2r_j$.
Conditional on these records, the controls in batch $j$ remain independent Haar unitaries, so $W=Z_jV$ is Haar.
For any query depth $m_j\ge1$, Lemma~\ref{lem:nonlinear-bias} gives
\begin{align}
\pr{\cM_{d,m_j}(H_j)-H_j}
\le48\Gamma_{d,m_j}\op{H_j}^2\pr{H_j}
\le192\Gamma_{d,m_j}r_j^3.
\end{align}
To make this bias at most $r_j/4$, we choose $r_0$ small enough that $192r_0^2\le1/4$ and impose $\Gamma_{d,m_j}r_j^2\le r_0^2$.
Since $r_j=2^{-j}r_0$, we choose $m_j$ to be the largest power of two satisfying
\begin{equation}
\Gamma_{d,m_j}\le 4^j.
\label{eq:depth-rule}
\end{equation}
Such a depth exists because $\Gamma_{d,1}=1$ and $\Gamma_{d,m}\ge m$.
This choice gives
\begin{align}
\pr{\cM_{d,m_j}(H_j)-H_j} \leq  192\Gamma_{d,m_j}r_j^3 \le192r_0^2r_j \le\frac{r_j}{4}.
\end{align}
Maximality gives $\Gamma_{d,2m_j}>4^j$, so the doubling bound in Eq.~\eqref{eq:Gamma-bounds} yields
\begin{equation}
4^{j-1}<\Gamma_{d,m_j}\le4^j.
\label{eq:depth-window}
\end{equation}
Since $r_j=2^{-j}r_0$, this is equivalent to $r_0/2<r_j\sqrt{\Gamma_{d,m_j}}\le r_0$.
Thus the chosen depth amplifies the prescribed error radius to within a factor of two of $r_0$.

We next choose the batch size so that the statistical error is also at most $r_j/4$.
Assign batch $j$ failure probability $\delta_j=\delta/2^{J-j+1}$.
For $N_j\ge d^2\log(2/\delta_j)$, Lemma~\ref{lem:statistical-error} gives, with conditional probability at least $1-\delta_j$,
\begin{align}
\op{\hat H_j-\cM_{d,m_j}(H_j)}
&\le Cd\sqrt{\frac{\log(2/\delta_j)}{N_j\Gamma_{d,m_j}}}
\le\frac{2Cr_j}{r_0}\sqrt{\frac{d^2\log(2/\delta_j)}{N_j}}.
\end{align}
The second inequality uses $r_j\sqrt{\Gamma_{d,m_j}}>r_0/2$, which follows from Eq.~\eqref{eq:depth-window}.
Since $r_0$ is fixed, taking $N_j=\lceil C_0 d^2\log(2/\delta_j)\rceil$ with a sufficiently large universal constant $C_0$ makes the statistical error at most $r_j/4$.

\paragraph*{\textbf{Query complexity analysis.}}
We now consider the final query complexity of our algorithm.
For $Z_{j+1}=e^{\ii\hat H_j}Z_j$, Lemma~\ref{lem:metric-update} and the two error bounds give, with conditional probability at least $1-\delta_j$,
\begin{equation}
\dgeo(U,Z_{j+1})
\le\pr{\hat H_j-H_j}
\le\frac{r_j}{4}+\frac{r_j}{4}=r_{j+1}.
\label{eq:local-noise-budget}
\end{equation}
By induction and a union bound over initialization failure and the first failed refinement, all stages succeed with probability at least $1-\delta/2-\sum_{j=0}^{J-1}\delta_j\ge1-\delta$.
On this event, $\hat U=Z_J$ satisfies $\dgeo(U,\hat U)\le r_J\le\varepsilon/2$, so Eq.~\eqref{eq:metric-comparison} bounds the diamond distance by $\varepsilon$.

For $J\ge1$, Eqs.~\eqref{eq:Gamma-bounds} and~\eqref{eq:depth-rule} give $\Gamma_{d,2m_j}\le4^{j+1}$.
Thus $2m_j$ is feasible at the next stage and $m_{j+1}\ge2m_j$ for $j<J-1$.
Combining $\max\{m_j,m_j^2/(d+1)\}\le\Gamma_{d,m_j}$ shown in Lemma~\ref{lem:Gamma-bounds} with $\Gamma_{d,m_j}\le4^j$ gives
\begin{equation}
m_j\le\min\!\left\{4^j,\,2^j\sqrt{d+1}\right\}.
\label{eq:depth-scale}
\end{equation}
By minimality of $J$, $r_{J-1}>\varepsilon/2$, so $2^J=2r_0/r_{J-1}<4r_0/\varepsilon$.
Consequently $m_{J-1}=O(\min\{\varepsilon^{-2},\sqrt d/\varepsilon\})$.
For $t=J-1-j$, we have $m_j\le2^{-t}m_{J-1}$ and $\log(2/\delta_j)=\log(8/\delta)+t\log 2$.
Each experiment in batch $j$ uses $m_j$ queries, so the total query complexity is given by
\begin{align}
\sum_{j=0}^{J-1}N_jm_j
&=O\!\left(d^2m_{J-1}\sum_{t=0}^{J-1}2^{-t}
       [\log(8/\delta)+t\log 2]\right)\\
&=O\!\left(d^2m_{J-1}\log(2/\delta)\right)
=O\!\left(\min\!\left\{\frac{d^2}{\varepsilon^2},\frac{d^{5/2}}{\varepsilon}\right\}\log\frac2\delta\right).
\label{eq:sum-depths}
\end{align}
The second equality uses $\sum_{t=0}^{\infty}2^{-t}=\sum_{t=0}^{\infty}t2^{-t}=2$, and the last substitutes the bound on $m_{J-1}$.
Adding the initialization complexity $O(d^2\log(2/\delta))$, which is absorbed into the displayed bound since $\varepsilon\le1$, proves Eq.~\eqref{eq:query-bound}.
\end{proof}

\section{Lower Bound}
\label{sec:lower-bound}

In this section, we establish the lower bound for nonadaptive unitary tomography.
We prove the lower bound by comparing the information required for unitary tomography with the information obtainable from nonadaptive experiments.
In Appendix~\ref{lb:sec:family-setup}, we construct a family of Gaussian perturbations around a hidden Haar-random unitary and show that successful estimation requires $\Omega(d^2)$ information about the perturbation.
Then, in Appendix~\ref{lb:sec:single-experiment}, we control the sensitivity of an arbitrary coherent query sequence.
Together, these bounds limit the information gained per query even when coherent sequences are arbitrarily long.
Summing over experiments and comparing with the required information yields the query lower bound, as shown in Appendix~\ref{lb:sec:lower-consequence}.

\subsection{The hard family of channels}
\label{lb:sec:family-setup}

We first construct a family to show the hardness of learning an unknown $d$-dimensional unitary channel in diamond distance.
Fix a Hilbert--Schmidt orthonormal basis $\{T_{\ell}\}_{\ell=1}^{d^2-1}$ of $\HH$.
Let $X$ have the standard Gaussian distribution $\mu_{\rm G}$ on $\mathbb R^{d^2-1}$, and let $V\in\U(d)$ be an independent Haar unitary.
For a sample $x\in\mathbb R^{d^2-1}$ drawn from $\mu_{\rm G}$ and $\alpha>0$, define
\begin{equation}
H_x=\frac1{\sqrt d}\sum_{\ell=1}^{d^2-1}x_{\ell}T_{\ell},
\qquad U_{V,x}=Ve^{\ii\alpha H_x},
\qquad \cU_{V,x}(\cdot)=U_{V,x}(\cdot)U_{V,x}^\dagger.
\label{lb:eq:hard-family}
\end{equation}
Here $x_{\ell}$ is the $\ell$-th coordinate of $x$; the coordinates of $X$ describe independent perturbations along the traceless Hamiltonian directions.
The quantum experimental settings are chosen before any measurement and independently of $(X,V)$, with at most $Q$ queries for every choice of settings.
Let $Y$ denote the classical record of the algorithm, including the chosen settings, all measurement outcomes, and any independent randomness used in classical post-processing; let $Y_t$ denote the outcome of experiment $t$.
The center $V$ remains hidden throughout the quantum experiments and is revealed to the decoder only after all final measurements, allowing the decoder to use $(V,Y)$ in classical post-processing.
Before deriving the information bounds, we explain how the hidden center $V$ contributes to the hardness of nonadaptive unitary tomography.

\paragraph*{\textbf{The role of the hidden center.}}
If $V$ were known during the quantum experiment, applying $V^\dagger$ after each query would implement $V^\dagger U_{V,x}=e^{\ii\alpha H_x}$, so $m$ such corrected queries would accumulate the perturbation as $e^{\ii m\alpha H_x}$.
Keeping $V$ hidden during the quantum experiments prevents this direct cancellation of the center.
Revealing $V$ for classical post-processing can only help estimation, so a lower bound with this additional information also applies to the original learning problem.

We next show that successful tomography requires $\Omega(d^2)$ information about the hidden parameter $X$.

\begin{lemma}[Information required for successful tomography]
\label{lb:lem:required-information}
Suppose the algorithm estimates every unitary channel within diamond distance $\varepsilon$ with probability at least $2/3$, including its internal randomness.
For the family in Eq.~\eqref{lb:eq:hard-family} with $\alpha=3\varepsilon/2$, there is a universal constant $c_0>0$ such that, for all sufficiently large $d$ and $0<\varepsilon\le1/4$,
\begin{equation}
\cI(X:Y\mid V)\ge c_0(d^2-1).
\label{lb:eq:required-information}
\end{equation}
\end{lemma}

\begin{proof}[Proof of Lemma~\ref{lb:lem:required-information}]
We first identify a high-probability region $\mathcal E$ that avoids ambiguities from phase periodicity.
For each fixed center and estimate, we show that the successful parameters within $\mathcal E$ have exponentially small Gaussian probability.
Comparing this probability with the required success probability of $2/3$ yields the information lower bound.

\paragraph*{\textbf{A bounded local region.}}
We need a region containing almost all of the Gaussian prior in which closeness of channels with the same center controls parameter distance.
The $2\pi$-periodicity of the evolution phases can make distinct Hamiltonians generate the same unitary; we bound the Hamiltonian norm to exclude this ambiguity.
Let $\mathcal E=\{x:\op{H_x}\le9/4\}$.
Let $g\in\mathbb C^d$ have independent standard complex Gaussian entries, with independent real and imaginary parts of mean zero and variance $1/2$.
To bound the expected largest eigenvalue, we apply the Sudakov--Fernique inequality~\cite[Theorem~2.2.3]{adler2007random} by comparing the increment variances of $u\mapsto u^\dagger H_Xu$ and $u\mapsto2\operatorname{Re}(g^\dagger u)/\sqrt d$.
For unit vectors $u,w$, the orthonormality of $\{T_{\ell}\}$ gives
\begin{align}
\bE\bigl[(u^\dagger H_Xu-w^\dagger H_Xw)^2\bigr]
&=\frac2d\bigl(1-|u^\dagger w|^2\bigr)
\le\frac4d\bigl(1-\operatorname{Re}(u^\dagger w)\bigr)
=\frac4d\,\bE\left[\bigl(\operatorname{Re}(g^\dagger(u-w))\bigr)^2\right].
\end{align}
The Sudakov--Fernique inequality therefore gives
\begin{equation}
\bE\lambda_{\max}(H_X)
\le\frac2{\sqrt d}\bE\norm{g}2\le2.
\end{equation}
Moreover,
\begin{equation}
|\lambda_{\max}(H_x)-\lambda_{\max}(H_{x'})|
\le\op{H_x-H_{x'}}\le\frac{\norm{x-x'}2}{\sqrt d}.
\end{equation}
Since $-H_X$ has the same distribution as $H_X$, Gaussian concentration~\cite[Eq.~(2.8)]{ledoux1996isoperimetry} applied to the largest eigenvalue of each sign, followed by a union bound, gives
\begin{equation}
\Pr\{X\notin\mathcal E\}\le2e^{-d/32}.
\label{lb:eq:gaussian-region}
\end{equation}

\paragraph*{\textbf{The parameter set identified by a successful estimate.}}
For a fixed center $v$ and an arbitrary channel estimate $\hat{\cU}$, the successful parameters within $\mathcal E$ form the set
\begin{align}
\mathcal S=\left\{x\in\mathcal E:
\norm{\cU_{v,x}-\hat{\cU}}{\diamond}\le\varepsilon\right\}.
\end{align}
We write $\mu_{\rm G}(\mathcal S):=\Pr_{X\sim\mu_{\rm G}}\{X\in\mathcal S\}$ for its probability under the original standard Gaussian prior.
We will bound its Gaussian probability by first controlling its diameter.
For $x,x'\in\mathcal S$, the triangle inequality gives
$\norm{\cU_{v,x}-\cU_{v,x'}}{\diamond}\le2\varepsilon$.
Applying these channels to one half of the normalized maximally entangled state yields
\begin{equation}
1-\left|\frac1d\tr[e^{-\ii\alpha H_x}e^{\ii\alpha H_{x'}}]\right|^2\le\varepsilon^2.
\label{lb:eq:phase-distance}
\end{equation}
We now recover the distance between the traceless Hamiltonians from this overlap, which is insensitive to a global phase.
Write $H_x=\sum_i h_i\ketbra{u_i}$ and $H_{x'}=\sum_j h'_j\ketbra{v_j}$.
Let the real random variable $\Delta$ take the eigenphase difference $\alpha(h'_j-h_i)$ with probability $|\braket{u_i}{v_j}|^2/d$.
The spectral decomposition and tracelessness give
\begin{equation}
\bE\Delta=0,\qquad
\bE\Delta^2=\frac{\alpha^2}{d}\fr{H_x-H_{x'}}^2,\qquad
\bE e^{\ii\Delta}=\frac1d\tr[e^{-\ii\alpha H_x}e^{\ii\alpha H_{x'}}].
\label{lb:eq:spectral-overlap}
\end{equation}
For an independent copy $\Delta'$, the local norm bound and $\varepsilon\le1/4$ imply
$|\Delta-\Delta'|/2\le(9/2)\alpha=(27/4)\varepsilon\le27/16<\sqrt3$.
Using $|\sin t|\ge|t|-|t|^3/6\ge|t|/2$ on this interval, we obtain
\begin{align}
1-\left|\frac1d\tr[e^{-\ii\alpha H_x}e^{\ii\alpha H_{x'}}]\right|^2
&=\bE[1-\cos(\Delta-\Delta')]
\ge\frac18\bE(\Delta-\Delta')^2
=\frac{\alpha^2}{4d}\fr{H_x-H_{x'}}^2.
\label{lb:eq:local-overlap-bound}
\end{align}
Together with Eq.~\eqref{lb:eq:phase-distance} and the orthonormality of $\{T_{\ell}\}$, this gives
\begin{equation}
\norm{x-x'}2=\sqrt d\,\fr{H_x-H_{x'}}\le\frac{2d\varepsilon}{\alpha}=\frac{4d}3.
\label{lb:eq:success-diameter}
\end{equation}
Since $\mathcal S$ has diameter at most $4d/3$, independent standard Gaussian vectors $X,X'$ satisfy
\begin{equation}
\mu_{\rm G}(\mathcal S)^2
\le\Pr\left\{\norm{X-X'}2\le \frac{4d}{3}\right\}
=\Pr\left\{\chi_{d^2-1}^2\le \frac{8d^2}{9}\right\},
\label{lb:eq:paired-success}
\end{equation}
where $\chi_{d^2-1}^2$ is a chi-squared random variable with $d^2-1$ degrees of freedom.
For $d\ge9$, the threshold is at most $9(d^2-1)/10$.
Using $\bE e^{-\chi_{d^2-1}^2/18}=(9/10)^{(d^2-1)/2}$, Markov's inequality followed by a square root yields
\begin{equation}
\mu_{\rm G}(\mathcal S)
\le\left[e^{(d^2-1)/20}(9/10)^{(d^2-1)/2}\right]^{1/2}
\le e^{-(d^2-1)/1000}.
\label{lb:eq:small-ball}
\end{equation}

\paragraph*{\textbf{From small success sets to information.}}
The success probability remains at least $2/3$ after conditioning on $X\in\mathcal E$, since the guarantee holds for every channel.
If $X$ and $(V,Y)$ are instead sampled independently from their respective marginals under this conditioning, Eq.~\eqref{lb:eq:small-ball} bounds the success probability by $e^{-(d^2-1)/1000}/\Pr(X\in\mathcal E)$.
Applying the binary relative-entropy bound~\cite{gerchinovitz2020fano} to success and failure under these two distributions gives
\begin{align}
\cI(X:V,Y\mid X\in\mathcal E)
&\ge\frac23\log\!\left[\Pr(X\in\mathcal E)e^{(d^2-1)/1000}\right]-\log2\notag\\
&=\frac{d^2-1}{1500}+\frac23\log\Pr(X\in\mathcal E)-\log2.
\label{lb:eq:conditional-fano}
\end{align}
Since the event $X\in\mathcal E$ depends only on $X$, the chain rule gives
\begin{equation}
\cI(X:V,Y)\ge\Pr(X\in\mathcal E)\,
\cI(X:V,Y\mid X\in\mathcal E).
\end{equation}
By Eq.~\eqref{lb:eq:gaussian-region}, $\Pr(X\in\mathcal E)$ tends to one, so this inequality transfers the conditional $\Omega(d^2)$ information lower bound to the original Gaussian prior.
Finally, $X$ is independent of $V$, so $\cI(X:V,Y)=\cI(X:Y\mid V)$.
This proves Eq.~\eqref{lb:eq:required-information} for a universal $c_0>0$ and all sufficiently large $d$.
\end{proof}

\subsection{How much can we learn from experiments?}
\label{lb:sec:single-experiment}

We next bound how much an experiment's final measurement can reveal about $X$.
Fix an $m$-query experiment, with final state $\rho(U)$ in Eq.~\eqref{lb:eq:block} and POVM $\{M_y\}_y$.
Its outcome probabilities are
\begin{equation}
p_y(x,v)=\tr\!\left[M_y\rho(ve^{\ii\alpha H_x})\right].
\label{lb:eq:likelihood}
\end{equation}
In the following, we try to quantify the difference between the outcome distributions for different $x$, so that we can bound the information about $X$ that the experiment can reveal.
For the Gaussian prior, the logarithmic Sobolev inequality~\cite{bobkov2014bounds} makes this relation quantitative:
\begin{equation}
\operatorname{Ent}_{\mu_{\rm G}}(f):=\bE[f\log f]-\bE[f]\log\bE[f]
\le\frac12\bE\frac{\norm{\nabla f}2^2}{f}.
\label{lb:eq:gaussian-lsi}
\end{equation}
Here $f:\mathbb R^{d^2-1}\to(0,\infty)$ is smooth and integrable with respect to $\mu_{\rm G}$, $\nabla f$ is its gradient with respect to $x$, and all expectations are over $X\sim\mu_{\rm G}$.
Nonnegative functions follow by replacing $f$ with $f+\delta$ and letting $\delta>0$ tend to zero.
For fixed $v$, applying this inequality to $f=p_y(\cdot,v)$ and summing over $y$ gives
\begin{align}
\cI(X:Y_t\mid V=v)
&=\sum_y\operatorname{Ent}_{\mu_{\rm G}}(p_y(\cdot,v))
\le\frac12\bE_X\sum_y\frac{\norm{\nabla_xp_y(X,v)}2^2}{p_y(X,v)}.
\label{lb:eq:information-from-derivatives}
\end{align}
The sum on the right is the trace of the classical Fisher information matrix.
It measures the total sensitivity of the outcome distribution to the unknown Hamiltonian directions.
We therefore seek a bound on this sensitivity in terms of the number of coherent queries $m$.
The result is given in the following lemma.

\begin{lemma}
\label{lb:lem:likelihood-derivatives}
For every $x\in\mathbb R^{d^2-1}$ and every $\alpha>0$,
\begin{equation}
\bE_V\sum_y\frac{\norm{\nabla_xp_y(x,V)}2^2}{p_y(x,V)}
\le4\alpha^2\left(m+\frac{m^2}{d}\right).
\label{lb:eq:likelihood-derivatives}
\end{equation}
\end{lemma}

The term $m$ comes from the $m$ query locations, while $m^2/d$ bounds the contribution from pairs of distinct query locations within a coherent sequence.
For fixed $m$, this part of the bound decreases as the dimension $d$ of the query register grows.
The bound is independent of $k$ because the operator estimate for the query generators holds for every normalized vector, including those entangled with arbitrarily large ancillary systems.
Thus, for this hard family, even a nonadaptive experiment using coherent queries can reveal at most \(O(\alpha^2(m+m^2/d))\) information about \(X\), averaged over the hidden center.

\begin{proof}[Proof of Lemma~\ref{lb:lem:likelihood-derivatives}]
We first bound likelihood derivatives for a general pure-state family, then apply this bound to a purification of the experiment's output.
Let $\ket{\phi_x}$ be a smooth family of normalized pure states and let $\{M_y\}$ be a POVM independent of $x$, with probabilities $p_y(x)=\bra{\phi_x}M_y\ket{\phi_x}$.
Cauchy--Schwarz gives
\begin{align}
|\partial_{x_{\ell}}p_y(x)|^2
&=4\left|\operatorname{Re}\bra{\partial_{x_{\ell}}\phi_x}M_y\ket{\phi_x}\right|^2
\le4p_y(x)\,\bra{\partial_{x_{\ell}}\phi_x}M_y\ket{\partial_{x_{\ell}}\phi_x}.
\end{align}
Dividing by $p_y(x)$, with zero probabilities treated by a limit, and summing over $\ell,y$ using $\sum_yM_y=I$ yields
\begin{equation}
\sum_y\frac{\norm{\nabla_xp_y(x)}2^2}{p_y(x)}
\le4\sum_{\ell}\norm{\partial_{x_{\ell}}\ket{\phi_x}}2^2.
\label{lb:eq:pure-state-derivatives}
\end{equation}
Thus it suffices to control how rapidly the state changes with the unknown parameters.
Then, we consider the general case of a mixed state $\rho(U)$ and a POVM $\{M_y\}$.

\paragraph*{\textbf{Characterization of coherent access.}}
Choose finite Kraus representations of the control operations in
Eq.~\eqref{lb:eq:block}~\cite{watrous2018theory}:
\begin{align}
\cC_j(\cdot)=\sum_{a_j}K_{j,a_j}(\cdot)K_{j,a_j}^\dagger,\qquad
\sum_{a_j}K_{j,a_j}^\dagger K_{j,a_j}=I_{dk}.
\end{align}
Record the history $\bm a=(a_0,\cdots,a_m)$ in an orthonormal
basis of a finite environment $E$, and define
\begin{align}
\ket{\Psi(U)}
=\sum_{\bm a}\Bigl[ K_{m,a_m}(U\otimes I_k)K_{m-1,a_{m-1}}\cdots K_{1,a_1}(U\otimes I_k)K_{0,a_0}\ket\psi \Bigr]\otimes\ket{\bm a}_E.
\label{lb:eq:history-vector}
\end{align}
Tracing out $E$ gives exactly the Kraus expansion of $\rho(U)$,
and trace preservation gives, for every $U\in\U(d)$,
\begin{align}
\rho(U)=\tr_E[\ketbra{\Psi(U)}],\qquad
\norm{\ket{\Psi(U)}}2^2=\tr[\rho(U)]=1.
\label{lb:eq:polynomial-lift}
\end{align}
This purification is polynomial in the entries of $U$ and hence smooth along the parameter family.
For fixed $v$, apply Eq.~\eqref{lb:eq:pure-state-derivatives} to $\ket{\phi_x}=\ket{\Psi(ve^{\ii\alpha H_x})}$ and the POVM $\{M_y\otimes I_E\}$, whose probabilities are $p_y(x,v)$.
Averaging over $V$ gives
\begin{equation}
\bE_V\sum_y\frac{\norm{\nabla_xp_y(x,V)}2^2}{p_y(x,V)}
\le4\bE_V\sum_{\ell}\norm{\partial_{x_{\ell}}\ket{\Psi(Ve^{\ii\alpha H_x})}}2^2.
\label{lb:eq:measurement-to-purification}
\end{equation}
To prove Eq.~\eqref{lb:eq:likelihood-derivatives}, it therefore remains to bound the averaged sum of squared norms of the purification derivatives.
We make the individual query locations explicit to evaluate these derivatives.
Write $\mathcal H=\mathbb C^{dk}\otimes E$ and let $\ket{\Phi_m}=\sum_{\bm i\in[d]^m}\ket{\bm i}\otimes\ket{\bm i}$ be an unnormalized maximally entangled state.
For $\bm i,\bm j\in[d]^m$, replace the $s$-th query of $U$ with the matrix unit $\ket{j_s}\!\bra{i_s}$. 
This defines a fixed vector $\ket{\Psi_I}\in\mathcal H\otimes\mathbb C^{d^m}\otimes\mathbb C^{d^m}$, depending only on the experiment and independent of $U$:
\begin{align}
\ket{\Psi_I}
={}&\sum_{\bm a,\bm i,\bm j}\Bigl[
K_{m,a_m}(\ket{j_m}\bra{i_m}\otimes I_k)K_{m-1,a_{m-1}}\cdots
K_{1,a_1}(\ket{j_1}\bra{i_1}\otimes I_k)K_{0,a_0}\ket\psi
\Bigr] \otimes\ket{\bm a}_E\otimes\ket{\bm i}\otimes\ket{\bm j}.
\label{lb:eq:coherent-coefficients}
\end{align}
Additionally, we have
\begin{align}
\bra{\Phi_m}(U^{\otimes m}\otimes I_{d^m})
(\ket{\bm i}\otimes\ket{\bm j})
=\prod_{s=1}^m U_{j_si_s}.
\label{lb:eq:coherent-insertion}
\end{align}
Applying this identity to Eq.~\eqref{lb:eq:coherent-coefficients}
replaces each matrix unit with
$\sum_{i_s,j_s}U_{j_si_s}\ket{j_s}\bra{i_s}=U$.
Comparing with Eq.~\eqref{lb:eq:history-vector} therefore gives
\begin{align}
\ket{\Psi(U)}
=(I_{\mathcal H}\otimes\bra{\Phi_m})
(I_{\mathcal H}\otimes U^{\otimes m}\otimes I_{d^m})\ket{\Psi_I}.
\label{lb:eq:coherent-contraction}
\end{align}
Only $\ket{\Psi(U)}$ is required to be normalized;
$\ket{\Psi_I}$ denotes the fixed coefficient vector.
The environment $E$ and the query-index registers are used only in the analysis; the final measurement acts on the original $dk$-dimensional output.

\paragraph*{\textbf{Averaging the squared purification derivatives.}}
The contraction in Eq.~\eqref{lb:eq:coherent-contraction} separates the fixed experiment from the unknown $U^{\otimes m}$.
To average over the hidden center, define the positive operator
\begin{equation}
\mathsf T_m^{\mathrm{Haar}}
=\bE_V(V^{\otimes m}\otimes I_{d^m})^\dagger
\ketbra{\Phi_m}(V^{\otimes m}\otimes I_{d^m}).
\label{lb:eq:twirl}
\end{equation}
Haar right invariance implies that $\mathsf T_m^{\mathrm{Haar}}$ and its positive square root commute with $W^{\otimes m}\otimes I_{d^m}$ for every $W\in\U(d)$.
They consequently commute with $K_m(T)\otimes I_{d^m}$, where $K_m(T)$ sums the generators at the query locations:
\begin{equation}
K_m(T)=\sum_{s=1}^m T^{(s)},\qquad
T^{(s)}=I_d^{\otimes(s-1)}\otimes T\otimes I_d^{\otimes(m-s)}.
\label{lb:eq:generator}
\end{equation}
Normalization of the actual purification gives
\begin{equation}
\bra{\Psi_I}(I_{\mathcal H}\otimes\mathsf T_m^{\mathrm{Haar}})\ket{\Psi_I}
=\bE_V\norm{\ket{\Psi(V)}}2^2=1.
\label{lb:eq:twirl-normalization}
\end{equation}

Then, to compute the purification derivatives in Eq.~\eqref{lb:eq:measurement-to-purification}, the product rule gives
\begin{align}
\partial_{x_{\ell}}(Ve^{\ii\alpha H_x})^{\otimes m}
=(Ve^{\ii\alpha H_x})^{\otimes m}
K_m\!\left(e^{-\ii\alpha H_x}\partial_{x_{\ell}}e^{\ii\alpha H_x}\right).
\end{align}
Each term in $K_m$ differentiates one query while leaving the other queries unchanged.
For fixed $x$, its argument is independent of $V$, while $Ve^{\ii\alpha H_x}$ is Haar distributed.
Substituting this identity into Eq.~\eqref{lb:eq:coherent-contraction} and averaging the squared norm over $V$ yields
\begin{align}
\bE_V\norm{\partial_{x_{\ell}}\ket{\Psi(Ve^{\ii\alpha H_x})}}2^2
&=\bra{\Psi_I}
\bigl(I_{\mathcal H}\otimes K_m(e^{-\ii\alpha H_x}\partial_{x_{\ell}}e^{\ii\alpha H_x})^\dagger\otimes I_{d^m}\bigr)
\bigl(I_{\mathcal H}\otimes\mathsf T_m^{\mathrm{Haar}}\bigr) \bigl(I_{\mathcal H}\otimes K_m(e^{-\ii\alpha H_x}\partial_{x_{\ell}}e^{\ii\alpha H_x})\otimes I_{d^m}\bigr)\ket{\Psi_I} \\
&= \norm{\bigl(I_{\mathcal H}\otimes (\mathsf T_m^{\mathrm{Haar}})^{1/2} \bigr) \bigl(I_{\mathcal H}\otimes K_m(e^{-\ii\alpha H_x}\partial_{x_{\ell}}e^{\ii\alpha H_x})\otimes I_{d^m}\bigr)\ket{\Psi_I}}{2}^2.
\label{lb:eq:derivative-twirl}
\end{align}
It remains to evaluate the single-query factor $e^{-\ii\alpha H_x}\partial_{x_{\ell}}e^{\ii\alpha H_x}$.
Since $H_x$ and $T_{\ell}$ need not commute, differentiating the exponential averages the perturbation over its positions within the local evolution.
We therefore define
\begin{align}
\partial_{x_{\ell}}e^{\ii\alpha H_x}
=\frac{\ii\alpha}{\sqrt d}e^{\ii\alpha H_x}\mathcal L_x(T_{\ell}), \qquad 
\mathcal L_x(T) 
= \int_0^1 e^{-\ii\alpha tH_x}Te^{\ii\alpha tH_x}\dd t.
\label{lb:eq:exponential-derivative}
\end{align}
The integral identity follows by differentiating the exponential power series and integrating each possible insertion of $T_{\ell}$.
The map $\mathcal L_x$ preserves traceless Hermitian matrices and is a contraction in Hilbert--Schmidt norm, since each conjugation preserves that norm.
Substituting Eq.~\eqref{lb:eq:exponential-derivative} into Eq.~\eqref{lb:eq:derivative-twirl}, commuting the positive square root of $\mathsf T_m^{\mathrm{Haar}}$ through the resulting Hermitian generators, and summing over $\ell$ gives
\begin{align}
&\bE_V\sum_{\ell}\norm{\partial_{x_{\ell}}\ket{\Psi(Ve^{\ii\alpha H_x})}}2^2
=\frac{\alpha^2}{d}\sum_{\ell}\Bigl\|
\bigl(I_{\mathcal H}\otimes K_m(\mathcal L_x(T_{\ell}))\otimes I_{d^m}\bigr)
\bigl(I_{\mathcal H}\otimes(\mathsf T_m^{\mathrm{Haar}})^{1/2}\bigr)\ket{\Psi_I}\Bigr\|_2^2.
\label{lb:eq:main-quadratic-reduction}
\end{align}
We first bound the sum of squared generators on the query-index register, then extend this bound to the full space in Eq.~\eqref{lb:eq:main-quadratic-reduction}.
For every vector $\ket\varphi\in(\mathbb C^d)^{\otimes m}$, Jensen's inequality~\cite{boyd2004convex} gives
\begin{align}
\sum_{\ell}\norm{K_m(\mathcal L_x(T_{\ell}))\ket\varphi}2^2
&\le \int_0^1\sum_{\ell}\norm{K_m(e^{-\ii\alpha tH_x}T_{\ell}e^{\ii\alpha tH_x})\ket\varphi}2^2\dd t
= \sum_{\ell}\norm{K_m(T_{\ell})\ket\varphi}2^2.
\end{align}
For each $t$, the conjugated matrices form another Hilbert--Schmidt orthonormal basis of $\HH$, and the summed squared norm is unchanged by a real orthogonal change of basis.
Since $K_m(\mathcal L_x(T_{\ell}))$ is Hermitian,
\begin{align}
\sum_{\ell}\norm{K_m(\mathcal L_x(T_{\ell}))\ket\varphi}2^2
=\bra\varphi\left[\sum_{\ell}K_m(\mathcal L_x(T_{\ell}))^2\right]\ket\varphi,
\end{align}
and the same identity holds with $T_{\ell}$ in place of $\mathcal L_x(T_{\ell})$.
Thus the comparison for every $\ket\varphi$ is equivalent to the operator inequality
\begin{align}
\sum_{\ell} K_m(\mathcal L_x(T_{\ell}))^2\preceq\sum_{\ell} K_m(T_{\ell})^2
=m\left(d-\frac1d\right)I
+\sum_{s\ne t}\left(\bF_{st}-\frac1dI\right)
\preceq(md+m^2)I.
\label{lb:eq:tensor-moment}
\end{align}
Here $\bF_{st}$ swaps the $s$-th and $t$-th query-index registers.
The equality follows by expanding $K_m(T_{\ell})^2$ and using Eq.~\eqref{eq:basis-indentities}.
The final inequality uses $\bF_{st}\preceq I$ and the $m(m-1)$ ordered pairs with $s\ne t$.
Tensoring Eq.~\eqref{lb:eq:tensor-moment} with the identity operators on the remaining registers preserves the positive semidefinite order, so
\begin{align}
I_{\mathcal H}\otimes
\left[\sum_{\ell}K_m(\mathcal L_x(T_{\ell}))^2\right]\otimes I_{d^m}
\preceq(md+m^2)I.
\end{align}
This is an operator inequality on the full space $\mathcal H\otimes\mathbb C^{d^m}\otimes\mathbb C^{d^m}$.
Applying it to the vector appearing in Eq.~\eqref{lb:eq:main-quadratic-reduction} gives
\begin{align}
\sum_{\ell}\Bigl\|
\bigl(I_{\mathcal H}\otimes K_m(\mathcal L_x(T_{\ell}))\otimes I_{d^m}\bigr)
\bigl(I_{\mathcal H}\otimes(\mathsf T_m^{\mathrm{Haar}})^{1/2}\bigr)\ket{\Psi_I}\Bigr\|_2^2 
\le(md+m^2)\Bigl\|
\bigl(I_{\mathcal H}\otimes(\mathsf T_m^{\mathrm{Haar}})^{1/2}\bigr)\ket{\Psi_I}\Bigr\|_2^2 = md+m^2.
\end{align}
Substituting this bound into Eq.~\eqref{lb:eq:main-quadratic-reduction} yields
\begin{equation}
\bE_V\sum_{\ell}\norm{\partial_{x_{\ell}}\ket{\Psi(Ve^{\ii\alpha H_x})}}2^2
\le\alpha^2\left(m+\frac{m^2}{d}\right).
\label{lb:eq:purification-derivatives}
\end{equation}
Combining Eq.~\eqref{lb:eq:purification-derivatives} with Eq.~\eqref{lb:eq:measurement-to-purification} proves the lemma.
\end{proof}

We next combine the derivative estimate with the output dimension bound to control the information obtained under the total query budget.
\begin{lemma}[Information from experiments]
\label{lb:lem:information-upper}
For any nonadaptive algorithm in Definition~\ref{lb:def:protocol} using at most $Q$ queries,
\begin{equation}
\cI(X:Y\mid V)
\le Q\left(2\alpha^2+\sqrt2\,\alpha\sqrt{\frac{\log(dk)}d}\right).
\label{lb:eq:total-generic}
\end{equation}
\end{lemma}
\begin{proof}
We first bound the information from a fixed $m$-query experiment.
Averaging Eq.~\eqref{lb:eq:information-from-derivatives} over $V$ and applying Lemma~\ref{lb:lem:likelihood-derivatives} bounds $\cI(X:Y_t\mid V)$ by $2\alpha^2(m+m^2/d)$.
Holevo's bound~\cite[Corollary~5.50]{watrous2018theory}
limits the classical information obtainable from the $dk$-dimensional
measured output to $\log(dk)$, for each fixed $v$.
For the continuous prior, each finite partition of $X$ induces an ensemble of conditional average states; taking the supremum over partitions gives the same bound.
The analysis environment used to purify the experiment is not part of this measured output.
Combining these two bounds gives
\begin{equation}
\cI(X:Y_t\mid V)
\le\min\left\{\log(dk),\,2\alpha^2\left(m+\frac{m^2}{d}\right)\right\}.
\label{lb:eq:single-information}
\end{equation}

We now combine the experiments under the total query budget.
The two bounds in Eq.~\eqref{lb:eq:single-information} describe complementary restrictions. A short sequence has limited sensitivity, while an arbitrarily long sequence still ends in a $dk$-dimensional state.
Once the sensitivity bound reaches the information capacity of that state, additional coherent queries cannot increase the information beyond $\log(dk)$.
Combining this per-experiment information cap with the sensitivity bound gives a uniform upper bound on the average information gained per query.
Let $N$ be the number of experiments and $m_t$ the number of queries in experiment $t$.
Fix the experimental settings and any independent randomness used in classical post-processing; until the final averaging step, all information quantities refer to these fixed choices and $Y=(Y_1,\ldots,Y_N)$ consists of the measurement outcomes.
The experiments are independent given $(X,V)$, so conditional independence and the chain rule give
\begin{equation}
\cI(X:Y\mid V)
\le\sum_{t=1}^{N}\cI(X:Y_t\mid V).
\label{lb:eq:main-subadditivity}
\end{equation}
Each term on the right uses the original Gaussian prior, because no earlier outcomes are conditioned on.
The nonadaptive choice of experiments therefore allows the same single-experiment bound to be used throughout the algorithm.
For every $m\ge1$,
\begin{align}
\min\left\{\log(dk),2\alpha^2\left(m+\frac{m^2}{d}\right)\right\}
&\le2\alpha^2m+\min\left\{\log(dk),\frac{2\alpha^2m^2}{d}\right\}\notag\\
&\le m\left(2\alpha^2+\sqrt2\,\alpha\sqrt{\frac{\log(dk)}d}\right),
\label{lb:eq:saturation}
\end{align}
where the last step bounds the minimum by the geometric mean.
Apply Eq.~\eqref{lb:eq:single-information} to each experiment and sum using $\sum_tm_t\le Q$.
Zero-query experiments carry no information.
Finally average over the experimental settings and any independent randomness used in classical post-processing.
They are independent of $(X,V)$ and included in $Y$, so the chain rule identifies this average with $\cI(X:Y\mid V)$ for the complete classical record.
\end{proof}

\subsection{Completing the query and memory lower bounds}
\label{lb:sec:lower-consequence}

We now combine the information required for tomography with the information available under the query budget, shown in the following theorem.

\begin{theorem}[Lower bound]
\label{lb:thm:lower-bound}
For all sufficiently large $d$, all $k\ge1$, and all $0<\varepsilon\le1/4$, every nonadaptive algorithm in Definition~\ref{lb:def:protocol} satisfying
\begin{equation}
\Pr\!\left\{\norm{\hat{\cU}-\cU}{\diamond}\le\varepsilon\right\}
\ge\frac23\qquad\text{for every unitary channel }\cU
\end{equation}
must use
\begin{equation}
Q=\Omega\!\left(\frac{d^2}
{\varepsilon^2+\varepsilon\sqrt{\log(dk)/d}}\right).
\label{lb:eq:lower-bound}
\end{equation}
\end{theorem}

\begin{proof}
Choose the Gaussian family with $\alpha=3\varepsilon/2$.
Lemmas~\ref{lb:lem:required-information} and \ref{lb:lem:information-upper} give
\begin{equation}
c_0(d^2-1)
\le Q\left(\frac92\varepsilon^2+\frac3{\sqrt2}\,\varepsilon\sqrt{\frac{\log(dk)}d}\right).
\end{equation}
Since $d^2-1\ge3d^2/4$ for $d\ge2$, this proves Eq.~\eqref{lb:eq:lower-bound} after adjusting a universal constant.
\end{proof}

Theorem~\ref{lb:thm:lower-bound} makes the dependence on quantum memory explicit through $\sqrt{\log(dk)/d}$.
We then have the following corollary, which shows how the query lower bound depends on the memory dimension $k$.

\begin{corollary}[Query lower bounds with limited memory]
\label{lb:cor:query-regimes}
For all sufficiently large $d$, all $k\ge1$, and all $0<\varepsilon\le1/4$, the following query lower bounds hold.
\begin{itemize}
\item \textbf{Incoherent algorithms.}
If each experiment uses one query, then, for every $k\ge1$,
\begin{equation}
Q=\Omega\!\left(\frac{d^2}{\varepsilon^2}\right).
\label{lb:eq:incoherent-lower-bound}
\end{equation}
\item \textbf{Ancilla-free algorithms.}
If $k=1$, then
\begin{equation}
Q=\Omega\!\left(\min\left\{\frac{d^2}{\varepsilon^2},\frac{d^{5/2}}{\varepsilon\sqrt{\log d}}\right\}\right).
\label{lb:eq:ancilla-free-lower-bound}
\end{equation}
\item \textbf{Polynomial memory dimension.}
If $k$ is bounded by a fixed polynomial in $d$ and $1/\varepsilon$, then
\begin{equation}
Q=\Omega\!\left(\min\left\{\frac{d^2}{\varepsilon^2},\frac{d^{5/2}}{\varepsilon\sqrt{\log(d/\varepsilon)}}\right\}\right).
\end{equation}
\end{itemize}
\end{corollary}

\begin{proof}
For incoherent algorithms, Eq.~\eqref{lb:eq:single-information} with $m=1$ and Eq.~\eqref{lb:eq:main-subadditivity} give
\begin{equation}
\cI(X:Y\mid V)\le2Q\alpha^2(1+1/d).
\label{lb:eq:incoherent-information}
\end{equation}
Combining this with Eq.~\eqref{lb:eq:required-information} at $\alpha=3\varepsilon/2$ proves the first claim.
For the remaining claims, substitute $k=1$ or $\log(dk)=O(\log(d/\varepsilon))$ into Eq.~\eqref{lb:eq:lower-bound}, respectively.
\end{proof}

For incoherent algorithms, restricting each experiment to a single query enforces an $\varepsilon^{-2}$ dependence on precision, regardless of the ancillary memory dimension.
By retaining coherence across multiple queries, our ancilla-free algorithm in Appendix~\ref{app:learning-algorithm} achieves $O(d^{5/2}/\varepsilon)$ queries in the high-precision regime $\varepsilon=O(d^{-1/2})$, exhibiting Heisenberg scaling in precision.
The lower bound for polynomial memory shows that increasing the ancillary dimension to a fixed polynomial in $d$ and $1/\varepsilon$ cannot improve this complexity beyond logarithmic factors.
How much quantum memory is then needed to attain the optimal $O(d^2/\varepsilon)$ query complexity nonadaptively?

Haah \emph{et al.}~\cite{haah2023queryoptimal} established the optimal query complexity $\Theta(d^2/\varepsilon)$ for unitary tomography in diamond distance, with a lower bound that remains valid when adaptive protocols are allowed.
This optimal scaling can also be attained nonadaptively using parallel queries~\cite{he2026queryoptimal}.
These query-complexity results leave open how much quantum memory is necessary to attain the optimal scaling nonadaptively.
The following corollary establishes a lower bound on this memory requirement, even when arbitrarily long coherent query sequences are allowed.

\begin{corollary}[Memory lower bound at optimal query complexity]
\label{lb:cor:memory}
Under the assumptions of Theorem~\ref{lb:thm:lower-bound}, attaining $O(d^2/\varepsilon)$ query complexity requires
\begin{equation}
\log_2 k=\Omega(d),\qquad k=\exp[\Omega(d)],
\label{lb:eq:memory-lower-bound}
\end{equation}
for sufficiently small $\varepsilon>0$ and sufficiently large $d$.
\end{corollary}

\begin{proof}
Combining the complexity bound $O(d^2/\varepsilon)$ with Theorem~\ref{lb:thm:lower-bound} gives
\begin{equation}
\varepsilon+\sqrt{\log(dk)/d}=\Omega(1).
\end{equation}
For sufficiently small $\varepsilon$, this implies $\log(dk)=\Omega(d)$.
Since $\log d=o(d)$, we obtain $\log k=\Omega(d)$ for sufficiently large $d$, proving Corollary~\ref{lb:cor:memory}.
\end{proof}

In particular, at $\varepsilon=d^{-a}$ for any fixed $a>0$, attaining the optimal query scaling with a fixed prefactor requires $k\ge\exp[\Omega(d)]$ for all sufficiently large $d$.
Coherent query sequences therefore preserve the need for a large ancillary memory when the algorithm must attain the optimal $O(d^2/\varepsilon)$ query complexity without adaptive feedback.

\section{Memory Upper Bound at Optimal Query Complexity}
\label{sec:memory-upper-bound}

He, Li, and Yang~\cite{he2026queryoptimal} gave a parallel protocol for unitary tomography using $O(d^2/\varepsilon)$ queries, matching the lower bound of Haah \emph{et al.}~\cite{haah2023queryoptimal}.
A direct sequential implementation of a $Q$-query parallel protocol stores the other $Q-1$ query registers in memory. These registers alone require ancillary dimension $d^{Q-1}$.
Bisio \emph{et al.}~\cite{bisio2012memory} studied the quantum memory needed to realize general quantum strategies.
Their framework allows classical storage alongside the quantum memory retained between steps.
Sedl\'ak, Bisio, and Ziman~\cite{sedlak2019optimal} considered the related task of storing an unknown unitary for later use. 
After $Q$ queries, their algorithm retains a program register of dimension $\binom{Q+d^2-1}{Q}$. 
Given a new input state $\rho$, it returns $U\rho U^\dagger$ when retrieval succeeds.
Their memory bound concerns the program register retained after storage.
Here we consider the exact sequential implementation of a $Q$-query parallel tomography algorithm. 
We preserve its outcome distribution for every $U$ and control the peak ancillary memory throughout the query sequence.
Lemma~\ref{ub:lem:compression} shows that $Q$ sequential queries suffice with peak ancillary dimension polynomial in $Q$ for fixed $d$.

\begin{lemma}
\label{ub:lem:compression}
Any algorithm using $Q$ parallel queries to an unknown $U\in\U(d)$ admits a sequential implementation that uses $Q$ queries and preserves the measurement outcome distribution for every $U$.
Its peak ancillary dimension satisfies
\begin{equation}
k\le d\binom{Q+d^2-1}{d^2-1}.
\label{ub:eq:dimension}
\end{equation}
\end{lemma}

\begin{proof}[Proof of Lemma~\ref{ub:lem:compression}]
Let $\ket{\psi_0}$ be a purification of the parallel algorithm's joint input.
At the end of the algorithm, discard the purifying register and apply the original POVM to the remaining registers.
Since the queries act only on the original registers, tracing out the purifying register recovers the original premeasurement state for every $U$ and hence the same outcome probabilities.
To apply the $Q$ queries sequentially, use fixed swaps to move the contents of the parallel input registers, in order, into the same $d$-dimensional query register, keeping the remaining registers in memory.
The final swaps restore the original register order before measurement.
Write $\ket{\psi_j(U)}$ for the joint state of the query register and all ancillary registers after the $j$-th query and its prescribed swaps, with $\ket{\psi_0(U)}=\ket{\psi_0}$.
In the following, we first represent $\ket{\psi_j(U)}$ as a polynomial in the entries of $U$.
Then, we compress the required ancillary memory by embedding the span of the ancillary coefficient vectors into a fixed ancillary register of dimension polynomial in $Q$ for fixed $d$.

In one query, $U_{rs}=\bra r U\ket s$ is the amplitude for the transition from $\ket s$ to $\ket r$.
For the first $j$ input registers, the corresponding matrix element is
\begin{align}
\bra{r_1,\ldots,r_j}U^{\otimes j}\ket{s_1,\ldots,s_j}
=\prod_{t=1}^j U_{r_t s_t}.
\end{align}
Write $\bm s=(s_1,\ldots,s_j)$ and $\bm r=(r_1,\ldots,r_j)$.
After the first $j$ queries, the joint state in the original order of the $Q$ input registers is
\begin{align}
(U^{\otimes j}\otimes I)\ket{\psi_0}
=\sum_{\bm r,\bm s\in[d]^j}
\left(\prod_{t=1}^j U_{r_t s_t}\right)
\bigl(\ket{\bm r}\!\bra{\bm s}\otimes I\bigr)\ket{\psi_0},
\end{align}
where $I$ acts on the unqueried systems and the ancillary registers of the purified input.
For fixed $\bm r$ and $\bm s$, expand the joint vector $(\ket{\bm r}\!\bra{\bm s}\otimes I)\ket{\psi_0}$ in the computational basis of the input register currently at the query port.
The coefficient of $\ket a$ in this expansion is a vector on the remaining registers.
Express the resulting ancillary component in the register order set by the prescribed swaps.
Let $\alpha_{rs}$ count the positions $t$ for which $(r_t,s_t)=(r,s)$, and write $\bm{\alpha}=(\alpha_{rs})_{r,s=1}^d$.
For example, $U_{11}U_{22}$ and $U_{22}U_{11}$ both have $\alpha_{11}=\alpha_{22}=1$ and all other counts zero.
All pairs $(\bm r,\bm s)$ with the same counts have the same scalar factor $\prod_{r,s}U_{rs}^{\,\alpha_{rs}}$.
Denote the sum of their ancillary components by $\ket{v_{j,a,\bm{\alpha}}}$. Collecting these terms for each query basis state gives
\begin{equation}
\ket{\psi_j(U)}
=\sum_{a=1}^d\sum_{\bm{\alpha}:\,\sum_{r,s}\alpha_{rs}=j}
\left(\prod_{r,s=1}^d U_{rs}^{\,\alpha_{rs}}\right)
\ket a\otimes\ket{v_{j,a,\bm{\alpha}}}.
\label{ub:eq:prefix-polynomial}
\end{equation}
The vectors $\ket{v_{j,a,\bm{\alpha}}}$ depend only on the input $\ket{\psi_0}$ and the fixed swaps.
Let $\mathcal A_j$ be the span of the ancillary vectors $\ket{v_{j,a,\bm{\alpha}}}$ over $a\in[d]$ and $\bm{\alpha}\in\mathbb Z_{\ge0}^{d\times d}$ with $\sum_{r,s}\alpha_{rs}=j$.
Then $\ket{\psi_j(U)}\in\mathbb C^d\otimes\mathcal A_j$ for every $U$.
There are $\binom{j+d^2-1}{d^2-1}$ ways to distribute $j$ occurrences among the $d^2$ matrix entries and $d$ choices of $a$, so for $0\le j\le Q$,
\begin{equation}
\dim\mathcal A_j\le d\binom{j+d^2-1}{d^2-1}
\le d\binom{Q+d^2-1}{d^2-1}.
\label{ub:eq:ancillary-support}
\end{equation}

Let $k = d\binom{Q+d^2-1}{d^2-1}$ and fix an isometric embedding of each $\mathcal A_j$ into the same ancillary register $\mathbb C^k$.
The resulting encoded state $\ket{\widetilde\psi_j(U)}$ is the joint state of the query register and the compressed ancillary register. We call it the compressed state.
The ancillary isometry, tensored with the identity on the query register, maps $\ket{\psi_j(U)}$ to a unit vector, so the compressed joint state is pure.
We now show how to obtain each compressed state from the preceding one using a single query and a $U$-independent control.
At step $j$, the desired control operation acts on the post-query states by
\begin{equation}
(U\otimes I_k)\ket{\widetilde\psi_{j-1}(U)}
\longmapsto \ket{\widetilde\psi_j(U)},\qquad U\in\U(d).
\label{ub:eq:compressed-control}
\end{equation}
The embeddings act only on the ancilla, so they commute with the query.
In the original circuit the same swaps take each post-query state to $\ket{\psi_j(U)}$.
Since the swaps and embeddings preserve inner products, the correspondence in Eq.~\eqref{ub:eq:compressed-control} preserves all pairwise inner products and defines an isometry on the span of the states on the left.
Completing orthonormal bases extends it to a single unitary on $\mathbb C^d\otimes\mathbb C^k$ that works for every $U$.

Starting from the compressed input state, these fixed control operations produce the final compressed state $\ket{\widetilde\psi_Q(U)}$ after $Q$ queries.
On the purified input space, each effect $M$ of the original POVM acts as $M\otimes I_{\mathrm{pur}}$, where $I_{\mathrm{pur}}$ is the identity on the purifying register. Compress these effects to $\mathbb C^d\otimes\mathcal A_Q$ and transport them to the encoded subspace, assigning a fixed outcome on its orthogonal complement.
This measurement reproduces the original outcome distribution for every $U$.
\end{proof}

We now apply Lemma~\ref{ub:lem:compression} to the parallel tomography protocol of He, Li, and Yang~\cite{he2026queryoptimal}.

\begin{theorem}[Memory upper bound at optimal query complexity]
\label{ub:thm:memory-upper}
For $d\ge2$ and $0<\varepsilon\le1$, there exists a nonadaptive algorithm that learns any $d$-dimensional unitary channel within diamond distance $\varepsilon$ with probability at least $2/3$.
It uses $O(d^2/\varepsilon)$ sequential queries with peak ancillary dimension $k$ satisfying
\begin{equation}
\log k=O\!\left(d^2\log(2+1/\varepsilon)\right).
\label{ub:eq:memory-upper}
\end{equation}
\end{theorem}

\begin{proof}[Proof of Theorem~\ref{ub:thm:memory-upper}]
Theorem~1.1 of Ref.~\cite{he2026queryoptimal} guarantees the stated accuracy and success probability with a query budget $Q\le 8\pi d^2/\varepsilon$. 
Applying the inequality
\begin{align}
\binom{Q+s}{s}\le[e(1+Q/s)]^s
\end{align}
with $s=d^2-1$ gives
\begin{equation}
\log k\le\log d+(d^2-1)\log\!\left[e\left(1+\frac{Q}{d^2-1}\right)\right].
\end{equation}
Since $d\ge2$ and $Q=O(d^2/\varepsilon)$, we have $Q/(d^2-1)=O(1/\varepsilon)$, which gives Theorem~\ref{ub:thm:memory-upper}.
\end{proof}

\section{Technical Lemmas for the Ancilla-Free Algorithm}
\label{sec:proof-of-query-complexity}

We first prove the explicit update formula and normalization identity, then establish the nonlinear-bias and statistical-error bounds used in Appendix~\ref{app:learning-algorithm}.
The auxiliary results for the bias and statistical analyses are then proved in separate subsections.

\subsection{Explicit update and normalization}
\label{app:proof-normalization}

We first derive the explicit update formula, then establish the normalization identity.

\begin{proof}[Proof of Lemma~\ref{lem:normalization}]
For use throughout the proofs, define the auxiliary linear map
\begin{align}
\cL_{W,m}(T):=\sum_{r=0}^{m-1}W^rTW^{-r}.
\end{align}
For every Hermitian $T$, the product rule gives
\begin{equation}
\left.\frac{\dd}{\dd t}(e^{\ii tT}W)^m\right|_{t=0}
=\ii\sum_{r=0}^{m-1}W^rTW^{m-r}
=\ii\cL_{W,m}(T)W^m.
\label{eq:sequential-product-rule}
\end{equation}
For $T\in\HH$, the linear map $\cD_{W, m}$ defined in Eq.~\eqref{eq:derivative} can be expressed as
\begin{equation}
\cD_{W,m}(T)=\ii\kk{\cL_{W,m}(T)W^m}\bb{W^m}
-\ii\kk{W^m}\bb{\cL_{W,m}(T)W^m}.
\label{eq:adjoint-derivative}
\end{equation}
Differentiating $\tr[\Upsilon_{(e^{\ii tT}W)^m}]=d$ and $\fr{\Upsilon_{(e^{\ii tT}W)^m}}^2=d^2$ gives $\cD_{W,m}^*(I)=\cD_{W,m}^*(\Upsilon_{W^m})=0$.
Thus, Eqs.~\eqref{eq:snapshot} and~\eqref{eq:update-matrix-definition} give
\begin{align}
\Delta=\frac{(d+1)^2}{2}\cD_{W,m}^*(\ketbra{\phi}\otimes(\ketbra{\psi})^{\mathsf T}).
\end{align}
For a fixed direction $T\in\HH$, the definition of $\cD_{W,m}^*$ and Eq.~\eqref{eq:sequential-product-rule} give
\begin{align}
\ip{T}{\Delta}
&=\frac{(d+1)^2}{2}\left.\frac{\dd}{\dd t}
\left|\langle\phi|(e^{\ii tT}W)^m|\psi\rangle\right|^2\right|_{t=0}
=\frac{\ii(d+1)^2}{2}\bra{\phi}
\bigl[\cL_{W,m}(T),W^m\ketbra{\psi}W^{-m}\bigr]\ket{\phi}.
\label{eq:explicit-adjoint}
\end{align}
The definition of $\cL_{W,m}(T)$ gives
\begin{align}
\ip{T}{\Delta}
&=\frac{\ii(d+1)^2}{2}\tr\!\left[
\cL_{W,m}(T)\bigl[W^m\ketbra{\psi}W^{-m},\ketbra{\phi}\bigr]\right]\nonumber\\
&=\tr\!\left[T\,\frac{\ii(d+1)^2}{2}\sum_{r=0}^{m-1}W^{-r}
\bigl[W^m\ketbra{\psi}W^{-m},\ketbra{\phi}\bigr]W^r\right].
\end{align}
The commutator is anti-Hermitian and traceless, so multiplying by $\ii$ and summing its unitary conjugates gives a matrix in $\HH$.
Since the above equation holds for every $T\in\HH$, the explicit formula in Eq.~\eqref{eq:explicit-and-frame} follows.

To establish the normalization identity, we compute the Haar average of $\fr{\cD_{W,m}(T)}^2$ for each traceless Hermitian $T$.
Since $\vip{W^m}{\cL_{W,m}(T)W^m}=\tr[\cL_{W,m}(T)]=0$ and $\fr{W^m}^2=d$, Eq.~\eqref{eq:adjoint-derivative} yields
\begin{equation}
\fr{\cD_{W,m}(T)}^2=2d\fr{\cL_{W,m}(T)}^2.
\label{eq:Jacobian-energy}
\end{equation}
Haar invariance makes $\bE_W\fr{\cL_{W,m}(T)}^2$ a conjugation-invariant quadratic form in $T$.
On diagonal matrices it is a symmetric quadratic form in the eigenvalues, so on the traceless subspace it is proportional to $\fr T^2$.
To determine the coefficient, sum over a Hilbert--Schmidt orthonormal basis $\{T_a\}_{a=1}^{d^2-1}$ of $\HH$:
\begin{align}
\sum_a\bE_W\fr{\cL_{W,m}(T_a)}^2
&=\sum_{r,s=0}^{m-1}\left(\bE_W|\tr[W^{r-s}]|^2-1\right)
=m(d^2-1)+2\sum_{s=1}^{m-1}(m-s)(\min\{s,d\}-1) 
=(d^2-1)\Gamma_{d,m}. 
\end{align}
The first equality uses Eq.~\eqref{eq:basis-indentities}; the second separates $r=s$ and applies Eq.~\eqref{eq:trace-power} to $|r-s|\ge1$.
In particular, the completeness relations give $\sum_a\tr[T_aW^sT_aW^{-s}]=|\tr[W^s]|^2-1$, reducing the normalization to a trace-power moment. 
Since $\sum_a\fr{T_a}^2=d^2-1$, we obtain $\bE_W\fr{\cL_{W,m}(T)}^2=\Gamma_{d,m}\fr T^2$.
Combining this with Eq.~\eqref{eq:Jacobian-energy} and polarizing proves
\begin{equation}
\bE_W[\cD_{W,m}^*\cD_{W,m}]=2d\Gamma_{d,m}\Pi_0.
\label{eq:normalization-identity}
\end{equation}
The projection $\Pi_0$ accounts for $\cD_{W,m}(I)=0$.
For $T\in\HH$, we have $\Pi_0(T)=T$, which gives the stated normalization identity.
\end{proof}

\subsection{Proof of Lemma~\ref{lem:nonlinear-bias}}\label{sec:bias-proof}

We express the inner product of the mean update with a direction $T\in\HH$ as a directional derivative of the Haar-averaged Choi overlap.
Its symmetries reduce the bias to pairwise eigenvalue differences, whose nonlinear remainder is controlled by a mixed fourth moment.
The positive representation and fourth-moment estimate are proved in Appendix~\ref{app:bias-auxiliary}.

\paragraph*{\textbf{Reducing to eigenvalues.}}
Define the Haar-averaged Choi overlap
\begin{equation}
k_m(E)
=\int\ip{\Upsilon_{(EW)^m}}{\Upsilon_{W^m}}\dd W
=\bE_W\left|\tr[(EW)^mW^{-m}]\right|^2,
\label{eq:choi-overlap}
\end{equation}
and 
\begin{align}
\mu(H) := 2d\Gamma_{d,m}\cM_{d,m}(H).
\end{align}
We analyze the nonlinear bias by testing it against an arbitrary traceless Hermitian direction $T$. 
The bias in this direction is
\begin{align}
\ip{T}{\cM_{d,m}(H)-H}
=\frac{1}{2d\Gamma_{d,m}}\ip{T}{\mu(H)}-\ip{T}{H}.
\end{align}
Since the linear term $\ip{T}{H}$ is explicit, we first express
$\ip{T}{\mu(H)}$ as a directional derivative of the
Haar-averaged Choi overlap.
Using the Hilbert--Schmidt adjoint $\cD_{W,m}^*$ and the definition of $\cD_{W,m}$ as the derivative of the Choi map, we obtain

\begin{align}
\ip{T}{\mu(H)}
&= \int \ip{T}{\cD_{W,m}^*\bigl(\Upsilon_{(e^{\ii H}W)^m}-\Upsilon_{W^m}\bigr)} \dd W 
= \int \ip{\cD_{W,m} \bigl(T\bigr)}{\Upsilon_{(e^{\ii H}W)^m}-\Upsilon_{W^m}} \dd W \notag \\
&=\left.\frac{\dd}{\dd t}
\int\ip{\Upsilon_{(e^{\ii tT}W)^m}}{\Upsilon_{(e^{\ii H}W)^m}}
\dd W\right|_{t=0} 
=\left.\frac{\dd}{\dd t}k_m(e^{\ii H}e^{-\ii tT})\right|_{t=0},
\label{eq:update-matrix-to-choi-overlap}
\end{align}
The last equality uses the Haar change of variable $W\mapsto e^{-\ii tT}W$ and the symmetry of the real Hilbert--Schmidt inner product on Hermitian Choi operators.
The reference term vanishes because
\begin{align}
\left. \frac{\dd }{\dd t} \ip{\Upsilon_{(e^{\ii tT}W)^m}}{\Upsilon_{W^m}} \right|_{t=0}
= \frac{1}{2} \frac{\dd}{\dd t} \norm{\Upsilon_{(e^{\ii tT}W)^m}}{F}^2 = 0.
\end{align}

Therefore, the nonlinear bias is controlled by the Haar-averaged Choi overlap $k_m(e^{\ii H} e^{-\ii tT})$.
We use the following symmetries of $k_m$ to reduce this derivative to eigenvalue coordinates.
Haar invariance and $(QWQ^\dagger)^m=QW^mQ^\dagger$ for any unitary $Q$ imply
\begin{equation}
k_m(QEQ^\dagger)=k_m(E),\qquad
k_m(E^\dagger)=k_m(E),\qquad k_m(e^{\ii\theta}E)=k_m(E).
\label{eq:choi-overlap-symmetry}
\end{equation}
For the identity $k_m(E^\dagger)=k_m(E)$, substitute $W=EB$ in $k_m(E^\dagger)$ and interchange the two Choi operators in their real Hilbert--Schmidt inner product.
Then, for all $T\in\HH$, Eq.~\eqref{eq:update-matrix-to-choi-overlap} and conjugation invariance give
\begin{align}
\langle T,\mu(QHQ^\dagger)\rangle
&=\left.\frac{\dd}{\dd t}k_m(e^{\ii QHQ^\dagger}e^{-\ii tT})\right|_{t=0}
=\langle Q^\dagger TQ,\mu(H)\rangle 
=\langle T,Q\mu(H)Q^\dagger\rangle.
\end{align}
Thus $\mu(QHQ^\dagger)=Q\mu(H)Q^\dagger$, and unitary invariance of the projective seminorm reduces the proof to diagonal $H$.
If $H$ is diagonal, conjugation by every diagonal unitary fixes $H$, so covariance forces $\mu(H)$ to be diagonal as well.
Hence we can write
\begin{align}
H=\diag(\bm{h}),\qquad \mu(H)=\diag(\mu_1(\bm{h}),\cdots,\mu_d(\bm{h})).
\end{align}
Write
$e_i=\mu_i(\bm h)/(2d\Gamma_{d,m})-h_i$
for the eigenvalues of the bias.
By the definition of the projective seminorm,
\begin{align}
\pr{\cM_{d,m}(H)-H}=\frac12\max_{i,j}|e_i-e_j|.
\end{align}
Thus controlling pairwise error differences bounds the bias directly in
the seminorm used for the update error.

It therefore suffices to use diagonal $T$ to recover the entries of $\mu(H)$ in Eq.~\eqref{eq:update-matrix-to-choi-overlap}.

\paragraph*{\textbf{Representation of $\mu(\bm{h})$.}}
Define
\begin{align}
f_m(\bm{h})=k_m(e^{\ii\diag(\bm{h})}), \qquad \bm{h}\in\mathbb R^d.
\end{align}
For any real vector $\bm{t}$ with $\sum_i t_i=0$, take $T=\diag(\bm{t})$.
Since $H=\diag(\bm{h})$ and $T$ commute, Eq.~\eqref{eq:update-matrix-to-choi-overlap} and the chain rule give
\begin{align}
\sum_i t_i\mu_i(\bm{h})
=\left.\frac{\dd}{\dd s}f_m(\bm{h}-s\bm{t})\right|_{s=0}
=-\sum_i t_i\partial_i f_m(\bm{h}).
\end{align}
Hence $\mu_i(\bm h)+\partial_i f_m(\bm h)$ is independent of $i$.
Phase invariance, $f_m(\bm h+s\bm1)=f_m(\bm h)$, gives $\sum_i\partial_i f_m(\bm h)=0$; tracelessness gives $\sum_i\mu_i(\bm h)=0$.
The common value therefore vanishes, proving
\begin{equation}
\mu_i(\bm{h})=-\partial_i f_m(\bm{h}).
\label{eq:spectral-gradient}
\end{equation}

The following lemma gives a finite cosine expansion of $f_m$
with nonnegative weights and an exact second-moment identity.
The proof is deferred to Appendix~\ref{app:proof-spectral-representation}.

\begin{lemma}\label{lem:spectral-representation}
There exist finitely supported nonnegative weights $w_{\bm\nu}$, $\bm\nu\in\mathbb Z^d$, invariant under coordinate permutations, such that
\begin{equation}
f_m(\bm h)
= \sum_{\bm\nu}w_{\bm\nu}\cos(\bm\nu\cdot\bm h),
\label{eq:positive-cosines}
\end{equation}
and the second moment is
\begin{equation}
\sum_{\bm\nu}w_{\bm\nu}\nu_i\nu_j
= 2d\Gamma_{d,m} \left(\delta_{ij}-\frac1d\right).
\label{eq:second-spectral-moment}
\end{equation}
\end{lemma}

By Eq.~\eqref{eq:spectral-gradient} and Eq.~\eqref{eq:positive-cosines},
\begin{equation}
\mu_i(\bm{h})=\sum_{\bm{\nu}} w_{\bm{\nu}}\nu_i\sin(\bm{\nu}\cdot\bm{h}).
\label{eq:mu-sine}
\end{equation}
Since $\sum_j h_j=0$, Eq.~\eqref{eq:second-spectral-moment} gives
\begin{align}
\sum_{\bm\nu}w_{\bm\nu}\nu_i(\bm\nu\cdot\bm h)
&= \sum_j h_j \sum_{\bm\nu}w_{\bm\nu}\nu_i\nu_j 
= 2d\Gamma_{d,m}h_i.
\end{align}
Combining this identity with Eq.~\eqref{eq:mu-sine}, we obtain
\begin{align}
\frac{\mu_i(\bm h)}{2d\Gamma_{d,m}}-h_i
= \frac{1}{2d\Gamma_{d,m}} \sum_{\bm\nu}w_{\bm\nu}\nu_i
\left[ \sin(\bm\nu\cdot\bm h)-\bm\nu\cdot\bm h \right].
\end{align}
Thus the normalization by $2d\Gamma_{d,m}$ cancels the linear term exactly, and the bias is determined by the remainder $\sin z-z$. 
We estimate this remainder through pairwise eigenvalue differences.

\paragraph*{\textbf{Bounding with a mixed fourth moment.}}
We exploit coordinate permutation symmetry to extract a factor $h_i-h_j$ and the squared frequency difference $(\nu_i-\nu_j)^2$. 
After cancellation of the linear term, the inequality $|1-\cos z|\le z^2/2$ reduces the error to the nonnegative mixed fourth moment controlled below.

Fix $i\ne j$, let $\bm{h}^{(ij)}$ interchange the $i$-th and $j$-th coordinates,
and put $\bm{h}_t=(1-t)\bm{h}^{(ij)}+t\bm{h}$. The permutation symmetry of the weights gives
\begin{align}
\mu_i(\bm{h})-\mu_j(\bm{h})
&=\frac12\sum_{\bm{\nu}} w_{\bm{\nu}}(\nu_i-\nu_j) [\sin(\bm{\nu}\cdot\bm{h})-\sin(\bm{\nu}\cdot \bm{h}^{(ij)})]\nonumber\\
&=\frac{h_i-h_j}{2}\sum_{\bm{\nu}} w_{\bm{\nu}}(\nu_i-\nu_j)^2 \int_0^1\cos(\bm{\nu}\cdot \bm{h}_t)\dd t.
\label{eq:gap-identity}
\end{align}
For $i\ne j$, Eq.~\eqref{eq:second-spectral-moment} implies
\begin{align}
\sum_{\bm\nu}w_{\bm\nu}(\nu_i-\nu_j)^2
&= \sum_{\bm\nu}w_{\bm\nu} (\nu_i^2+\nu_j^2-2\nu_i\nu_j)
= 4d\Gamma_{d,m}.
\end{align}
Dividing Eq.~\eqref{eq:gap-identity} by $2d\Gamma_{d,m}$
and subtracting $h_i-h_j$ therefore gives
\begin{align}
e_i-e_j
= \frac{h_i-h_j}{4d\Gamma_{d,m}} \sum_{\bm\nu}w_{\bm\nu}(\nu_i-\nu_j)^2
\int_0^1 \left[ \cos(\bm\nu\cdot\bm h_t)-1 \right]\dd t.
\end{align}
Using $w_{\bm\nu}\ge0$ and $|1-\cos z|\le z^2/2$, we obtain
\begin{equation}
|e_i-e_j|
\le
\frac{|h_i-h_j|}{8d\Gamma_{d,m}}
\int_0^1
\sum_{\bm\nu}w_{\bm\nu}
(\nu_i-\nu_j)^2
(\bm\nu\cdot\bm h_t)^2
\dd t.
\label{eq:gap-to-fourth}
\end{equation}
We have now reduced the full nonlinear problem to one nonnegative fourth
moment. The needed bound is the next lemma.
The proof of Lemma~\ref{lem:mixed-fourth} is deferred to
Appendix~\ref{app:mixed-fourth}.

\begin{lemma}[Mixed fourth-moment bound]\label{lem:mixed-fourth}
For every real traceless $\bm{x}=(x_1,\cdots,x_d)$ and every $i\ne j$,
\begin{equation}
\sum_{\bm{\nu}} w_{\bm{\nu}}(\nu_i-\nu_j)^2(\bm{\nu}\cdot\bm{x})^2
\le384d\Gamma_{d,m}^2\|\bm{x}\|_\infty^2.
\label{eq:mixed-fourth}
\end{equation}
\end{lemma}

Every $\bm{h}_t$ is traceless and satisfies $\|\bm{h}_t\|_\infty\le\|\bm{h}\|_\infty=\op H$.
Substituting Lemma~\ref{lem:mixed-fourth} into Eq.~\eqref{eq:gap-to-fourth} gives
\begin{align}
|e_i-e_j|
\le48\Gamma_{d,m}\op H^2|h_i-h_j|.
\end{align}
Taking half the maximum over $i,j$ yields
\begin{align}
\pr{\cM_{d,m}(H)-H}
\le48\Gamma_{d,m}\op H^2\frac{\max_{i,j}|h_i-h_j|}{2}
=48\Gamma_{d,m}\op H^2\pr H.
\end{align}

\subsection{Proof of Lemma~\ref{lem:statistical-error}}\label{sec:noise-proof}

Fix the residual $H$. By Eq.~\eqref{eq:update-matrix-definition}, the statistical error is the operator norm of the centered sample mean,
\begin{align}
\op{\hat H-\cM_{d,m}(H)}
=\op{\frac{1}{N}\sum_{s=1}^N
  \left(\frac{\Delta_s}{\Gamma_{d,m}}-\cM_{d,m}(H)\right)},
\end{align}
where $\bE[\Delta_s/\Gamma_{d,m}]=\cM_{d,m}(H)$.
To prove Lemma~\ref{lem:statistical-error}, we distinguish two cases according to the required success probability.
\begin{itemize}
\item At high confidence, the matrix Bernstein inequality gives the desired bound directly.
\item For lower confidence requirements, we apply Markov's inequality to a high moment of the centered sample mean.
\end{itemize}
Throughout the proof, $C$ denotes a universal constant that may change from line to line.
We begin with the Bernstein bound proved in Appendix~\ref{app:noise-Bernstein}.

\begin{lemma}[Auxiliary Bernstein estimate]\label{lem:noise-Bernstein}
For every fixed $H\in\HH$, integers $m,N\ge1$, and $0<\delta<1$, we have with probability at least $1-\delta$
\begin{equation}
\op{\hat H-\cM_{d,m}(H)}
\le\frac{d}{\sqrt{\Gamma_{d,m}}}
\left(\sqrt{\frac{2\log(2d/\delta)}{N}}+\frac{3d\log(2d/\delta)}{N}\right).
\label{eq:noise-Bernstein}
\end{equation}
\end{lemma}

Set $\ell=\log(2/\delta)$ and assume $N\ge d^2\ell$ as in Lemma~\ref{lem:statistical-error}.
In the high-confidence case $\ell\ge\log d$, we have $\log(2d/\delta)=\ell+\log d\le2\ell$.
Lemma~\ref{lem:noise-Bernstein} therefore gives, with probability at least $1-\delta$,
\begin{align}
\op{\hat H-\cM_{d,m}(H)}
\le\frac{d}{\sqrt{\Gamma_{d,m}}}
\left(2\sqrt{\frac{\ell}{N}}+\frac{6d\ell}{N}\right)
\le8d\sqrt{\frac{\ell}{N\Gamma_{d,m}}}.
\end{align}
The last step uses $d\ell/N\le\sqrt{\ell/N}$, which follows from $N\ge d^2\ell$.
This proves Lemma~\ref{lem:statistical-error} in the high-confidence case.

It remains to consider $\ell<\log d$. We use the following moment bound, proved in Appendix~\ref{app:noise-sample-mean-moment}.

\begin{lemma}[Operator-norm moment of the sample mean]\label{lem:noise-sample-mean-moment}
Fix $d\ge2$ and a residual $H\in\HH$. For $N\ge1$ independent experiments of query depth $m\ge1$ and every integer $p\ge1$,
\begin{equation}
\left(\bE\op{\hat H-\cM_{d,m}(H)}^{2p}\right)^{1/(2p)}
\le\frac{C}{\sqrt{\Gamma_{d,m}}}
\left(d^{1/(2p)}\sqrt{\frac{d(d+p)}{N}}
+N^{-1+1/(2p)}d^{3/2}p^{9/2}\right).
\label{eq:noise-sample-mean-moment}
\end{equation}
\end{lemma}

Take $p=\lceil\log(2d)\rceil$. Then $d^{1/p}\le e$ and $p=O(d)$, so the first term in parentheses in Eq.~\eqref{eq:noise-sample-mean-moment} is at most $Cd/\sqrt N$.
To compare the second term with the same scale, use $N\ge d^2\ell\ge d^2\log 2$ to obtain
\begin{align}
\frac{N^{-1+1/(2p)}d^{3/2}p^{9/2}}{d/\sqrt N}
\le C d^{-1/2+1/p}p^{9/2}
\le C\frac{(\log(2d))^{9/2}}{\sqrt d}
\le C.
\end{align}
The last ratio is bounded uniformly for $d\ge2$. Thus the $2p$-th root of the moment in Lemma~\ref{lem:noise-sample-mean-moment} is at most $Cd/\sqrt{N\Gamma_{d,m}}$.
Markov's inequality now gives
\begin{align}
\Pr\!\left\{\op{\hat H-\cM_{d,m}(H)}>\frac{eCd}{\sqrt{N\Gamma_{d,m}}}\right\}
\le e^{-2p}\le\delta,
\end{align}
where $p\ge\log d>\ell=\log(2/\delta)$.
As $\ell\ge\log 2$, the threshold is at most a universal constant times $d\sqrt{\ell/(N\Gamma_{d,m})}$. This proves Eq.~\eqref{eq:simple-concentration} in the remaining case.

\subsection{Technical lemmas for the proof of Lemma~\ref{lem:nonlinear-bias}}
\label{app:bias-auxiliary}

First, we introduce a positive representation of the Haar-averaged Choi overlap. 
It expresses the averaged Choi overlap through a positive operator and a finite-dimensional unitary representation, as shown in the following lemma. 

\begin{lemma}[Positive representation of the averaged Choi overlap]\label{lem:positive-realization}
There is a finite-dimensional unitary representation $\rho_m$ that is unitarily equivalent to a direct sum of finitely many copies of the mixed tensor representation
\begin{align}
\cR_m(E)=E^{\otimes m}\otimes\bar E^{\otimes m},
\end{align}
and an operator $\Omega_m\succeq0$ commuting with every $\rho_m(E)$, such that
\begin{equation}
k_m(E)=\tr[\Omega_m\rho_m(E)].
\label{eq:positive-realization}
\end{equation}
\end{lemma}

Positivity yields the nonnegative spectral weights in Lemma~\ref{lem:spectral-representation}.
The commutation property and the explicit tensor structure are then used to derive the mixed fourth-moment bound in Lemma~\ref{lem:mixed-fourth},
which controls the nonlinear bias.

\begin{proof}
For $\alpha=(i,j,s,\ell)\in\{1,\cdots,d\}^4$, define each coordinate of the Choi operator by
\begin{align}
f_\alpha(W)
= \langle ij|\Upsilon_{W^m}|s\ell\rangle
= (W^m)_{ij}\overline{(W^m)_{s\ell}}.
\end{align}
Expanding the matrix products shows that each $f_\alpha(W)$ is a sum of products containing exactly $m$ entries of $W$ and $m$ conjugated entries of $W$. 
Every such product is a matrix entry of $\cR_m(W)=W^{\otimes m}\otimes\bar W^{\otimes m}$. 
Set $D=d^{2m}$, the dimension of this tensor space.
There are therefore fixed coefficients $c_{\alpha,uv}$ such that
\begin{align}
f_\alpha(W)
=
\sum_{u,v=1}^D
c_{\alpha,uv}\,[\cR_m(W)]_{uv}.
\end{align}
These coefficients depend only on the index contractions and are independent of $W$.

Define $\rho_m(E)=\cR_m(E)\otimes I_D$, where $\ket\eta=\sum_{v=1}^D\ket{vv}$.
The vector $\ket\eta$ is unnormalized, and $\rho_m$ acts on $\mathbb C^D\otimes\mathbb C^D$.
For each $\alpha$, define the fixed vector
\begin{align}
\ket{m_\alpha}
=
\sum_{u,v=1}^D
\overline{c_{\alpha,uv}}\ket{uv}.
\end{align}
The coefficient expansion then gives
\begin{align}
\langle m_\alpha|\rho_m(W)|\eta\rangle
&= \sum_{u,v=1}^D c_{\alpha,uv}[\cR_m(W)]_{uv}
=f_\alpha(W).
\end{align}
Since Choi operators are Hermitian, their overlap can be written
in terms of the coordinates above as
\begin{align}
k_m(E)
&= \int \tr\!\left[ \Upsilon_{(EW)^m}\Upsilon_{W^m} \right]\dd W
= \sum_\alpha\int f_\alpha(EW)\overline{f_\alpha(W)}\dd W \notag \\
&= \sum_\alpha\int \langle m_\alpha| \rho_m(E)\rho_m(W) |\eta\rangle \langle\eta| \rho_m(W)^\dagger |m_\alpha\rangle \dd W.
\end{align}
Define two positive semidefinite operators
\begin{align}
G_0
= \int \rho_m(W)\ket\eta\bra\eta\rho_m(W)^\dagger\dd W,
\qquad
P_0
= \sum_\alpha\ket{m_\alpha}\bra{m_\alpha}.
\end{align}
Then, we have
\begin{align}
k_m(E)
&= \sum_\alpha \langle m_\alpha|\rho_m(E)G_0|m_\alpha\rangle 
= \tr[P_0\rho_m(E)G_0].
\end{align}
By the Haar-averaging property, $G_0$ commutes with every
$\rho_m(E)$, and so does its positive square root $G_0^{1/2}$.
Set
\begin{align}
\Omega_0=G_0^{1/2}P_0G_0^{1/2}.
\end{align}
The sandwich form and $P_0\succeq0$ imply $\Omega_0\succeq0$.
Moreover, cyclicity of the trace and the commutation property give
\begin{align}
\tr[\Omega_0\rho_m(E)]
= \tr[P_0G_0^{1/2}\rho_m(E)G_0^{1/2}] 
= \tr[P_0\rho_m(E)G_0] 
= k_m(E).
\end{align}
Thus we have obtained the desired trace representation with
a positive operator.
To obtain a positive operator that also commutes with the
representation, define
\begin{align}
\Omega_m
= \int \rho_m(Q)\Omega_0\rho_m(Q)^\dagger\dd Q.
\end{align}
By the Haar-averaging property, $\Omega_m\succeq0$ and $[\Omega_m,\rho_m(E)]=0$ for every $E$.

It remains to check that this averaging preserves $k_m$.
Using cyclicity of the trace and the representation property, we have
\begin{align}
\tr[\Omega_m\rho_m(E)]
&= \int \tr\!\left[ \Omega_0\rho_m(Q)^\dagger\rho_m(E)\rho_m(Q)
\right]\dd Q \notag\\
&= \int \tr[\Omega_0\rho_m(Q^\dagger EQ)]\dd Q \notag \\
&= \int k_m(Q^\dagger EQ)\dd Q 
= k_m(E).
\end{align}
The last equality follows from the conjugation invariance in
Eq.~\eqref{eq:choi-overlap-symmetry}.
This proves all the claimed properties.
\end{proof}

\subsubsection{Proof of Lemma~\ref{lem:spectral-representation}}
\label{app:proof-spectral-representation}

\paragraph*{\textbf{Proof of Eq.~\eqref{eq:positive-cosines}.}}
We use the representation $\rho_m(E)=\cR_m(E)\otimes I_D$, with $D=d^{2m}$,
and the positive operator $\Omega_m$ constructed in Lemma~\ref{lem:positive-realization}.
Let
\begin{align}
E=\diag(e^{\ii h_1},\cdots,e^{\ii h_d}).
\end{align}
A standard tensor basis vector for the representation space has the form
$\ket{\beta} = \ket{i_1}\otimes\cdots\otimes\ket{i_m} \otimes \ket{j_1}\otimes\cdots\otimes\ket{j_m} \otimes\ket a$.
Since $E$ and $\bar E$ are diagonal,
\begin{align}
\rho_m(E)\ket{\beta}
= \exp\!\left( \ii\sum_{r=1}^m h_{i_r} - \ii\sum_{r=1}^m h_{j_r} \right)\ket{\beta}.
\end{align}
For each $s\in\{1,\cdots,d\}$, define
\begin{align}
\nu_s(\beta)
= \#\{r:i_r=s\} - \#\{r:j_r=s\},
\end{align}
where $\#$ denotes the number of elements in a set.
Thus $\nu_s(\beta)$ counts how many times the index $s$ appears among the ordinary tensor factors, minus how many times it appears among the conjugate tensor factors.
Writing
$\bm{\nu}(\beta)=(\nu_1(\beta),\cdots,\nu_d(\beta))$,
we obtain
\begin{align}
\rho_m(E)\ket{\beta}
= e^{\ii\bm{\nu}(\beta)\cdot\bm h}\ket{\beta}.
\end{align}
Each $\bm{\nu}(\beta)$ belongs to $\mathbb Z^d$, and $\sum_{s=1}^d\nu_s(\beta)=m-m=0$.
Using Eq.~\eqref{eq:positive-realization} and the diagonal action above, we have
\begin{align}
f_m(\bm h)
= \tr[\Omega_m\rho_m(E)] 
= \sum_{\beta} \bra{\beta} \Omega_{m} \rho_m(E) \ket{\beta}
= \sum_\beta \langle\beta|\Omega_m|\beta\rangle e^{\ii\bm{\nu}(\beta)\cdot\bm h}.
\end{align}
Moreover, $\langle\beta|\Omega_m|\beta\rangle\ge0$ because $\Omega_m\succeq0$.
For each $\bm\nu\in\mathbb Z^d$, define
\begin{align}
w_{\bm\nu}
= \sum_{\beta:\,\bm{\nu}(\beta)=\bm\nu} \langle\beta|\Omega_m|\beta\rangle,
\label{eq:weight-definition}
\end{align}
with the empty sum understood to be zero.
Grouping the terms with the same frequency gives
\begin{align}
f_m(\bm h)
= \sum_{\bm\nu}w_{\bm\nu} e^{\ii\bm\nu\cdot\bm h}, \qquad
w_{\bm\nu}\ge0.
\end{align}
Each weight can be recovered from $f_m$ by Fourier orthogonality:
\begin{align}
w_{\bm\nu}
=
\frac{1}{(2\pi)^d}
\int_{[-\pi,\pi]^d}
f_m(\bm h)e^{-\ii\bm\nu\cdot\bm h}\dd\bm h.
\end{align}

For every coordinate permutation matrix $P$,
Eq.~\eqref{eq:choi-overlap-symmetry} gives
\begin{align}
f_m(P\bm h)=f_m(\bm h),
\qquad
f_m(-\bm h)=f_m(\bm h).
\end{align}
In the coefficient formula, the changes of variables
$\bm h=P\bm x$ and $\bm h=-\bm x$ therefore give
\begin{align}
w_{P\bm\nu}=w_{\bm\nu},
\qquad
w_{-\bm\nu}=w_{\bm\nu}.
\end{align}
Finally,
\begin{align}
f_m(\bm h)
&= \frac{f_m(\bm h)+f_m(-\bm h)}{2} 
= \sum_{\bm\nu}w_{\bm\nu} \frac{ e^{\ii\bm\nu\cdot\bm h} + e^{-\ii\bm\nu\cdot\bm h}}{2} 
= \sum_{\bm\nu}w_{\bm\nu} \cos(\bm\nu\cdot\bm h).
\end{align}
This proves Eq.~\eqref{eq:positive-cosines} with the claimed
symmetries.

\paragraph*{\textbf{Proof of Eq.~\eqref{eq:second-spectral-moment}.}}
Then, we compute the second moment.
Fix an arbitrary $\bm x\in\mathbb R^d$, and set
\begin{align}
x_{\mathrm{av}}=\frac1d\sum_{i=1}^d x_i,
\qquad
T=\diag(\bm x-x_{\mathrm{av}}\bm1).
\end{align}
Then $T\in\HH$. Since $e^{\ii s\diag(\bm x)} = e^{\ii s x_{\mathrm{av}}}e^{\ii sT}$, the phase invariance in Eq.~\eqref{eq:choi-overlap-symmetry}
implies
\begin{align}
f_m(s\bm x)=k_m(e^{\ii sT}).
\end{align}

For fixed $W$, the Choi operator $\Upsilon_{(e^{\ii sT}W)^m}$ is Hermitian, has constant squared Frobenius norm, and has derivative $\cD_{W,m}(T)$ at $s=0$:
\begin{align}
\fr{\Upsilon_{(e^{\ii sT}W)^m}}^2=d^2,
\qquad
\left.\frac{\dd}{\dd s}
\Upsilon_{(e^{\ii sT}W)^m}\right|_{s=0}
=\cD_{W,m}(T).
\end{align}
Differentiating the constant squared norm twice gives
\begin{align}
0
= \left.\frac{\dd^2}{\dd s^2} \fr{\Upsilon_{(e^{\ii sT}W)^m}}^2\right|_{s=0} 
&= 2\fr{\cD_{W,m}(T)}^2 + 2\left.\frac{\dd^2}{\dd s^2} \ip{\Upsilon_{(e^{\ii sT}W)^m}}{\Upsilon_{W^m}} \right|_{s=0}, \notag \\
\Rightarrow\quad
-\left.\frac{\dd^2}{\dd s^2} \ip{\Upsilon_{(e^{\ii sT}W)^m}}{\Upsilon_{W^m}}
\right|_{s=0}
&= \fr{\cD_{W,m}(T)}^2.
\end{align}
By the definition of $k_m$,
\begin{align}
f_m(s\bm x)
=
\int\ip{\Upsilon_{(e^{\ii sT}W)^m}}{\Upsilon_{W^m}}\dd W.
\end{align}
The integrand is smooth and the unitary group is compact,
so differentiation may be passed under the integral.
Using Eq.~\eqref{eq:normalization-identity}, we obtain
\begin{align}
-\left.\frac{\dd^2}{\dd s^2}
f_m(s\bm x)\right|_{s=0}
= \int\fr{\cD_{W,m}(T)}^2\dd W 
= 2d\Gamma_{d,m}\fr T^2 
= 2d\Gamma_{d,m} \left[ \sum_i x_i^2 -\frac1d\left(\sum_i x_i\right)^2 \right]. 
\end{align}

On the other hand, differentiating the finite cosine expansion gives
\begin{align}
-\left.\frac{\dd^2}{\dd s^2} f_m(s\bm x)\right|_{s=0}
= \sum_{\bm\nu} w_{\bm\nu}(\bm\nu\cdot\bm x)^2.
\end{align}
Comparing the two expressions yields, for every
$\bm x\in\mathbb R^d$,
\begin{align}
\sum_{\bm\nu}
w_{\bm\nu}(\bm\nu\cdot\bm x)^2
= 2d\Gamma_{d,m} \left[ \sum_i x_i^2 -\frac1d\left(\sum_i x_i\right)^2
\right].
\end{align}

Since this identity holds for every $\bm x\in\mathbb R^d$,
the corresponding real symmetric matrices are equal:
\begin{align}
\sum_{\bm\nu}w_{\bm\nu}\bm\nu\bm\nu^{\mathsf T}
=
2d\Gamma_{d,m}
\left(I-\frac1d\bm1\bm1^{\mathsf T}\right).
\end{align}
Taking the $(i,j)$ entry proves
Eq.~\eqref{eq:second-spectral-moment}.

\subsubsection{Proof of Lemma~\ref{lem:mixed-fourth}}\label{app:mixed-fourth}

Our goal is to bound the mixed fourth moment in Eq.~\eqref{eq:mixed-fourth}.
We first express this moment as a weighted trace of operators, so that we can use the tensor structure and conjugation invariance from Lemma~\ref{lem:positive-realization}.
The tensor structure bounds a sum over all Hermitian directions.
We then use conjugation invariance to turn this summed bound into the required bound for the particular direction.

\paragraph*{\textbf{Trace representation of mixed fourth moment.}}
For $X\in\HH$, define the Hermitian generator $\cJ_m(X)$ by
\begin{align}
\cR_m(e^{\ii tX})=e^{\ii t\cJ_m(X)}.
\end{align}
Since $X$ is Hermitian, we have
$\overline{e^{\ii tX}}=e^{-\ii tX^{\mathsf T}}$, and hence $\cR_m(e^{\ii tX})
= (e^{\ii tX})^{\otimes m} \otimes (e^{-\ii tX^{\mathsf T}})^{\otimes m}$.
Applying the product rule at $t=0$, where every tensor
factor equals the identity, gives
\begin{align}
\left.\frac{\dd}{\dd t}\cR_m(e^{\ii tX})\right|_{t=0}
=
\ii\sum_{r=1}^mX^{(r)}
-
\ii\sum_{s=1}^m(X^{\mathsf T})^{(\bar s)}.
\end{align}
On the other hand,
$\cR_m(e^{\ii tX})=e^{\ii t\cJ_m(X)}$
implies that this derivative equals $\ii\cJ_m(X)$.
Then, we have
\begin{align}
\cJ_m(X)
= \sum_{r=1}^mX^{(r)} - \sum_{s=1}^m(X^{\mathsf T})^{(\bar s)}.
\end{align}
Here $X^{(r)}$ acts as $X$ on the $r$th ordinary tensor factor,
and $(X^{\mathsf T})^{(\bar s)}$ acts as $X^{\mathsf T}$ on the $s$th
conjugate tensor factor, with identities on all other factors.
For the representation $\rho_m=\cR_m\otimes I_D$, set
$\cJ(X)=\cJ_m(X)\otimes I_D$, so that
\begin{align}
\rho_m(e^{\ii tX})=e^{\ii t\cJ(X)}.
\end{align}

To see the connection with the spectral moment, let
$X=\diag(\bm x)\in\HH$ and
$T_{ij}=\ket i\bra i-\ket j\bra j$.
Then, with the definition of the weight $w_{\bm\nu}$ in Eq.~\eqref{eq:weight-definition}, the L.H.S of Eq.~\eqref{eq:mixed-fourth} can be expressed as a trace:
\begin{align}
\sum_{\bm\nu}w_{\bm\nu} (\nu_i-\nu_j)^2(\bm\nu\cdot\bm x)^2
&= \sum_{\beta} \bra{\beta}\Omega_m\ket{\beta} (\nu_i(\beta) - \nu_j(\beta))^2 (\bm\nu(\beta)\cdot \bm x)^2 \notag \\
&= \sum_\beta \bra{\beta} \Omega_m \cJ(T_{ij})^2 \cJ(X)^2 \ket{\beta} 
= \tr\!\left[ \Omega_m\cJ(T_{ij})^2\cJ(X)^2 \right],
\end{align}
where the second equality uses the facts that $\cJ(T_{ij})^2 \ket{\beta} = (\nu_i - \nu_j)^2 \ket{\beta}$ and $\cJ(X)^2 \ket{\beta} = (\bm\nu(\beta)\cdot \bm x)^2 \ket{\beta}$. 
We will bound this trace using the explicit tensor formula and conjugation invariance.

For this purpose, define the following second and fourth moments:
\begin{equation}
q_2(X)=\tr[\Omega_m\cJ(X)^2]=2d\Gamma_{d,m}\tr[X^2],\qquad
q_4(X)=\tr[\Omega_m\cJ(X)^4],\quad X\in\HH.
\label{eq:quartic-definition}
\end{equation}
The identity $q_2(X)=2d\Gamma_{d,m}\tr[X^2]$ follows from Eq.~\eqref{eq:second-spectral-moment}.
The covariance identity $\cJ(QXQ^\dagger) = \rho_m(Q)\cJ(X)\rho_m(Q)^\dagger$,
together with $[\Omega_m,\rho_m(Q)]=0$, shows that both $q_2$ and $q_4$ are invariant under unitary conjugation.
Thus diagonalization extends the formula for $q_2$ to every $X\in\HH$.
Moreover, the real-linearity of $\cJ$ makes $q_4$ a real homogeneous polynomial of degree four on $\HH$.

To describe mixed fourth moments, we allow the four generator factors in $q_4(X)$ to have different arguments and average over their possible orders.
For $X_1,X_2,X_3,X_4\in\HH$, define
\begin{align}
q_4(X_1,X_2,X_3,X_4)
:= \frac{1}{4!}\sum_{\pi\in S_4} \tr\!\left[ \Omega_m \cJ(X_{\pi(1)}) \cJ(X_{\pi(2)}) \cJ(X_{\pi(3)}) \cJ(X_{\pi(4)}) \right],
\end{align}
where $S_4$ is the set of all permutations of $\{1,2,3,4\}$.
When all four arguments equal $X$, we have $q_4(X,X,X,X)=q_4(X)$.
Thus this four-variable form is the symmetric polarization of the original quartic polynomial.

For diagonal $T=\diag(\bm t)$ and $X=\diag(\bm x)$,
the generators commute, so all the orders in
$q_4(T,T,X,X)$ give the same product.
Using their common eigenvalues and the definition of
$w_{\bm\nu}$, we obtain
\begin{align}
q_4(T,T,X,X)
= \tr[\Omega_m\cJ(T)^2\cJ(X)^2] 
= \sum_{\bm\nu}w_{\bm\nu} (\bm\nu\cdot\bm t)^2(\bm\nu\cdot\bm x)^2.
\end{align}
For arbitrary $T,X\in\HH$, expansion of $q_4(sT+tX)$ shows that its $s^2t^2$ coefficient is $6q_4(T,T,X,X)$.
We next establish bounds for arbitrary directions, since the basis directions in the following lemma need not commute with $X$.

Differentiating $[\Omega_m,\rho_m(e^{\ii tX})]=0$
at $t=0$ shows that $\Omega_m$ commutes with every generator.
Extracting the coefficient above and using cyclicity gives
\begin{align}
q_4(T,T,X,X)
= \frac23\tr[\Omega_m\cJ(T)^2\cJ(X)^2] + \frac13\tr[\Omega_m\cJ(T)\cJ(X)\cJ(T)\cJ(X)].
\end{align}
Cauchy--Schwarz gives
\begin{align}
|\tr[\Omega_m\cJ(T)\cJ(X)\cJ(T)\cJ(X)]|
\le \sqrt{\tr[\Omega_m\cJ(T)\cJ(X)^2\cJ(T)]\, \tr[\Omega_m\cJ(X)\cJ(T)^2\cJ(X)]} 
= \tr[\Omega_m\cJ(T)^2\cJ(X)^2],
\end{align}
where the last equality uses $[\Omega_m,\cJ(T)]=[\Omega_m,\cJ(X)]=0$.
The right-hand side is nonnegative, since it equals $\fr{\cJ(T)\cJ(X)\Omega_m^{1/2}}^2$.
Consequently,
\begin{equation}
0\le q_4(T,T,X,X)
\le\tr[\Omega_m\cJ(T)^2\cJ(X)^2].
\label{eq:mixed-positive}
\end{equation}

\paragraph*{\textbf{Bounding the sum over directions.}}
We first control $\sum_a q_4(T_a,T_a,X,X)$ over an orthonormal basis of $\HH$.
By Eq.~\eqref{eq:mixed-positive}, this reduces to bounding $\sum_a\cJ(T_a)^2$, to which the tensor completeness identities apply.
The remaining two generator factors then give the known second moment $q_2(X)$. 
The next lemma carries out this step; afterwards, conjugation invariance will turn the summed bound into a bound for $T_{ij}$.

\begin{lemma}[Summed squared generators]\label{lem:generator-sum}
Let $\{T_a\}_{a=1}^{d^2-1}$ be a Hilbert--Schmidt orthonormal basis
of $\HH$, as in Eq.~\eqref{eq:basis-indentities}. For $\cJ$ above, we have
\begin{equation}
\sum_a\cJ(T_a)^2\preceq C_* I,\qquad C_*=2m(m+d-1).
\label{eq:generator-sum}
\end{equation}
For the quartic $q_4$ in Eq.~\eqref{eq:quartic-definition},
there is a scalar $\tau\ge0$ such that, for every $X\in\HH$,
\begin{equation}
\sum_a q_4(T_a,T_a,X,X)=\tau\tr[X^2],\qquad
\tau\le 2dC_*\Gamma_{d,m}.
\label{eq:quartic-contraction}
\end{equation}
\end{lemma}
\begin{proof}
It suffices to work with $\cJ_m$, since $\cJ=\cJ_m\otimes I_D$.
Expanding the square gives single-factor terms and cross
terms between distinct factors.
Applying Eq.~\eqref{eq:basis-indentities} to these terms yields
\begin{align}
\sum_a\cJ_m(T_a)^2
&= \frac{2m(d^2-1)}d I
+2\sum_{r<r'}\left(\bF_{rr'}-\frac1d I\right) + 2\sum_{s<s'}\left(\bF_{\bar s\bar s'}-\frac1d I\right) -2\sum_{r,s}\left(\ket{\Phi}\bra{\Phi}_{r\bar s}-\frac1d I \right) \notag \\
& = 2mdI +2\sum_{r<r'}\bF_{rr'} +2\sum_{s<s'}\bF_{\bar s\bar s'} -2\sum_{r,s}\ket{\Phi}\bra{\Phi}_{r\bar s}.
\label{eq:swap-generator-identity}
\end{align}
There are $m(m-1)$ swaps in total, so $\bF\preceq I$ and $\ket{\Phi}\bra{\Phi}\succeq0$ give $\sum_a\cJ_m(T_a)^2\preceq[2md+2m(m-1)]I=C_*I$.
Tensoring with $I_D$ proves Eq.~\eqref{eq:generator-sum}.

The sum $\sum_a q_4(T_a,T_a,X,X)$ is independent of the orthonormal
basis: an orthogonal change of basis $O$ cancels by multilinearity
and $\sum_a O_{ab}O_{ac}=\delta_{bc}$.
Together with the conjugation invariance of $q_4$ and its polarization,
this makes the sum a conjugation-invariant quadratic form in $X$.
On traceless diagonal matrices, permutation symmetry leaves only a
multiple of $\sum_i x_i^2$. Diagonalization therefore gives
$\sum_a q_4(T_a,T_a,X,X)=\tau\tr[X^2]$.
Eq.~\eqref{eq:mixed-positive} gives $\tau\ge0$.

Finally, commutation gives
$\Omega_m\cJ(X)^2=\cJ(X)\Omega_m\cJ(X)\succeq0$.
Taking the trace of Eq.~\eqref{eq:generator-sum} against this positive
operator and using Eq.~\eqref{eq:mixed-positive} yields
\begin{align}
\sum_aq_4(T_a,T_a,X,X)
&\le\tr\!\left[ \Omega_m\left(\sum_a\cJ(T_a)^2\right)\cJ(X)^2 \right]
\le C_*q_2(X)
=2dC_*\Gamma_{d,m}\tr[X^2],
\end{align}
which proves Eq.~\eqref{eq:quartic-contraction}.
\end{proof}

\paragraph*{\textbf{From the sum to a fixed direction.}}
To pass from the sum over basis directions to the particular direction
$T_{ij}$, we first identify the possible forms of a conjugation-invariant quartic. 
The next lemma combines this classification with mixed positivity to control the fixed direction through the sum over a basis.

\begin{lemma}[An invariant-quartic bound]\label{lem:invariant-quartic}
Let $q$ be a real conjugation-invariant homogeneous quartic on $\HH$ whose symmetric polarization satisfies $q(T,T,X,X)\ge0$ for all $T,X\in\HH$.
Define $\tau\ge0$ by
\begin{align}
\sum_a q(T_a,T_a,X,X)=\tau\tr[X^2],
\qquad X\in\HH,
\end{align}
where $\{T_a\}_a$ is any Hilbert--Schmidt orthonormal basis of $\HH$.
Then, for diagonal $X\in\HH$ and
$T_{ij}=\ket i\bra i-\ket j\bra j$ with $i\ne j$,
\begin{align}
q(T_{ij},T_{ij},X,X)\le\frac{32\tau}{d}\op X^2.
\end{align}
\end{lemma}
\begin{proof}
We first show that there exist $a,b\in\mathbb R$ such that
\begin{align}
q(X)=a\tr[X^4]+b(\tr[X^2])^2, \qquad X\in\HH.
\end{align}
By unitary diagonalization, $q$ is determined by its restriction
to traceless diagonal matrices.
This restriction extends to a symmetric homogeneous polynomial
of degree four on $\mathbb R^d$ through
\begin{align}
\bm x\longmapsto
q\!\left(\diag(\bm x)-\frac1d\left(\sum_i x_i\right)I\right).
\end{align}
For $\bm x\in\mathbb R^d$, the elementary symmetric polynomials are $e_s=\sum_{1\le i_1<\cdots<i_s\le d} x_{i_1}\cdots x_{i_s}$, $s\ge1$ with $e_s=0$ for $s>d$.
The fundamental theorem of symmetric polynomials expresses every
symmetric polynomial as a polynomial in $e_1,\cdots,e_d$
\cite[Chapter~I, \S2, (2.4) and the following remark]
{macdonald1995symmetric}.
Since $e_s$ has degree $s$, the degree-four terms are $e_1^4, e_1^2e_2, e_1e_3, e_2^2, e_4$. 
For $X=\diag(\bm x)\in\HH$, we have $e_1=\sum_i x_i=0$,
so only $e_2^2$ and $e_4$ remain.

Newton's identities~\cite[Chapter~I, \S2, (2.11$'$)]{macdonald1995symmetric} give, when $\sum_i x_i=0$,
\begin{align}
\sum_i x_i^2+2e_2=0,
\qquad
\sum_i x_i^4+e_2\sum_i x_i^2+4e_4=0.
\end{align}
Consequently,
\begin{align}
e_2=-\frac12\tr[X^2], \qquad 
e_4=\frac18(\tr[X^2])^2-\frac14\tr[X^4].
\end{align}
Thus every linear combination of $e_2^2$ and $e_4$ has the asserted trace form. 
Unitary diagonalization extends this formula to all $X\in\HH$.

For $d=2,3$, we have $e_4=0$, and hence
$\tr[X^4]=\frac12(\tr[X^2])^2$.
The two trace expressions therefore reduce to a single one.
Equivalently, for $d=2,3$,
\begin{align}
q(X)=b_0(\tr[X^2])^2, \qquad b_0\in\mathbb R.
\end{align}

\paragraph*{\textbf{The case $d\ge4$.}}
Taking the $s^2t^2$ coefficient in $q(sT+tX)$ and dividing by six gives
\begin{align}
q(T,T,X,X)
&=\frac a3\left(2\tr[T^2X^2]+\tr[TXTX]\right) + \frac b3\left(\tr[T^2]\tr[X^2]+2(\tr[TX])^2\right).
\label{eq:invariant-quartic-polarization}
\end{align}
Mixed positivity gives two constraints on the coefficients.
The choices $T=\diag(1,-1,0,0,\cdots)$ and
$X=\diag(0,0,1,-1,\cdots)$ give $4b/3\ge0$,
while $q(T)=2a+4b\ge0$. Thus the coefficients
\begin{align}
\alpha=a+2b\ge0,\qquad \beta=b\ge0
\end{align}
are nonnegative, so they can be controlled separately by their contribution
to the sum over basis directions.

To bound these coefficients, sum Eq.~\eqref{eq:invariant-quartic-polarization}
over $\{T_a\}$.
Using Eq.~\eqref{eq:basis-indentities} and
$\sum_a(\tr[T_aX])^2=\tr[X^2]$ gives
\begin{align}
\tau
&=a\left(\frac{2d}{3}-\frac1d\right)+b\frac{d^2+1}{3} 
=\alpha\left(\frac{2d}{3}-\frac1d\right)
+\frac{\beta}{3}\left(d^2-4d+1+\frac6d\right).
\label{eq:quartic-coefficient-contraction}
\end{align}
For $d\ge4$, the coefficients of $\alpha$ and $\beta$ are at least
$d/2$ and $d^2/20$, respectively.
For the latter bound, $d=4$ gives $5/6\ge16/20$; for $d\ge5$, use
$d-4\ge d/5$ in $(d^2-4d+1+6/d)/3$.
The nonnegative terms in Eq.~\eqref{eq:quartic-coefficient-contraction}
therefore satisfy
\begin{align}
\alpha\le2\tau/d,\qquad \beta\le20\tau/d^2.
\end{align}
It remains to insert these bounds into the mixed form for $T_{ij}$.
For $X=\diag(\bm x)$, put $T=T_{ij}$.
Substituting $a=\alpha-2\beta$ and $[T,X]=0$ in
Eq.~\eqref{eq:invariant-quartic-polarization} gives the nonpositive term
$-2\beta\tr[T^2X^2]$.
Dropping it and using $\tr[T^2X^2]=x_i^2+x_j^2\le2\op X^2$,
$\tr[T^2]=2$, $\tr[X^2]\le d\op X^2$, and $|\tr[TX]|\le2\op X$, we obtain
\begin{align}
q(T,T,X,X)
&\le\left(2\alpha+\frac{2d+8}{3}\beta\right)\op X^2 
\le\left(4+\frac{20(2d+8)}{3d}\right)\frac{\tau}{d}\op X^2
\le\frac{32\tau}{d}\op X^2.
\end{align}

\paragraph*{\textbf{The cases $d=2,3$.}}
In these dimensions, the classification above gives
$q(X)=b_0(\tr[X^2])^2$, and mixed positivity with $T=X$ implies
$b_0\ge0$. Taking $a=0$ and $b=b_0$ in the polarization and
contraction formulas above gives $\tau=b_0(d^2+1)/3$ and, for diagonal
$X=\diag(\bm x)$,
\begin{align}
q(T_{ij},T_{ij},X,X)
&=\frac{\tau}{d^2+1}\left[2\tr[X^2]+2(x_i-x_j)^2\right] 
\le\frac{\tau(2d+8)}{d^2+1}\op X^2
\le\frac{5\tau}{d}\op X^2.
\end{align}
This also implies the claimed bound.
\end{proof}

\paragraph*{\textbf{Completing the fourth-moment bound.}}
We apply Lemma~\ref{lem:invariant-quartic} to the conjugation-invariant
quartic $q_4$ defined in Eq.~\eqref{eq:quartic-definition}.
Eq.~\eqref{eq:mixed-positive} supplies mixed positivity, and
Lemma~\ref{lem:generator-sum} gives $\tau\le2dC_*\Gamma_{d,m}$.
For $X=\diag(\bm{x})$, we conclude
\begin{align}
\sum_{\bm{\nu}} w_{\bm{\nu}}(\nu_i-\nu_j)^2(\bm{\nu}\cdot\bm{x})^2
&=q_4(T_{ij},T_{ij},X,X)
\le\frac{32\tau}{d}\op X^2
\le64C_*\Gamma_{d,m}\op X^2 
\le384d\Gamma_{d,m}^2\op X^2.
\end{align}
The last step uses $C_*/d\le2(m+m^2/d)\le5\Gamma_{d,m}\le6\Gamma_{d,m}$ by Eq.~\eqref{eq:Gamma-comparison}.
Since $\op X=\|\bm x\|_\infty$, this proves Eq.~\eqref{eq:mixed-fourth}.

\subsection{Technical lemmas for the proof of Lemma~\ref{lem:statistical-error}}
\label{app:noise-auxiliary}

\subsubsection{Single-update moments and the Bernstein estimate}
\label{app:noise-Bernstein}

The single-update moment bounds in this subsection are used in both the Bernstein estimate and the Gaussian comparison.
We apply matrix Bernstein to the normalized updates $Y_s=\Delta_s/\Gamma_{d,m}$. The factor $|\langle\phi|W^m|\psi\rangle|$ in each update allows us to bound its higher moments by averaging over the measurement outcome, input state, and control operation. We use the following form of the Bernstein inequality.

\begin{lemma}[Matrix Bernstein inequality]\label{lem:raw-Bernstein}
Let $Y_1,\cdots,Y_N$ be independent, identically distributed, bounded Hermitian
$d\times d$ matrices, with mean $\bE[Y]$. 
Suppose that for every integer $q\ge2$,
\begin{align}
\pm\bE \left[Y_1^q\right] 
\preceq \frac{q!}{2}\,vR^{q-2}I
\label{eq:raw-moment-condition}
\end{align}
for some $v,R>0$. For $0<\delta<1$, put $\ell=\log(2d/\delta)$.
Then, with probability at least $1-\delta$,
\begin{align}
\op{\frac1N\sum_{s=1}^NY_s-\bE[Y]}
\le\sqrt{\frac{2v\ell}{N}}+\frac{2R\ell}{N}.
\label{eq:raw-Bernstein}
\end{align}
\end{lemma}

\begin{proof}[Proof of Lemma~\ref{lem:raw-Bernstein}]
For $0<\theta<1/R$ and $s = 1, \cdots, N$, the upper moment bounds give
\begin{align}
\bE \left[ e^{\theta Y_s} \right]
&=I+\theta \bE[Y_s]+\sum_{q=2}^{\infty}\frac{\theta^q}{q!}\bE[Y_s^q] 
\preceq I+\theta \bE[Y_s]+ \frac{v\theta^2}{2}\sum_{q=2}^{\infty}(R\theta)^{q-2}I 
=I+\theta \bE[Y_s]+\frac{v\theta^2}{2(1-R\theta)}I.
\end{align}
Applying
$\log A\preceq A-I$ yields
\begin{align}
\log\bE \left[ e^{\theta Y_s}\right]
\preceq\bE \left[ e^{\theta Y_s} \right] - I
\preceq\theta \bE[Y] + \frac{v\theta^2}{2(1-R\theta)}I.
\end{align}
Next, apply~\cite[Theorem~3.6]{tropp2012userfriendly} to the independent Hermitian matrices $\{Y_1/N, \cdots, Y_N/N, -\bE[Y]\}$ with Laplace parameter $N\theta$.
The last matrix is deterministic and contributes $-N\theta\bE[Y]$ to the sum of log moment-generating functions, giving
\begin{align}
\Pr\!\left\{\lambda_{\max}\!\left(\frac{1}{N} \sum_{s=1}^N Y_s- \bE[Y]\right)\ge t\right\}
&\le e^{-N\theta t}\tr \left[ \exp\!\left( \sum_{s=1}^N\log\bE \left[e^{\theta Y_s}\right] -N\theta\bE[Y]\right)\right] \notag\\
&\le d\exp\!\left[-N\theta t + \frac{Nv\theta^2}{2(1-R\theta)}\right].
\end{align}
Choosing $\theta=t/(v+Rt)\in(0,1/R)$ gives
\begin{align}
\Pr\!\left\{\lambda_{\max}\!\left(\frac{1}{N} \sum_{s=1}^N Y_s- \bE[Y]\right)\ge t\right\}
\le d\exp\!\left[-\frac{Nt^2}{2(v+Rt)}\right].
\end{align}
The same argument applies to $-Y_s$, since Eq.~\eqref{eq:raw-moment-condition} also bounds its moments.
A union bound over the largest and smallest eigenvalues replaces the prefactor $d$ by $2d$ and controls the operator norm.
Finally, set $t=\sqrt{2v\ell/N}+2R\ell/N$. 
Since $Nt^2-2\ell(v+Rt)=2R\ell\sqrt{2v\ell/N}\ge0$, the failure probability is at most $2d e^{-\ell}=\delta$.
This is the sample-mean threshold in Eq.~\eqref{eq:raw-Bernstein}.
\end{proof}

For convenience, let $Y_s = \Delta_s/\Gamma_{d,m}$ and $Y$ denote a sample with their common distribution.
To apply Lemma~\ref{lem:raw-Bernstein}, we establish boundedness of $Y$ and the single-sample moment bounds
\begin{equation}
\pm\bE [Y^q] \preceq \frac{q!}{2}\,v_{d,m}R_{d,m}^{q-2}I,
\qquad q=2,3,\cdots, 
\label{eq:noise-moment-target}
\end{equation}
The parameters $v_{d,m}$ and $R_{d,m}$ will be determined below.
We will then bound these parameters to simplify the square-root and
linear terms separately, retaining both terms in the Bernstein bound.

It should be noted that the commutator $\ii[W^m\ketbra{\psi}W^{-m},\ketbra{\phi}]$ is supported on the span of $W^m\ket{\psi}$ and $\ket{\phi}$.
Its operator norm is $|\langle\phi|W^m|\psi\rangle| \sqrt{1-|\langle\phi|W^m|\psi\rangle|^2}$.
Using $Y = \Delta/\Gamma_{d,m}$ and Eq.~\eqref{eq:explicit-and-frame}, we have
\begin{align}
\op Y
&\le \frac{(d+1)^2m}{2\Gamma_{d,m}} |\langle\phi|W^m|\psi\rangle| \sqrt{1-|\langle\phi|W^m|\psi\rangle|^2} 
\le \frac{(d+1)^2m}{2\Gamma_{d,m}} |\langle\phi|W^m|\psi\rangle|.
\label{eq:direction-and-envelope}
\end{align}
For each integer $q\ge2$, functional calculus gives $\pm Y^q\preceq |Y|^q\preceq\op Y^{q-2}Y^2$.
Keeping the overlap factor in Eq.~\eqref{eq:direction-and-envelope} and
taking expectations yields
\begin{equation}
\pm\bE \left[Y^q\right]
\preceq\left(\frac{(d+1)^2m}{2\Gamma_{d,m}}\right)^{q-2}
\bE\left[|\langle\phi|W^m|\psi\rangle|^{q-2}Y^2\right].
\label{eq:noise-weighted-reduction}
\end{equation}
Thus the quantities we need to estimate are $\bE[|\langle\phi|W^m|\psi\rangle|^{2s}Y^2]$ for real $s\ge0$.

\paragraph*{\textbf{Averaging the output state $\ket{\phi}$.}}
First, we fix $W,\ket{\psi},H$, and a direction $T\in\HH$.
By Eq.~\eqref{eq:explicit-adjoint},
\begin{equation}
\ip{T}{Y}
=\frac{(d+1)^2}{2\Gamma_{d,m}}
\bra{\phi}\ii[\cL_{W,m}(T),W^m\ketbra{\psi}W^{-m}]\ket{\phi}.
\label{eq:noise-direction}
\end{equation}
Squaring this identity, multiplying by
$|\langle\phi|W^m|\psi\rangle|^{2s}$, and taking the conditional
expectation gives
\begin{align}
\bE_{\ket{\phi}} 
\left[ |\langle\phi|W^m|\psi\rangle|^{2s}\ip{T}{Y}^2 \right]
= \left(\frac{(d+1)^2}{2\Gamma_{d,m}}\right)^2 \bE_{\ket{\phi}}
\left[ |\langle\phi|W^m|\psi\rangle|^{2s} \bigl( \bra{\phi}\ii[\cL_{W,m}(T),W^m\ketbra{\psi}W^{-m}] \ket{\phi} \bigr)^2
\right].
\end{align}
It remains to bound the expectation on the right.
For fixed $W$ and $T$, the matrix $\cL_{W,m}(T)$ is Hermitian.
The following lemma provides the required bound for a general fixed Hermitian matrix $G$; we will apply it with $G=\cL_{W,m}(T)$.
It averages the actual Born density against the overlap with the reference state $W^m\ket\psi$.

\begin{lemma}[Weighted Haar measurement moment]
\label{lem:weighted-measurement}
Fix an integer $m\ge1$, a unitary $W$, a unit vector
$\ket{\psi}$, and Hermitian $H,G$.
Let $\ket{\phi}$ be the outcome of a Haar random basis
measurement on $(e^{\ii H}W)^m\ket{\psi}$.
Then, for every real $s\ge0$,
\begin{align}
&\bE_{\ket{\phi}}\left[ |\langle\phi|W^m|\psi\rangle|^{2s} \bigl(\bra{\phi}\ii[G,W^m\ketbra{\psi}W^{-m}] \ket{\phi}\bigr)^2 \right]
\le \frac{4B(s+3,d)}{(d+1)(d+2)B(3,d)} \left[ \bra{\psi}W^{-m}G^2W^m\ket{\psi} - \bigl(\bra{\psi}W^{-m}GW^m\ket{\psi}\bigr)^2 \right],
\label{eq:weighted-measurement}
\end{align}
where $B(a,b)=\int_0^1t^{a-1}(1-t)^{b-1}\dd t$.
Equality holds when $H=0$.
\end{lemma}
The proof is given in Subsection~\ref{app:weighted-measurement}.

\paragraph*{\textbf{Averaging the input state $\ket{\psi}$.}}
We apply the lemma with $G=\cL_{W,m}(T)$. 
Conditional on $W$, this is a fixed traceless Hermitian matrix, while $W^m\ket{\psi}$ is Haar.
For a fixed Hermitian $G$, the first two Haar state moments in Eq.~\eqref{eq:Haar-state-moments} give
\begin{align}
\bE_{\ket{\psi}}\bra{\psi}W^{-m}G^2W^m\ket{\psi}
&=\frac{\tr[G^2]}d,\qquad
\bE_{\ket{\psi}}\bigl(\bra{\psi}W^{-m}GW^m\ket{\psi}\bigr)^2
=\frac{\tr[G^2]+(\tr G)^2}{d(d+1)}.
\end{align}
Subtracting and using $\tr[\cL_{W,m}(T)]=0$, we obtain
\begin{align}
&\bE_{\ket{\psi}}
\left[\bra{\psi}W^{-m}\cL_{W,m}(T)^2W^m\ket{\psi}
-\bigl(\bra{\psi}W^{-m}\cL_{W,m}(T)W^m\ket{\psi}\bigr)^2\right]
=\frac{\fr{\cL_{W,m}(T)}^2}{d+1}.
\label{eq:input-variance}
\end{align}
Combining Eq.~\eqref{eq:noise-direction}, Lemma~\ref{lem:weighted-measurement},
and Eq.~\eqref{eq:input-variance} gives
\begin{align}
\bE\left[|\langle\phi|W^m|\psi\rangle|^{2s}\ip{T}{Y}^2\right]
&\le\frac{B(s+3,d)}{B(3,d)}
\frac{(d+1)^2}{(d+2)\Gamma_{d,m}^2}
\bE_W\fr{\cL_{W,m}(T)}^2
=\frac{B(s+3,d)}{B(3,d)}
\frac{(d+1)^2}{(d+2)\Gamma_{d,m}}\fr T^2.
\label{eq:weighted-directional}
\end{align}
The last equality follows from Eq.~\eqref{eq:Jacobian-energy}
and the normalization identity in Eq.~\eqref{eq:normalization-identity}.
Indeed, using the Hilbert--Schmidt adjoint $\cD_{W,m}^*$ and
$\Pi_0T=T$ for $T\in\HH$, we obtain
\begin{align}
\bE_W\fr{\cL_{W,m}(T)}^2
=\frac{1}{2d}\bE_W\fr{\cD_{W,m}(T)}^2
=\frac{1}{2d}
\ip{T}{\bigl(\bE_W[\cD_{W,m}^*\cD_{W,m}]\bigr)(T)}
=\frac{1}{2d}\ip{T}{2d\Gamma_{d,m}\Pi_0T}
=\Gamma_{d,m}\fr T^2.
\end{align}

\paragraph*{\textbf{Completing the proof.}}
To pass from these scalar bounds to a matrix inequality,
expand $Y=\sum_a\ip{T_a}{Y}T_a$ in a real Hilbert--Schmidt orthonormal basis of $\HH$.
For any $\bm x\in\mathbb R^{d^2-1}$, take $T=\sum_{a=1}^{d^2-1}x_aT_a\in\HH$.
Since $\fr T^2=\norm{\bm x}{2}^2$, Eq.~\eqref{eq:weighted-directional} and the quadratic-form characterization of the semidefinite order give
\begin{align}
\Bigl(\bE\bigl[|\langle\phi|W^m|\psi\rangle|^{2s}\ip{T_a}{Y}\ip{T_b}{Y}\bigr]\Bigr)_{a,b=1}^{d^2-1}
\preceq\frac{B(s+3,d)}{B(3,d)}
\frac{(d+1)^2}{(d+2)\Gamma_{d,m}}I_{d^2-1}.
\end{align}
To obtain the $d\times d$ weighted matrix second moment
$\bE[|\langle\phi|W^m|\psi\rangle|^{2s}Y^2]$
needed in Eq.~\eqref{eq:noise-weighted-reduction}, we apply the map
$C\mapsto\sum_{a,b}C_{ab}T_aT_b$.
This map preserves the order on real symmetric matrices.
Indeed, the spectral decomposition gives $C=\sum_\ell\bm v_\ell\bm v_\ell^{\mathsf T}$ for every real symmetric $C\succeq0$.
Hence
\begin{align}
\sum_{a,b}C_{ab}T_aT_b
=\sum_\ell\left(\sum_a(\bm v_\ell)_aT_a\right)^2\succeq0,
\end{align}
since each inner sum is Hermitian.
The coefficient matrix on the left maps to $\bE[|\langle\phi|W^m|\psi\rangle|^{2s}Y^2]$ by the basis expansion of $Y$.
On the right, the identity matrix $I_{d^2-1}$ has image $\sum_aT_a^2$,
which equals $(d^2-1)I/d$ by Eq.~\eqref{eq:basis-indentities}.
Substituting these identities and setting
$v_{d,m}=(d^2-1)(d+1)^2/[d(d+2)\Gamma_{d,m}]$, we obtain
\begin{align}
\bE\left[|\langle\phi|W^m|\psi\rangle|^{2s}Y^2\right]
&\preceq\frac{B(s+3,d)}{B(3,d)} \frac{(d+1)^2}{(d+2)\Gamma_{d,m}}\frac{d^2-1}{d}I
=\frac{B(s+3,d)}{B(3,d)}v_{d,m}I.
\label{eq:weighted-matrix-second}
\end{align}

Return to Eq.~\eqref{eq:noise-weighted-reduction} and take $s=(q-2)/2$
in Eq.~\eqref{eq:weighted-matrix-second}.
The remaining scalar factor is $B((q+4)/2,d)/B(3,d)$.
Cauchy--Schwarz for the probability density
$t^2(1-t)^{d-1}/B(3,d)$, followed by the beta integral, gives
\begin{align}
\frac{B((q+4)/2,d)}{B(3,d)}
&\le\sqrt{\frac{B(q+1,d)}{B(3,d)}}
=\sqrt{\prod_{s=0}^{q-3}\frac{s+3}{d+s+3}}
\le\sqrt{q!/2}\,d^{-(q-2)/2},
\qquad q\ge2.
\end{align}
Consequently,
\begin{align}
\pm\bE \left[Y^q\right]
\preceq v_{d,m}
\left(\frac{(d+1)^2m}{2\Gamma_{d,m}}\right)^{q-2}
\frac{B((q+4)/2,d)}{B(3,d)}I 
\preceq v_{d,m}
\left(\frac{(d+1)^2m}{2\sqrt d\,\Gamma_{d,m}}\right)^{q-2}
\sqrt{q!/2}\,I
\preceq\frac{q!}{2}v_{d,m}R_{d,m}^{q-2}I.
\end{align}
Here we set $R_{d,m}=(d+1)^2m/(2\sqrt d\,\Gamma_{d,m})$ and use
$\sqrt{q!/2}\le q!/2$ for $q\ge2$.
The factor $d^{-(q-2)/2}$ from the overlap moments produces the
$1/\sqrt d$ improvement in this scale.
We have proved Eq.~\eqref{eq:noise-moment-target} for the bounded,
independent samples $Y_1,\ldots,Y_N$ with common mean $\cM_{d,m}(H)$.
Applying Lemma~\ref{lem:raw-Bernstein} with $\ell=\log(2d/\delta)$ gives,
with probability at least $1-\delta$,
\begin{align}
\op{\hat H-\cM_{d,m}(H)}
\le\sqrt{\frac{2v_{d,m}\ell}{N}}+\frac{2R_{d,m}\ell}{N}.
\end{align}
To retain both terms while simplifying their dimension and depth
dependence, note that
\begin{align}
v_{d,m}\le\frac{d^2}{\Gamma_{d,m}},\qquad
2R_{d,m}
=\frac{(d+1)^2m}{\sqrt d\,\Gamma_{d,m}}
\le\left(1+\frac1d\right)^{5/2}\frac{d^2}{\sqrt{\Gamma_{d,m}}}
\le\frac{3d^2}{\sqrt{\Gamma_{d,m}}}.
\end{align}
Here we use $m^2\le(d+1)\Gamma_{d,m}$ from
Eq.~\eqref{eq:Gamma-bounds} and
$(1+1/d)^{5/2}\le(3/2)^{5/2}<3$ for $d\ge2$.
Substituting these bounds into the Bernstein inequality proves Lemma~\ref{lem:noise-Bernstein}.

\subsubsection{Proof of Lemma~\ref{lem:weighted-measurement}}
\label{app:weighted-measurement}

Each vector in a Haar random basis has the same Haar marginal, and summing its Born probability over the $d$ possible outcomes gives the factor $d$ below.
Averaging over the outcome of the Haar random basis measurement
on $(e^{\ii H}W)^m\ket{\psi}$ gives
\begin{align}
&\bE_{\ket{\phi}} \left[ |\langle\phi|W^m|\psi\rangle|^{2s} \bigl( \bra{\phi}\ii[G,W^m\ketbra{\psi}W^{-m}]\ket{\phi} \bigr)^2 \right]
\nonumber\\
&\quad=d\int |\langle\phi|(e^{\ii H}W)^m|\psi\rangle|^2 |\langle\phi|W^m|\psi\rangle|^{2s} \bigl( \bra{\phi}\ii[G,W^m\ketbra{\psi}W^{-m}]\ket{\phi} \bigr)^2 \,\dd\mu(\phi),
\end{align}
where $\mu$ is normalized Haar measure on pure states.
For convenience, let 
\begin{align}
\ket{w}
&=(I-W^m\ketbra{\psi}W^{-m})GW^m\ket{\psi}, \notag \\
\norm{\ket{w}}{2}^2
&=\bra{\psi}W^{-m}G^2W^m\ket{\psi}
-\bigl(\bra{\psi}W^{-m}GW^m\ket{\psi}\bigr)^2.
\end{align}
We have $\ii[G,W^m\ketbra{\psi}W^{-m}] =\ii(\ket{w}\bra{\psi}W^{-m}-W^m\ket{\psi}\bra{w})$.
A Haar random state $\ket{\phi}$ has the decomposition~\cite[Lemma 3]{anshu2022distributed}, after choosing its global phase so that $\langle\psi|W^{-m}|\phi\rangle\ge0$,
\begin{align}
\ket{\phi}=\sqrt t\,W^m\ket{\psi}+\sqrt{1-t}\,\ket{u},
\end{align}
where $t\in[0,1]$ has density $(d-1)(1-t)^{d-2}$ and $\ket{u}$ is an independent uniform unit vector, including its phase, in the orthogonal complement of $W^m\ket{\psi}$.
Consequently,
\begin{align}
\bigl(\bra{\phi}\ii[G,W^m\ketbra{\psi}W^{-m}]\ket{\phi}\bigr)^2
=4t(1-t)(\operatorname{Im}\langle u|w\rangle)^2.
\end{align}
Applying Eq.~\eqref{eq:Haar-state-moments} in this $(d-1)$-dimensional
subspace gives
\begin{align}
\bE_{\ket{u}}\ketbra{u}
=\frac{I-W^m\ketbra{\psi}W^{-m}}{d-1}, \qquad 
\bE_{\ket{u}}(\ketbra{u})^{\otimes2}
=\frac{(I-W^m\ketbra{\psi}W^{-m})^{\otimes2}(I+\bF)}{(d-1)d}.
\end{align}
The identity
\begin{align}
(\operatorname{Im}\langle u|w\rangle)^2
=\frac12|\langle u|w\rangle|^2 - \frac14\bigl(\langle u|w\rangle^2+\langle w|u\rangle^2\bigr)
\end{align}
shows that only its first term survives averaging: the other terms acquire nontrivial phases under $\ket{u}\mapsto e^{\ii\alpha}\ket{u}$.
Contracting the two state-moment identities therefore yields
\begin{align}
\bE_{\ket{u}}(\operatorname{Im}\langle u|w\rangle)^2
&= \frac{\bra{w} (I - W^m\ketbra{\psi}W^{-m}) \ket{w}}{2(d-1)}
= \frac{\norm{\ket{w}}{2}^2}{2(d-1)}, \notag \\
\bE_{\ket{u}}\left[(\operatorname{Im}\langle u|w\rangle)^2
|\langle u|(e^{\ii H}W)^m|\psi\rangle|^2\right] 
&= \frac{\norm{\ket{w}}{2}^2 (1-|\langle\psi|W^{-m}(e^{\ii H}W)^m|\psi\rangle|^2) + |\langle w|(e^{\ii H}W)^m|\psi\rangle|^2}{2d(d-1)},
\end{align}
with the fact that $(I - W^m\ketbra{\psi} W^{-m})\ket{w} = \ket{w}$. 
In the squared Born amplitude, the cross term is odd under $\ket u\mapsto-\ket u$, whereas $(\operatorname{Im}\langle u|w\rangle)^2$ is even, so their product averages to zero.
Substituting the two moments above gives
\begin{align}
&\bE_{\ket{\phi}} \left[|\langle\phi|W^m|\psi\rangle|^{2s} \bigl(\bra{\phi}\ii[G,W^m\ketbra{\psi}W^{-m}]\ket{\phi}\bigr)^2\right] \nonumber\\
=&\;\;d\int_0^1(d-1)(1-t)^{d-2}t^s\,4t(1-t) \bE_{\ket{u}}\Bigl[(\operatorname{Im}\langle u|w\rangle)^2 \times \Bigl|\sqrt t\,\langle\psi|W^{-m}(e^{\ii H}W)^m|\psi\rangle + \sqrt{1-t}\,\langle u|(e^{\ii H}W)^m|\psi\rangle\Bigr|^2\Bigr]\dd t \nonumber\\
=&\;\; 4d(d-1)\int_0^1t^{s+1}(1-t)^{d-1}\Bigl\{ t|\langle\psi|W^{-m}(e^{\ii H}W)^m|\psi\rangle|^2 \bE_{\ket{u}}(\operatorname{Im}\langle u|w\rangle)^2
+(1-t)\bE_{\ket{u}}\Bigl[
(\operatorname{Im}\langle u|w\rangle)^2
|\langle u|(e^{\ii H}W)^m|\psi\rangle|^2\Bigr]\Bigr\}\dd t
\nonumber\\
=&\;\; 2\int_0^1 t^{s+1}(1-t)^{d-1}
\Bigl\{dt\,\norm{\ket{w}}{2}^2
|\langle\psi|W^{-m}(e^{\ii H}W)^m|\psi\rangle|^2 \nonumber\\
&\qquad{}+(1-t)\Bigl[\norm{\ket{w}}{2}^2
(1-|\langle\psi|W^{-m}(e^{\ii H}W)^m|\psi\rangle|^2)
+|\langle w|(e^{\ii H}W)^m|\psi\rangle|^2\Bigr]\Bigr\}\dd t.
\end{align}
Since $\ket{w}$ is orthogonal to $W^m\ket{\psi}$, Cauchy--Schwarz gives
\begin{align}
|\langle w|(e^{\ii H}W)^m|\psi\rangle|^2
&= |\langle w|(I - W^m\ketbra{\psi} W^{-m})(e^{\ii H}W)^m|\psi\rangle|^2 \notag \\
&\le \norm{\ket{w}}{2}^2 \norm{(I - W^m\ketbra{\psi} W^{-m})(e^{\ii H}W)^m\ket{\psi}}{2}^2 \notag \\
&= \norm{\ket{w}}{2}^2 (1-|\langle\psi|W^{-m}(e^{\ii H}W)^m|\psi\rangle|^2).
\end{align}
Using $B(s+2,d+1)=dB(s+3,d)/(s+2)$ in the integral, we conclude
\begin{align}
&\bE_{\ket{\phi}\mid W,\ket{\psi},H}
\left[|\langle\phi|W^m|\psi\rangle|^{2s}
\bigl(\bra{\phi}\ii[G,W^m\ketbra{\psi}W^{-m}]\ket{\phi}\bigr)^2\right]
\nonumber\\
\le&\;\; 2\int_0^1 t^{s+1}(1-t)^{d-1}
\Bigl\{dt\,\norm{\ket{w}}{2}^2
|\langle\psi|W^{-m}(e^{\ii H}W)^m|\psi\rangle|^2 + 2(1-t)\Bigl[\norm{\ket{w}}{2}^2 (1-|\langle\psi|W^{-m}(e^{\ii H}W)^m|\psi\rangle|^2) \Bigr]\Bigr\}\dd t \notag \\
=&\;\; 2d \norm{\ket{w}}{2}^2 B(s+3, d)|\langle\psi|W^{-m}(e^{\ii H}W)^m|\psi\rangle|^2 + 4 \norm{\ket{w}}{2}^2 B(s+2, d+1) (1-|\langle\psi|W^{-m}(e^{\ii H}W)^m|\psi\rangle|^2) \notag \\
=&\;\; 2d\norm{\ket{w}}{2}^2 B(s+3,d)
\Bigl[|\langle\psi|W^{-m}(e^{\ii H}W)^m|\psi\rangle|^2
+ \frac{2}{s+2} (1-|\langle\psi|W^{-m}(e^{\ii H}W)^m|\psi\rangle|^2)\Bigr] \notag \\
\le&\;\; 2d\norm{\ket{w}}{2}^2 B(s+3,d).
\label{eq:weighted-integral-evaluation}
\end{align}
The last inequality uses $s\ge0$ and $|\langle\psi|W^{-m}(e^{\ii H}W)^m|\psi\rangle|^2 \leq 1$. 
Since $2dB(3,d)=4/[(d+1)(d+2)]$, substituting the expression for $\norm{\ket{w}}{2}^2$ proves Eq.~\eqref{eq:weighted-measurement}.
When $H=0$, the true output equals $W^m\ket\psi$, so its squared overlap with the reference is one and its inner product with $w$ is zero.
The integral is then exactly $2d\norm{\ket w}{2}^2B(s+3,d)$, proving the equality statement.

\subsubsection{Proof of Lemma~\ref{lem:noise-sample-mean-moment}}
\label{app:noise-sample-mean-moment}

Write $Y=\Delta/\Gamma_{d,m}$ for one normalized update. Then $X=\hat H-\cM_{d,m}(H)$ is the average of $N$ independent copies of $Y-\bE Y$.
For each unit vector $u$, the variance of $u^\dagger X u$ is $1/N$ times that of $u^\dagger Y u$, while $\op X$ is the maximum of $|u^\dagger X u|$ over all such directions.
For a centered Gaussian matrix, the variance in each direction determines the corresponding tail probability, which allows us to bound the moments of the maximum.
We therefore compare $X$ with a centered Hermitian Gaussian matrix $G$ having the same covariance as $X$.
The following lemma is the second inequality of Brailovskaya and van Handel~\cite[Theorem~2.9]{brailovskaya2024universality} with $q=2p$, written with $d^{-1}\tr$ for the normalized trace.

\begin{lemma}[Gaussian moment comparison~\cite{brailovskaya2024universality}]
\label{lem:Gaussian-moment-comparison}
Let $X_1,\ldots,X_N$ be independent centered Hermitian $d\times d$ random matrices with finite moments of every order, and set $X=\sum_{s=1}^N X_s$.
Let $G$ be a centered Hermitian Gaussian matrix with the same covariance as $X$, where covariance is taken over the real and imaginary parts of the entries.
For every integer $p\ge1$,
\begin{align}
\left|
\left(\frac1d\bE\tr[X^{2p}]\right)^{1/(2p)}
-\left(\frac1d\bE\tr[G^{2p}]\right)^{1/(2p)}
\right|
\le Cp^2\left(\frac1d\sum_{s=1}^N\bE\tr[|X_s|^{2p}]\right)^{1/(2p)}.
\end{align}
\end{lemma}

Let $Y_s$ denote the normalized update from experiment $s$ and set $X_s=(Y_s-\bE Y)/N$, so that $X=\sum_{s=1}^N X_s$.
Since $\op X^{2p}\le\tr[X^{2p}]$, Lemma~\ref{lem:Gaussian-moment-comparison} gives
\begin{equation}
\left(\frac{1}{d} \bE\op X^{2p}\right)^{1/(2p)}
\le \left(\frac1d\bE\tr[G^{2p}]\right)^{1/(2p)}
+Cp^2\left(\frac1d\sum_{s=1}^N\bE\tr[|X_s|^{2p}]\right)^{1/(2p)}.
\label{eq:sample-mean-operator-moments}
\end{equation}

For the first term, $d^{-1}\tr[G^{2p}]\le\op G^{2p}$, so it suffices to bound the operator norm moments of $G$.
We bound the directional variances using the single-update moment estimate from Appendix~\ref{app:noise-Bernstein}. Taking $s=0$ in Eq.~\eqref{eq:weighted-directional} gives
\begin{align}
\bE\ip{T}{Y}^2
\le\frac{(d+1)^2}{(d+2)\Gamma_{d,m}}\fr T^2, 
\qquad T\in\HH.
\end{align}
Since $Y$ is traceless, taking $T=uu^\dagger-I/d$ for a unit vector $u$ yields
\begin{align}
\bE(u^\dagger Gu)^2
=\frac1N\bE\ip{uu^\dagger-I/d}{Y-\bE Y}^{2}
\le\frac{(d+1)^2(1-1/d)}{N(d+2)\Gamma_{d,m}}
\le\frac{d}{N\Gamma_{d,m}}.
\end{align}
By~\cite[Lemma~17]{bravoprieto2026quantum}, the unit sphere in $\mathbb C^d$ admits a $1/4$-net with at most $9^{2d}$ points on which the maximum of $|u^\dagger Gu|$ is at least $\op G/2$.
Applying the scalar Gaussian tail bound at each net point and taking a union bound gives
\begin{align}
\Pr\{\op G>t\}\le2\cdot9^{2d}
\exp\!\left(-\frac{N\Gamma_{d,m}t^2}{8d}\right),\qquad t>0.
\end{align}
Choose $t=\sqrt{8d\log(2\cdot9^{2d})/(N\Gamma_{d,m})}$ so that the preceding tail bound equals one at this threshold.
The excess above $t$ is $(\op G-t)_+=\max\{\op G-t,0\}$.
Applying the same bound at $t+s$ and using $(t+s)^2\ge t^2+s^2$, we obtain
\begin{align}
\Pr\!\left\{(\op G-t)_+>s\right\}
\le \exp\!\left(-\frac{N\Gamma_{d,m}s^2}{8d}\right),\qquad s>0.
\end{align}
The sub-Gaussian moment bound~\cite[Proposition~2.5.2]{vershynin2018highdimensional} then gives
$\bigl\|(\op G-t)_+\bigr\|_{L^{2p}}\le C\sqrt{dp/(N\Gamma_{d,m})}$ for $p\ge1$.
Here $\|Z\|_{L^p}=(\bE|Z|^p)^{1/p}$ for a scalar random variable $Z$ and $p\ge1$.
Since $\log(2\cdot9^{2d})=O(d)$, we have $t\le Cd/\sqrt{N\Gamma_{d,m}}$.
Adding this threshold to the moment bound by the $L^{2p}$ triangle inequality yields
\begin{equation}
\left(\bE\op G^{2p}\right)^{1/(2p)}
\le C\sqrt{\frac{d(d+p)}{N\Gamma_{d,m}}},\qquad p\ge1.
\label{eq:Gaussian-operator-moments}
\end{equation}

For the second term in Eq.~\eqref{eq:sample-mean-operator-moments}, we need the $2p$-th trace moment of a single centered update.
We use the following bound, proved in Appendix~\ref{app:update-Frobenius-moments}.

\begin{lemma}[Frobenius moments of the update]\label{lem:update-Frobenius-moments}
{\normalcolor For any fixed residual $H\in\HH$ and every real $q\ge2$, the normalized update $Y=\Delta/\Gamma_{d,m}$ satisfies}
\begin{equation}
\left(\bE\fr{Y-\bE Y}^{q}\right)^{1/q}
\le Cq^{5/2}\frac{d^{3/2}}{\sqrt{\Gamma_{d,m}}}.
\label{eq:update-Frobenius-moments}
\end{equation}
The constant is independent of $d,m,H$, and $q$.
\end{lemma}

Each $X_s$ has the same distribution as $(Y-\bE Y)/N$.
Using $\tr[|Y-\bE Y|^{2p}]\le\fr{Y-\bE Y}^{2p}$ and taking $q=2p$ in Lemma~\ref{lem:update-Frobenius-moments}, we obtain
\begin{equation}
\begin{aligned}
p^2\left(\frac1d\sum_{s=1}^N\bE\tr[|X_s|^{2p}]\right)^{1/(2p)}
&=\frac{p^2 N^{-1+1/(2p)}}{d^{1/(2p)}}
\left(\bE\tr[|Y-\bE Y|^{2p}]\right)^{1/(2p)}
\le \frac{C N^{-1+1/(2p)}}{d^{1/(2p)}}
\frac{d^{3/2}p^{9/2}}{\sqrt{\Gamma_{d,m}}}.
\end{aligned}
\label{eq:comparison-summand-moments}
\end{equation}
Substituting Eqs.~\eqref{eq:Gaussian-operator-moments} and~\eqref{eq:comparison-summand-moments} into Eq.~\eqref{eq:sample-mean-operator-moments} and multiplying by $d^{1/(2p)}$ gives Eq.~\eqref{eq:noise-sample-mean-moment}. 

\subsubsection{Proof of Lemma~\ref{lem:update-Frobenius-moments}}
\label{app:update-Frobenius-moments}

We first compute the second moment for independent Haar vectors at fixed $W$. We then bound higher moments under the Born distribution and average over the random control.

Fix $W$ and write $\ket\varphi=W^m\ket\psi$. Under the reference distribution, $\ket\varphi$ and $\ket\phi$ are independent Haar random states.
The actual output state is $(e^{\ii H}W)^mW^{-m}\ket\varphi$. Each of the $d$ vectors in the random measurement basis is marginally Haar, and its Born probability is its squared overlap with this state. Summing over the $d$ outcomes gives the density of the observed pair $(\varphi,\phi)$ relative to the reference distribution,
\begin{equation}
f(\varphi,\phi)=d\left|\bra\phi(e^{\ii H}W)^mW^{-m}\ket\varphi\right|^2,
\qquad
\bE_\phi[f(\varphi,\phi)^2]=\frac{2d}{d+1}\le2,
\label{eq:Born-density-second-moment}
\end{equation}
where the second moment follows from Eq.~\eqref{eq:Haar-state-moments} applied to $\ket\phi$ at fixed $W$ and $\ket\varphi$.
In terms of these vectors, the update is
\begin{equation}
Y=\frac{\ii(d+1)^2}{2\Gamma_{d,m}}
\sum_{r=0}^{m-1}W^{-r}[\ketbra\varphi,\ketbra\phi]W^r.
\label{eq:reference-update}
\end{equation}

For $T\in\HH$, we first fix $\ket\varphi$ and average the square of Eq.~\eqref{eq:noise-direction} over the Haar vector $\ket\phi$.
The commutator in that equation is traceless. Applying Eq.~\eqref{eq:Haar-state-moments} gives
\begin{align}
\bE_\phi[\ip{T}{Y}^2]
=\frac{(d+1)^3}{2d\Gamma_{d,m}^2}
\left[\bra\varphi\cL_{W,m}(T)^2\ket\varphi-\bigl(\bra\varphi\cL_{W,m}(T)\ket\varphi\bigr)^2\right].
\end{align}
We next average over $\ket\varphi$. Since $\cL_{W,m}(T)$ is traceless, Eq.~\eqref{eq:input-variance} gives 
\begin{align}
\bE_\varphi\!\left[\bE_\phi[\ip{T}{Y}^2]\right]
=\frac{(d+1)^2}{2d\Gamma_{d,m}^2}\fr{\cL_{W,m}(T)}^2.
\end{align}
Summing over a real Hilbert--Schmidt orthonormal basis $\{T_b\}_{b=1}^{d^2-1}$ of $\HH$ gives
\begin{equation}
\bE_{\varphi,\phi}[\fr Y^2]
=\frac{(d+1)^2}{2d\Gamma_{d,m}^2}\sum_{b=1}^{d^2-1}\fr{\cL_{W,m}(T_b)}^2.
\label{eq:reference-Frobenius-second-moment}
\end{equation}

Under the reference distribution, the real and imaginary parts of $\varphi$ and $\phi$ give two independent uniform points on the unit sphere $S^{2d-1}\subset\mathbb R^{2d}$.
For fixed $W$, Eq.~\eqref{eq:reference-update} is linear in each of the projectors $\ketbra{\varphi}$ and $\ketbra{\phi}$, so each real coordinate $\ip{T_b}{Y}$ is a polynomial of degree two in each vector's real coordinates.
Applying Montanaro's hypercontractive inequality on the product of the two spheres~\cite[Corollary~12]{montanaro2012some} gives
\begin{align}
\left(\bE_{\varphi,\phi}|\ip{T_b}{Y}|^q\right)^{1/q}
\le(q-1)^2\left(\bE_{\varphi,\phi}|\ip{T_b}{Y}|^2\right)^{1/2},
\qquad q\ge2.
\end{align}
Minkowski's inequality in $L^{q/2}$~\cite[Eq.~(1.4)]{vershynin2018highdimensional} then gives
\begin{align}
\left(\bE_{\varphi,\phi}[\fr Y^q]\right)^{2/q}
&\le\sum_b\left(\bE_{\varphi,\phi}[|\ip{T_b}{Y}|^q]\right)^{2/q}
\le(q-1)^4\sum_b\bE_{\varphi,\phi}[\ip{T_b}{Y}^2]
=(q-1)^4\bE_{\varphi,\phi}[\fr Y^2].
\label{eq:Haar-polynomial-moments}
\end{align}
By Cauchy--Schwarz and Eq.~\eqref{eq:Born-density-second-moment},
\begin{align}
\left(\bE[\fr Y^q\mid W]\right)^{1/q}
&=\left(\bE_{\varphi,\phi}[f(\varphi,\phi)\fr Y^q]\right)^{1/q}
\le2^{1/(2q)}\left(\bE_{\varphi,\phi}[\fr Y^{2q}]\right)^{1/(2q)}\notag\\
&\le 2^{1/(2q)}(2q-1)^2\frac{d+1}{\sqrt{2d}\,\Gamma_{d,m}}
\left(\sum_b\fr{\cL_{W,m}(T_b)}^2\right)^{1/2}\notag\\
&\le Cq^2\frac{\sqrt d}{\Gamma_{d,m}}
\left(\sum_b\fr{\cL_{W,m}(T_b)}^2\right)^{1/2}.
\label{eq:conditional-Frobenius-moments}
\end{align}
The penultimate inequality follows by applying Eq.~\eqref{eq:Haar-polynomial-moments} at moment order $2q$ and substituting Eq.~\eqref{eq:reference-Frobenius-second-moment}.
Expanding the sum of squared Frobenius norms and using the trace of conjugation on $\HH$ gives
\begin{equation}
\sum_b\fr{\cL_{W,m}(T_b)}^2=m(d^2-1)+2\sum_{s=1}^{m-1}(m-s)(|\tr[W^s]|^2-1).
\label{eq:control-energy-traces}
\end{equation}
We need higher moments of $\tr[W^s]$ uniformly in the positive integer $s$.
For integers $s,p\ge1$, the character formula of Diaconis and Evans~\cite[Eq.~(2.1)]{diaconis2001linear} gives
$\bE|\tr[W^s]|^{2p}\le p!s^p$.
Indeed, the moment is a sum of squared characters, and the unrestricted sum for $p$ cycles of length $s$ equals $p!s^p$ by character orthogonality.
For $s\ge d$, Rains's theorem~\cite[Theorem~1.3]{rains2003images} implies that $W^s$ and $W^d$ have the same eigenvalue distribution, so we may apply the same bound with $s=d$.
Thus
\begin{align}
\bE|\tr[W^s]|^{2p}\le p!\min\{s,d\}^p.
\end{align}
In particular, $\bigl(\bE|\tr[W^s]|^{2p}\bigr)^{1/p}\le p\min\{s,d\}$.
Dropping the negative terms in Eq.~\eqref{eq:control-energy-traces} bounds the sum of squared norms from above. Applying Minkowski's inequality~\cite[Eq.~(1.4)]{vershynin2018highdimensional} yields
\begin{align}
\left[\bE_W\left(\sum_b\fr{\cL_{W,m}(T_b)}^2\right)^p\right]^{1/p}
&\le m(d^2-1)+2p\sum_{s=1}^{m-1}(m-s)\min\{s,d\}\notag\\
&=m(d^2-1)+p\left[(d^2-1)(\Gamma_{d,m}-m)+m(m-1)\right]\notag\\
&\le Cp\,d^2\Gamma_{d,m}.
\label{eq:control-energy-moments}
\end{align}
The equality uses Eq.~\eqref{eq:Gamma-definition}; the last inequality uses
$m\le\Gamma_{d,m}$ and $m^2\le(d+1)\Gamma_{d,m}$ from Lemma~\ref{lem:Gamma-bounds}.
The estimate extends to every real $p\ge1$ by replacing $p$ with $\lceil p\rceil$ and using monotonicity of $L^p$ norms.

Finally, average Eq.~\eqref{eq:conditional-Frobenius-moments} over $W$ and apply Eq.~\eqref{eq:control-energy-moments} with $p=q/2$:
\begin{align}
\left(\bE\fr Y^q\right)^{1/q}
\le Cq^2\frac{\sqrt d}{\Gamma_{d,m}}
\left[\bE_W\left(\sum_b\fr{\cL_{W,m}(T_b)}^2\right)^{q/2}\right]^{1/q}
\le Cq^{5/2}\frac{d^{3/2}}{\sqrt{\Gamma_{d,m}}}.
\end{align}
Centering changes this bound by at most a factor of two, since
$(\bE\fr{Y-\bE Y}^q)^{1/q}\le2(\bE\fr Y^q)^{1/q}$.
This proves Eq.~\eqref{eq:update-Frobenius-moments}.

\end{document}